\documentclass{aa}  

\usepackage{graphicx}
\usepackage{txfonts}
\usepackage{lipsum}
\usepackage{subcaption}  
\usepackage{booktabs}
\usepackage{orcidlink}
\usepackage[dvipsnames]{xcolor}

\usepackage{lscape}             
\usepackage{placeins}           
                                
\begin{document}

   \title{{\it Gaia} Data Release 4: monitoring the Basic Angle}


%
%
%
\titlerunning{{\it Gaia} Data Release 4: monitoring the Basic Angle}
\authorrunning{A.~Mora et al.}
   \author{
A.~Mora $^{\orcidlink{0000-0002-1922-8529}}$\inst{1},
Z.~Balog $^{\orcidlink{0000-0003-1748-2926}}$\inst{2},
M.~Altmann $^{\orcidlink{0000-0002-0530-0913}}$\inst{2,3},
M.~Biermann $^{\orcidlink{0000-0002-5791-9056}}$\inst{2},
U.~Bastian $^{\orcidlink{0000-0002-8667-1715}}$\inst{2},
L.~Lindegren $^{\orcidlink{XXX}}$\inst{4},
W.~L\"offler $^{\orcidlink{0009-0003-1319-5601}}$\inst{2},
E.~Serpell $^{\orcidlink{0009-0005-2537-1793}}$\inst{5},
A.~Abreu $^{\orcidlink{0000-0003-3959-0856}}$\inst{6,7}
A.~de~Torres $^{\orcidlink{XXX}}$\inst{8},
E.~Ecale $^{\orcidlink{XXX}}$\inst{9},
P.~Esquej $^{\orcidlink{0000-0001-8195-628X}}$\inst{10},
E.~Fraile $^{\orcidlink{XXX}}$\inst{10},
N.~Garralda $^{\orcidlink{XXX}}$\inst{6},
R.~Kohley $^{\orcidlink{XXX}}$\inst{11},
B.~Laine $^{\orcidlink{XXX}}$\inst{12},
A.~Montero $^{\orcidlink{XXX}}$\inst{13},
M.~Ramos-Lerate $^{\orcidlink{0009-0005-4677-8031}}$\inst{1},
J.~Sahlmann $^{\orcidlink{XXX}}$\inst{11}
}

\institute{
Telespazio UK S.L. for European Space Agency (ESA), European Space Astronomy Centre (ESAC), Camino bajo del Castillo, s/n, 28692 Villanueva de la Ca\~nada, Madrid, Spain
 \and   
Zentrum f\"ur Astronomie der Universit\"at Heidelberg, Astronomisches Recheninstitut, M\"onchhofstr. 12-14, 69120 Heidelberg, Germany
 \and
LTE, Observatoire de Paris, PSL Research University, CNRS, Sorbonne Universit\'e, UPMC Univ. Paris 06, LNE, 61 avenue de l’Observatoire, 75014 Paris, France
 \and
Lund Observatory, Division of Astrophysics, Department of Physics, Lund University, Box 43, 22100 Lund, Sweden 
 \and
Telespazio Germany GmbH for European Space Agency (ESA), European Space Operations Centre (ESOC), Robert-Bosch-
Stra{\ss}e 5, 64293 Darmstadt, Germany
 \and
ATG Europe for European Space Agency (ESA), European Space Astronomy Centre (ESAC), Camino bajo del Castillo, s/n, 28692 Villanueva de la Ca\~nada, Madrid, Spain
 \and 
Universidad Complutense de Madrid, Av. Complutense, s/n, Moncloa - Aravaca, 28040 (Madrid), Spain
 \and
HE Space Operations BV for European Space Agency (ESA), European Space Astronomy Centre (ESAC), Camino bajo del Castillo, s/n, 28692 Villanueva de la Ca\~nada, Madrid, Spain
 \and  
Airbus Defence and Space, 31 rue des Cosmonautes, Z.I. du Palays, 31402 Toulouse Cedex 4, France
 \and
Starion for European Space Agency (ESA), European Space Astronomy Centre (ESAC), Camino bajo del Castillo, s/n, 28692 Villanueva de la Ca\~nada, Madrid, Spain
 \and
European Space Agency (ESA), European Space Astronomy Centre (ESAC), Camino bajo del Castillo, s/n, 28692 Villanueva de la Ca\~nada, Madrid, Spain
 \and
European Space Agency (ESA), European Space Research and Technology Centre (ESTEC), Keplerlaan 1, 2201 AZ Noordwijk, The Netherlands
 \and
Serco Gesti\'on de Negocios for European Space Agency (ESA), European Space Astronomy Centre (ESAC), Camino bajo del Castillo, s/n, 28692 Villanueva de la Ca\~nada, Madrid, Spain
}

   \date{Received September 30, 20XX}

 
  \abstract
   {{\it Gaia} uses two telescopes separated by the Basic Angle to provide absolute astrometry. Any variation has to be known at the $\mu$as level and is measured by the Basic Angle Monitor (BAM). Data Release 4 provides BAM level 0 raw data covering the nominal mission.}
   {First, present the BAM data. Second, explain how to generate level 1 products after doing: CCD reduction, cosmic ray filtering, fringe fitting using forward modeling and cross-correlation. Third, discuss the Basic Angle evolution throughout the mission and compare it to key mission parameters. Fourth, analysis of the six hours Sun-synchronous periodic variations and its origin in the service module.} 
   {A Python library implements the level 1 processing. First Look data covering the whole mission gives the temporal evolution for the BAM measurements and flux, First Look astrometric processing, telescope focus and the stellar density. The special End Of Operations (EOO) campaign generated data at different Sun Aspect Angles (SAA). They were compared to onboard temperatures using Fourier analysis, principal components analysis and regression fits.}
   {Data and code have been released. Precision in the BAM measurements matches the mission requirements. Basic angle variations in scales of weeks to years is best obtained from stellar data. BAM results are sensitive to temperature changes, source crowding and telescope focus. There are many discontinuities in the BAM signal, some of them real and some others not. The laser intensity degraded by a few percent during the mission. Six hours periodic Basic Angle variations are correlated to temperatures in the Launcher-Interface Ring (LIR).}
   {The BAM is a fundamental {\it Gaia} instrument, providing high precision accurate proxies to the basic angle variations, which are fully analyzed by the Astrometric Global Iterative Solution (AGIS). Dedicated metrology and thermal monitoring are identified as essential tools for missions needing extreme stability.}

   \maketitle
\nolinenumbers

\section{Introduction}\label{sect:Intro}

The ESA {\it Gaia} mission keeps providing ever improving astrometric views of the sky. One key ingredient of its success is the capability to provide absolute parallaxes \citep{2016A&A...595A...1G}. It is based on the simultaneous acquisition of data by two telescopes separated by a large angular distance on the sky, known as the Basic Angle (BA). On the other hand, unaccounted changes in the Basic Angle can bias the astrometry. Periodic changes synchronized with the spacecraft spin phase are particularly detrimental and limit parallax accuracy.

{\it Gaia} has been designed and built to provide the best possible passive stability. However, achieving sub-$\mu$as optical rigidity is unfeasible. It would be equivalent to preventing deformations at the subatomic level for the primary mirrors \citep{2016SPIE.9904E..2DM}. This is why {\it Gaia} included one of the most precise metrology systems ever flown: the Basic Angle Monitoring (BAM) \citep{2012SPIE.8442E..1RG,2013SPIE.8863E..0GG,10.1117/12.2309016}. It is a laser interferometer projecting a Young-like fringe pattern for each telescope Field of View (FoV1 and FoV2) onto a red-enhanced CCD as those used by the Red Photometer (RP) and Radial Velocity Spectrometer (RVS). The design rules are summarized by \citet{2014SPIE.9143E..0XM}. Each interferogram can be considered a fixed artificial star. FoV1-FoV2 relative changes in the {\it Gaia} Along-Scan (AL) direction are a proxy to Basic Angle variations and are thus a key ingredient in the astrometric solution. BAM data, their role in the AGIS astrometric solution, the connection to real Basic Angle variations and significant corrections are described extensively, see e.g. \citet{LL:LL-105,LL:LL-111,LL:LL-114,LL:LL-118,LL:LL-130,2016A&A...595A...4L,2018A&A...616A...2L,2021A&A...649A...2L,DR4-DPACP-208}. In this paper, we will provide additional insight comparing the BAM against the One-Day Astronomical Solution (ODAS) produced during daily operations \citep{ODAS}.

\begin{figure}
\begin{center}
\includegraphics[width=\hsize]{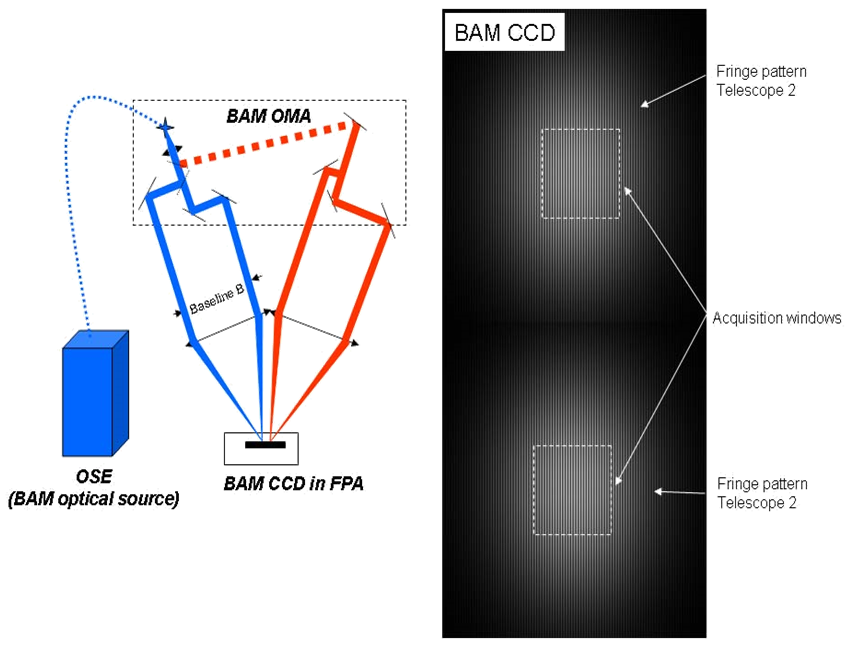}
\end{center}
\caption{Basic Angle Monitor operating principle. It shows a schematic view of the Optical Source and Electronics (OSE), the two optical benches (blue and red optical paths) of the Opto-Mechanical Assembly (OMA) feeding each telescope and projecting two interference patterns on the focal plane, and the windowing applied to retrieve and downlink the highest signal portions. Image courtesy of Airbus DS.
\label{fig:bamOverview}}
\end{figure}

Figure~\ref{fig:bamOverview} provides a functional view of the BAM operating principle. A laser beam is produced by the Optical Source and Electronics (OSE) device, and injected into the BAM via an optical fiber. The BAM itself is composed of two optical benches that collimate, polarize and split the input light into four beams. Two of them are injected onto each telescope primary mirror, producing two interference patterns on the same CCD. A rectangular, almost square, window containing the higher signal portion for each telescope is acquired and downlinked. The operations and daily quick-look analysis are explained in \citet{2016A&A...595A...3F,FL_Paper}. {\it Gaia} Data Release 4 (DR4) provides access to BAM data for the first time to the general public.

The extreme BAM precision makes it sensitive to most payload changes (deformations, temperatures, discontinuities). Unsuspectedly, this converted the BAM data into a primary diagnostic for many onboard events. Some of them have already been discussed \citep{2014SPIE.9143E..0XM,2016SPIE.9904E..2DM,FL_Paper}, while new aspects are presented in this paper.

The structure of this paper is as follows. Sect.~\ref{sect:dr4Data} presents the data set. Sect.~\ref{sect:analysis} explains how to retrieve Line of Sight (LoS), and thus angular, information out of the raw data. In terms of data processing levels\footnote{\url{https://www.earthdata.nasa.gov/learn/earth-observation-data-basics/data-processing-levels}}, it presents the algorithms to produce level 1 out of level 0 products. Sect.~\ref{sect:BA:ODAS} shows how to estimate Basic Angle variatious using stellar astrometric data. Sect.~\ref{sect:Results} contains a detailed analysis on many key aspects of the Basic Angle variations observed during operations. Finally, Sect.~\ref{sect:discussion} provides the discussion and conclusions.


\section{DR4 BAM data \label{sect:dr4Data}}

The data are accessible via the Archive TAP table {\tt bam\_observation} and the bulk download repository\footnote{\url{https://cdn.gea.esac.esa.int/?prefix=Gaia/gdr4/}}. Table~\ref{tab:dataModel} lists all fields, together with their description, data type and dimensionality. The most relevant ones are the following four. First, {\tt bam\_id} is an unique identifier for each table row constructed following the same rules as {\tt transit\_id} for all kinds of {\it Gaia} epoch data. Second, {\tt acq\_time} is the OBMT {\it Gaia} time stamp in ns. Third, {\tt fov} is the telescope Field of View (0: FoV1, also called Preceding, P; 1: FoV2, also called Following, F). Fourth, {\tt samples} is the array field storing 80,000 16 bit samples in read-out order (row by row, lowest ACross-scan (AC) coordinate first). It corresponds to a window of 1,000~AL $\times$ 80~AC samples. Note most data are acquired with a periodicity of 23.5~s (18.9~s integration plus 4.6~s read-out) for each field of view. The remaining fields, namely {\tt solution\_id}, {\tt sw\_cmd\_ack}, {\tt num\_packets} and {\tt ccd\_row} are mostly useful for debugging purposes and can be safely ignored in DR4. For example, {\tt ccd\_row} is always 1 because DR4 only contains data acquired with the BAM nominal laser.

\begin{table}
\caption{BAM observation data model. \label{tab:dataModel}}
\scriptsize
\begin{center}
\begin{tabular}{lll}
\hline
Name                & Description                                      & Type  \\
\hline
{\tt solution\_id}  & Solution Identifier                              & long  \\
{\tt bam\_id}       & Unique identifier of the BAM Measurement         & long  \\
{\tt acq\_time}     & Acquisition time (OBMT)                          & long  \\
{\tt sw\_cmd\_ack}  & Commands acknowledged                            & byte  \\
{\tt num\_packets}  & Number of SP4 packets composing this Observation & byte  \\
{\tt ccd\_row}      & Row of BAM CCD                                   & byte  \\
{\tt ac}            & AC position of the window                        & short \\
{\tt fov}           & FoV associated with this BA measurement          & byte  \\
{\tt samples}       & BAM pattern                                      & int[80000]   \\
\hline
\end{tabular}
\end{center}
\end{table}

The time interval 2018-03-13T00:00:00 -- 2018-03-13T12:00:00 UTC is representative of stable routine observations and will be used as a reference for several analyses in the following. The {\it Gaia} OBMT decoder\footnote{\url{https://gaia.esac.esa.int/decoder/obmtDecoder.jsp}} has been used for approximate OBMT-UTC time transformations.

In this paper, the $x$ and $y$ axis will be defined as following the AL and AC directions, respectively. Samples are rectangular, with the AC size being 12 times as large as in AL. This means the 80~AC samples roughly cover the same CCD length as the 1,000~AL ones. The BAM was operational and acquired data for the whole duration of the {\it Gaia} mission. The only exceptions are a few spacecraft safe modes where the payload was inactive. It thus provided metrology and diagnoses even when {\it Gaia} was not in science aquisition mode (e.g. commissioning, onboard tests, VPU, CCD or electronic issues, etc.). In particular, there are {\tt bam\_observation} within most bad time intervals reported in the {\tt gaia\_gap} table.

\section{Data analysis}\label{sect:analysis}

Different algorithms to analyse BAM data were tested before launch. Amongst them, we can find Fourier transform, direct fit and cross-correlation (CC). The objective was to combine a good precision, reaching the Cram\'er-Rao lower bound (CRLB, see Sect.~\ref{sect:analysis:comparisonPrecision}), and minimum systematic errors below the $\sim$$\mu$as {\it Gaia} accuracy floor. Fourier transform was discarded very early due to its large systematics. 

Sect.~\ref{sect:analysis:python} presents a complementary Python software to this paper implementing both selected algorithms, together with some auxiliary methods and classes. Sect.~\ref{sect:analysis:cosmics} explains the need to clean for cosmic rays and the procedure used for that purpose. Sect.~\ref{sect:analysis:fm} presents the forward model data reduction, while Sect.~\ref{sect:analysis:cc} does the same for cross-correlation. Finally, Sects.~\ref{sect:analysis:comparisonFringePosition} and  \ref{sect:analysis:comparisonPrecision}
compare them in terms of the fringe shifts retrieved and their precision.

\subsection{Python software}\label{sect:analysis:python}

An integral companion to this paper is the associated Python code, available at GitHub\footnote{\url{https://github.com/esa/gaia-basic-angle-monitor}}. It is composed of two elements: the library module ({\tt bam\_processing.py}) and the Jupyter notebook {\tt bam\_observation\_analysis.ipynb}. Together, they show how to reproduce many results and plots in this article, including the analysis of the 12-hour reference period and 41 hours of a strong solar flare. A selection of key relevant classes and methods in the library are:

\begin{itemize}
    \item {\tt BamObservation} class. High level representation of a {\tt bam\_observation} providing access to processing methods (CCD reduction, fringes forward modeling and cross-correlation).
    \item {\tt read\_bam\_observation\_fits\_file}. Converts archive output into {\tt BamObservation}.
    \item {\tt bam\_observation\_cosmics\_filter}. Cleans cosmic ray traces from a collection of {\tt BamObservation}.
    \item {\tt parallel\_fit\_bam\_observations\_forward\_modeling} and {\tt parallel\_fit\_bam\_observations\_cross\_corre\-lation}. Multithread fringe fitting using both algorithms.
    \item {\tt get\_psf\_centroid\_location\_precision}. LoS information estimate based on the CRLB applied on sampled data.
    \item {\tt bam\_observations\_cosmic\_filter\_files, process\_fm\_bam\_observation\_files} cosmic ray cleaning and forward modeling fit for bulk download repository parquet files. 
\end{itemize}

\subsection{Cosmic rays}\label{sect:analysis:cosmics}

Multiple cosmic rays are recorded by each BAM frame. They introduce noise in the centroiding algorithms and reduce the overall precision. The following procedure has been applied to remove the most energetic ones:
\begin{enumerate}
    \item The samples for each {\tt bam\_observation} have been converted into electrons applying a simple CCD reduction based on a constant bias and a linear gain.
    \item A running median average is computed in the time domain with a radius of $\pm$3 interferograms ($\pm$70.5~s for typical acquisitions without gaps).
    \item The quadratic sum of the Poisson shot noise plus the Gaussian read-out noise is estimated for each sample.
    \item Samples with an absolute difference between the total electron count and the median above a threshold (default: 4.5$\sigma$) are replaced by the median.
\end{enumerate}

\begin{figure}
\begin{center}
\includegraphics[width=\hsize]{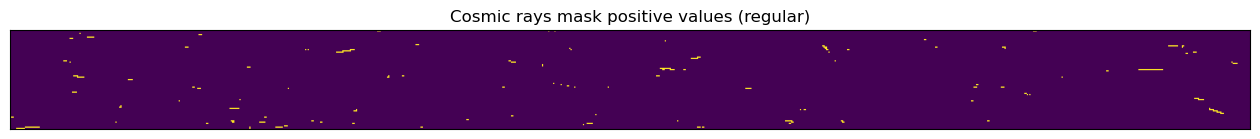}
\includegraphics[width=\hsize]{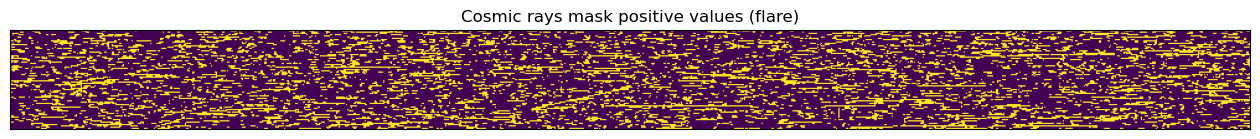}
\includegraphics[width=\hsize]{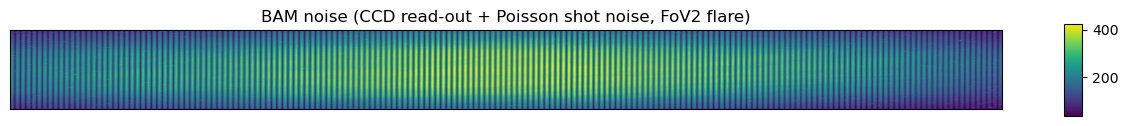}
\end{center}
\caption{Samples affected by cosmic rays. Top and middle plot show masks identifying which samples are affected by particle hits for a regular frame and one acquired on a solar flare peak. The bottom plot shows the typical detection noise, dominated by the interferogram's Poisson photon shot noise. It is quite inhomogeneous and explains why the trace of particular cosmic rays is sometimes interrupted while passing through a fringe maximum, where the noise is much higher than in valleys.
\label{fig:bamCosmicAffectedSamples}}
\end{figure}

The code is based on standard Python libraries and provides good performance: about 16~s of execution time for 12~hr of data in a regular laptop. It provides a good balance between recovering most of the precision and not altering significantly the original data. Arrays with the subtracted cosmic ray electrons and the noise for each pixel are optionally returned. We note that these are particularly useful to study the L2 radiation environment and can be compared with AF/XP/RVS and onboard counter diagnostics, see \citet{kirsch2018,crowley_2026}.
Figure~\ref{fig:bamCosmicAffectedSamples} shows the filtered samples with values larger than the running median for a frame in the reference 12~hour period and one observation taken at the peak of a solar flare in 2017-09-10. The solar flare is recorded in the {\tt gaia\_gap} table as the only entry having {\tt reason = 'Solar flare'}. The total gap duration is 41 hours. The {\tt bam\_observation} covering that range, plus the two hours before have been retrieved. Only 5~min of data have been downloaded for every hour to avoid downloading and processing too much data. The corresponding ADQL query is provided below for reference on how to partially sample a large time interval.

{\footnotesize
\begin{verbatim}
select *
from gaiadr4.bam_observation
where acq_time between 122065200000000000
    and 122212800000000000
  and (mod((acq_time / 300 / 1000000000), 12) = 0)
order by acq_time
\end{verbatim}
}

The differences are remarkable. While only 0.44\% of the samples need median substitution in a quiescent frame, up to 30\% can be affected in a severe radiation environment. The detection noise, driven by the median fringe Poisson electron shot noise, is unaffected, though. We note that it is very spatially inhomogeneous due to the fringes, resulting in some cosmic ray traces appearing interrupted close to fringe (and photon noise) maxima when detected by this simple algorithm.

\begin{figure}
\begin{center}
\includegraphics[width=\hsize]{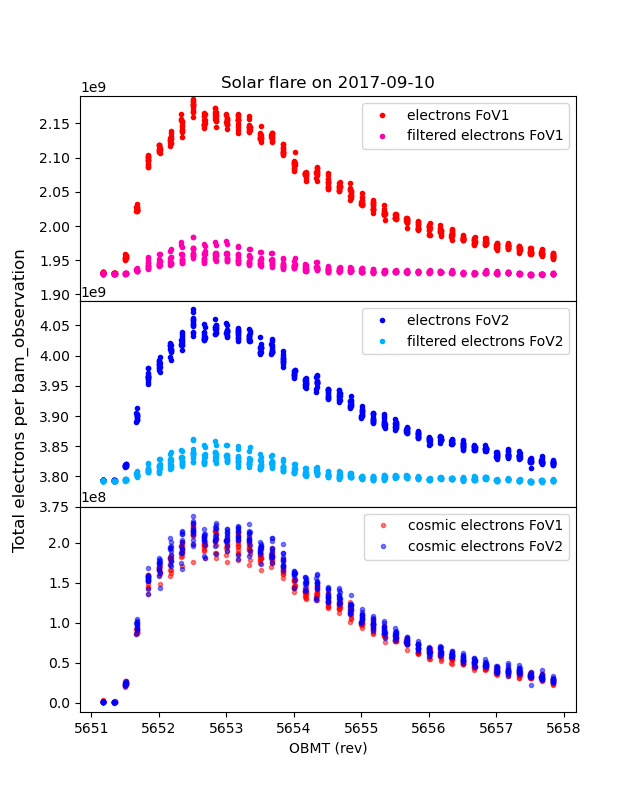}
\end{center}
\caption{Evolution of the solar flare of September 10, 2017. The total number of electrons per frame and those remaining after cosmic ray cleaning are shown as a function of time for the preceding and following fields of view in the top and middle panel, respectively. We note that the cleaning is imperfect, leaving noticeable residuals. The bottom panel shows the difference, i.e. the number of electrons attributed to the cosmic rays. The agreement between both fields of view is remarkable.
\label{fig:solarFlareEvolution}}
\end{figure}

The total number of collected electrons before and after cosmic rays filtering, together with its difference are displayed as a function of time in Fig.~\ref{fig:solarFlareEvolution}. Several things can be observed. First; the flare signal is very clear, it is detectable even after the gap is declared finished and could potentially be studied for longer. Second, the cosmic cleaning is imperfect for such strong events, a small residual is apparent in the filtered results at the flare peak. Third, the results for both fields of view are consistent, although the photon noise is different. Fourth, the data could have been smoother if the whole timeline would be analyzed, due to increasing errors on the cosmic ray estimates at the borders of each 5~min sub-interval (median filter border effect).

\begin{figure}
\begin{center}
\includegraphics[width=\hsize]{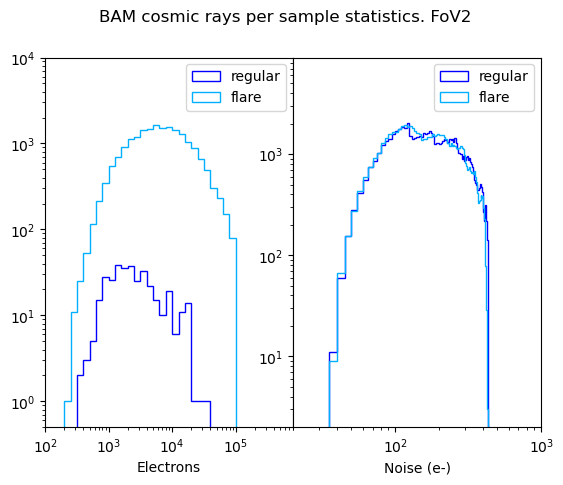}
\end{center}
\caption{Cosmic rays statistics. The left panel shows the number of electrons per sample and frame affected by cosmic rays for the reference time interval and for the solar flare peak in September 10, 2017. The differences are remarkable, both in sheer number and in intensity: the flare contains much more saturated samples. The right panel shows the noise estimate per sample. It spans about an order of magnitude, for samples close to minima or maxima in the interferogram. Appropriate filtering provides good estimates even when severely affected by a solar flare.
\label{fig:bamCosmicRayStatistics}}
\end{figure}

Two per-sample statistics are provided in Fig.~\ref{fig:bamCosmicRayStatistics} for the quiescent and flare-affected frames shown in Fig.~\ref{fig:solarFlareEvolution}: electrons and fringe noise. It can be appreciated that the solar flare not only multiplies the number of affected pixels by about a hundred, but is producing many saturated samples due to more energetic particles. On the other hand, the median filter is robust enough to correctly estimate the underlying interferogram Poisson noise floor, which is basically unchanged.

\subsection{Fit: forward modelling}\label{sect:analysis:fm}
 
This technique consists of using a mathematical model to fit the BAM interferograms. The problem is reduced to finding the model parameters minimizing the differences between the observations and the model. The Levenberg-Marquardt non-linear local optimiser is used to find the optimum parameter values. One such variable is the location of the reference fringe in the middle of the image and the others are nuisance parameters. Maximum-likelihood performance can be obtained using appropriate weights based on the noise per sample. This method is much slower than e.g. cross-correlation (see Sect.~\ref{sect:analysis:cc}). On the other hand, it has the flexibility to improve the fit by increasing the number of parameters. In practice, an equilibrium is required to provide results in a reasonable time and avoid overfitting.

\begin{figure}
\begin{center}
\includegraphics[width=\hsize]{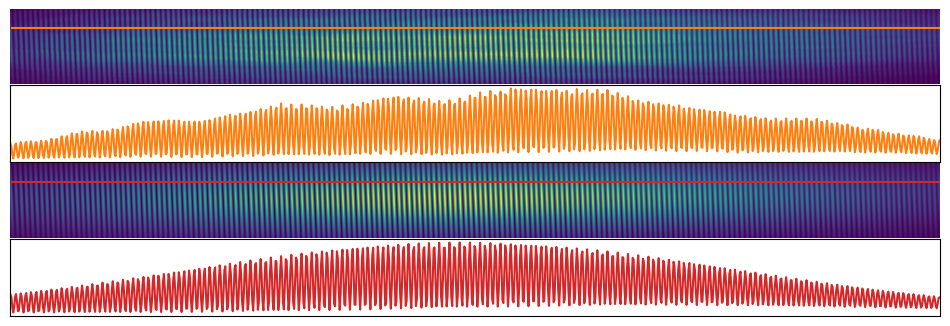}
\end{center}
\caption{Real and modeled BAM interferogram for FoV1. The top two panels show the background-subtracted acquired fringes, while the bottom two provide the model fit. Both the 2D frame and a cross section in the $x$-AL direction are provided for each interference image. The frames subtend an almost square area on the CCD, because the samples are 12 times longer in the (vertical) AC direction. The fringes are not perfectly vertical but slightly slanted. The Gaussian model cannot reproduce additional low frequency modulation present in the real data.
\label{fig:bamNonGaussianity}}
\end{figure}

Forward modeling was used for the BAM daily monitoring \citep{2016A&A...595A...3F,FL_Paper}. It uses a physically inspired analytical function used by Airbus Defence \& Space in pre-launch studies. It is based on the interference of two perfect Gaussian beams, represented by the Gaussian centre coordinates, waist size and peak intensity. It is complemented by an additive constant, the fringe period and the reference fringe, which is a straight line characterised by its position in the focal plane and the angle with respect to the AC axis. Note it does not consider optical aberrations. The model provides the number of photons collected by a sample and its derivatives with respect to the eleven independent variables. See Appendix~\ref{appendix:forwardModelMaths} for the mathematical formulation. The noise model uses two components: Poisson shot noise and CCD read-out noise. An example of real and modeled BAM data for FoV1 in the reference time period is shown in Fig.~\ref{fig:bamNonGaussianity}.

\subsubsection{Initial guess}

The forward model algorithm is very sensitive to the initial guess values provided for each variable. Depending on the choice, it can produce sensible results, fail convergence or even produce aliased results when the reference fringe position is more than half a period away. It was handled during the mission using a look-up-table with a set of eight initial values and their corresponding validity time intervals (four per field of view). Being so small, it is directly included in the code as the Pandas DataFrame {\tt BAM\_VARIABLES\_GUESS\_FORWARD\_MODELING}.

\subsection{Fit: cross-correlation}\label{sect:analysis:cc}

\subsubsection{Non-Gaussianity}

Real BAM interferograms approximately resemble the idealised forward model proposed in Sect.~\ref{sect:analysis:fm}. However, they are quantitatively very different. That is, the model does not accurately reproduce the actual data. The most obvious difference is the deviation with respect to a perfect Gaussian envelope. Figure~\ref{fig:bamNonGaussianity} shows e.g. a clearly non-Gaussian AL BAM profile for FoV1. The fringes are also non-plane parallel if analyzed in detail. There are also low spatial frequency modulations. The origin of such departures from the idealised model is unknown. See \citet{2016SPIE.9904E..2DM} for additional details.

\subsubsection{Motivation}

Cross-correlation is a technique used to determine constant offsets between two functions without the need to use a mathematical model. It has been used to derive model-free radial velocities by comparing observed spectra to templates \citep[see e.g.][and references therein]{1994A&A...287..338N,1996A&A...305..146G,2007AJ....134.1843A}. It thus seems appropriate to determine minute shifts between BAM patterns. In fact, it is one key ingredient in the Basic Angle variation correction applied during the global astrometric solution \citet{2018A&A...616A...2L,2021A&A...649A...2L,DR4-DPACP-208}

\subsubsection{Mathematical formulation \label{sect:maths}}

The cross-correlation $f \star g$ of the continuous complex functions $f$, $g$ \citep[see e.g.][]{rabiner1975theory} is given by:
\begin{equation}
  (f \star g)(t) = \int_{-\infty}^\infty f^*(\tau) g(t+\tau) d\tau
\end{equation}
where $t$ is the continuous offset between the functions. For discrete real functions, we can remove the complex conjugate and the integral becomes a sum
\begin{equation}
  (f \star g)(n) = \sum_{-\infty}^\infty f(m) g(n+m)
\label{eq:crossCorrelationDirect}
\end{equation}
where $n$ is the integral offset between the functions. It can have positive and negative values. For uniformly sampled functions, the cross-correlation can be computed directly as in eq. \eqref{eq:crossCorrelationDirect} or using the discrete Fourier Transform. Direct estimate is preferred for the BAM, because only a small number of offsets $\{n_i\}$ are needed, as shown below. To avoid smearing, partial cross-correlations are computed CCD column by CCD column and added afterwards. We note that this is possible because the offset is identical for all lines, even if the interferogram phase is different.

The cross-correlation of two similar functions, displaced by a given offset $x_0$ on the $x$-axis, has a maximum at $x_0$. Usually, the cross-correlation only shows a sharp isolated peak in the neighbourhood of $x = x_0$. This property is very useful determining astronomical radial velocities.

The BAM, however, poses an additional difficulty, because for two cosine functions, $f(x)$ and $g(x)$, defined in the interval [-A,A] with an offset $x_0$
\begin{equation}
  f(x) = \cos\frac{2 \pi x}{L}
\end{equation}
\begin{equation}
  g(x) = \cos\frac{2 \pi (x - x_0)}{L}
\end{equation}
the cross-correlation is:
\begin{equation}
  (f \star g)(x) \propto \cos\frac{2 \pi (x - x_0)}{L}
\end{equation}
That is, the central peak is not isolated anymore, but surrounded by satellite harmonic secondary maxima. The amplitude of the secondary peaks is increasingly smaller as compared to that of the main one because of the limited size of the interferograms. The central peak $p(x)$ is thus fitted by a simple cosine function including the scale and offset terms $A$ and $B$.
\begin{equation}
  p(x) \simeq A + B \cos\frac{2 \pi (x - x_0)}{L}
\end{equation}
That is, the cross-correlation fit simultaneously provides an estimate for the centroid shift $x_0$ and the fringe period $L$ along the $x$-AL axis. The big advantage is that it is model-free, reducing systematics. The downside is less information is retrieved. The method uses the partial derivatives of each parameter, but their formulation is trivial and are not included in this paper.

$L$ is proportional to the laser wavelength $\lambda$ and the focal length $f$ and inversely proportional to the interferometer baseline $B_I$. Variations of $f$ are particularly important for the astrometry, but difficult to disentangle from changes in the wavelength due to mK temperature variations during each spacecraft revolution \citep{2016SPIE.9904E..2DM}.

\subsubsection{Discontinuities and reference pattern}

The cross-correlation's key advantage of reduced model bias depends on the underlying average interferogram being constant. Thus, updates on the reference are needed to account for slow instrument and payload drifts or in case of disruptive events, such as telescope refocus or decontamination. That is, the data need to be processed in chunks using different references and cross-calibrated to a common origin.

\begin{figure}
\begin{center}
\includegraphics[width=\hsize]{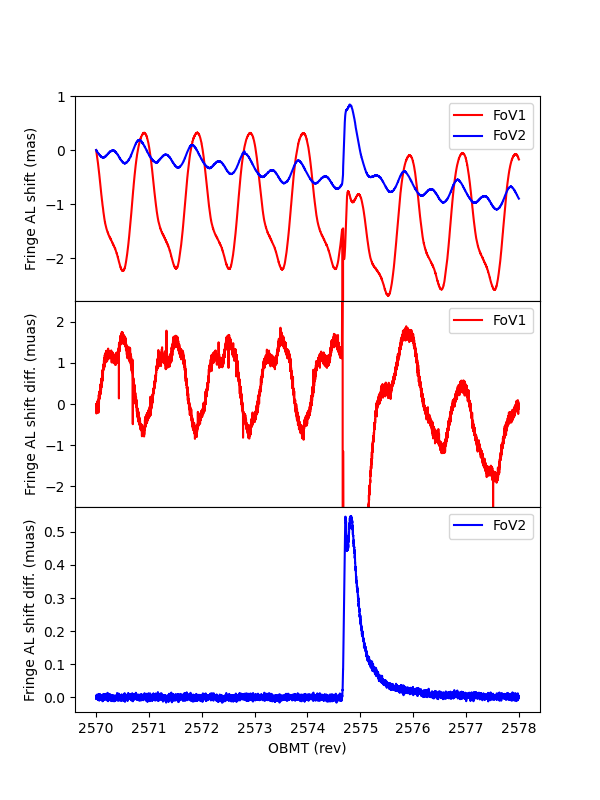}
\end{center}
\caption{BAM systematics introduced by telescope 1 refocus on August 3, 2015. Top: The discontinuity in the LoS for FoV1 is apparent, while FoV2 is only affected by a transient exponential. Middle and bottom: Differences in the LoS obtained using reference interferograms at the beginning and end of the two days time range for FoV1 and FoV2, respectively. FoV1 displays both a big transient and a periodic systematic error, while FoV2 just has a very small transient.}
\label{fig:telescopeRefocusFov1}
\end{figure}

Figure~\ref{fig:telescopeRefocusFov1} shows the aftermath of the FoV1 refocus on August 3, 2015 (recorded in {\tt GaiaGap}, {\tt reason = 'Refocus (preceding FoV)'}. In this case, the reference patterns are spaced by eight revolutions (two days), to avoid the settling time after refocus. The results are different for each telescope. FoV1, the one refocused, shows two types of systematic error: a periodic component, of $\sim$2~$\mu$as amplitude, and a big transient of large amplitude and $\sim$1~rev exponential attenuation constant. On the other hand, FoV2 just displays a much smaller transient of $\sim$0.55~$\mu$as amplitude and similar exponential time constant. The exponential change in FoV2 was driven by the activation of the mirror drive electronics and consequent thermal changes at the back of the focal plane. It is remarkable that even for such a big discontinuity, the affected telescope just shows a few $\mu$as of systematic error on the periodic component, which vanishes anyway after the gap is accounted for and the reference pattern updated.

\subsection{Algorithm comparison: fringe position}\label{sect:analysis:comparisonFringePosition}

\begin{figure}
\begin{center}
\includegraphics[width=\hsize]{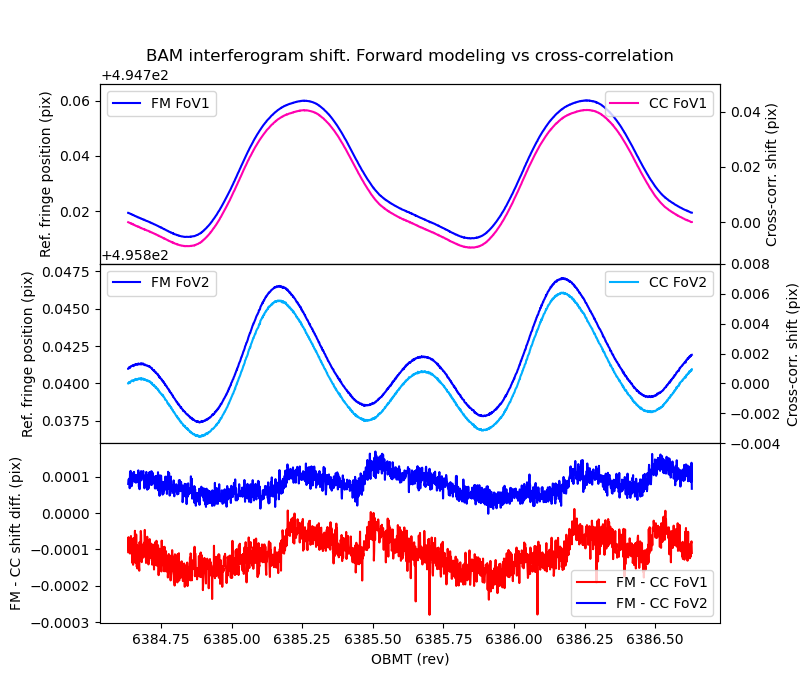}
\end{center}
\caption{BAM interferogram shift algorithms. Fringe shift fit results for both methods (forward modeling and cross-correlation) are shown for the preceding and following fields of view in the top and middle panels, respectively. Differences plus an arbitrary offset are shown in the bottom panel. They are at the level of $\sim$100~$\mu$pix = 6~$\mu$as.
\label{fig:bamInterferogramShift}}
\end{figure}

Forward modeling and cross-correlation produce similar LoS results, and thus Basic Angle results down to the sub-mas level. However, they are different when reaching the $\mu$as floor needed by {\it Gaia}. Figure~\ref{fig:bamInterferogramShift} provides a comparison for the reference 12-hours time interval. The differences cannot be appreciated by eye but only by subtraction of both curves, revealing several systematic patterns at the level of up to 6~$\mu$as. Cross-correlation has been selected for the global astrometric solution to avoid the bias introduced by the forward model not being able to fully reproduce the observations. However, the forward model was used in the daily FL analysis due to its simplicity (data can be analyzed atomically) and additional diagnostic parameters \citep{FL_Paper}.

\subsection{Algorithm comparison: precision}\label{sect:analysis:comparisonPrecision}

Basic angle determination precision is limited by the intrinsic centroiding information $\sigma_\eta$ contained in each interferogram. It can be estimated applying the CRLB to sampled images, as shown by \citet{1978moas.coll..197L, LL:2004BASNOCODE, FL_Paper}:

\begin{equation}
  \sigma_\eta = \frac{1}{\sqrt{ \displaystyle\sum_{k=0}^{n-1} \frac{ (S'_k)^2 }{r^2 + S_k} }}
\end{equation}
where $S_k$ is the 2D interferogram in electrons without any background subtraction, $k$ is a running number over all samples. $S'_k$ is the derivative of $S_k$ with respect to the AL pixel coordinate and $r$ is the read-out noise (in electrons). The units of $\sigma_\eta$ are AL pixels. They can be converted to angles (e.g. $\mu$as) multiplying by the AL plate scale (angular pixel size projected on the sky). The true derivatives are not accessible, so pixel-to-pixel estimates are used. There are three choices for every sample $k$, with $k+1$ and $k-1$ meaning the following and preceding AL sample. 

\begin{eqnarray}
    S'_{k,{\rm left}} = S_k - S_{k-1} \\
    S'_{k,{\rm center}} = \frac{S_{k+1} - S_{k-1}}{2}\\
    S'_{k,{\rm right}} = S_{k+1} - S_k \\
\end{eqnarray}

\begin{figure}
\begin{center}
\includegraphics[width=\hsize]{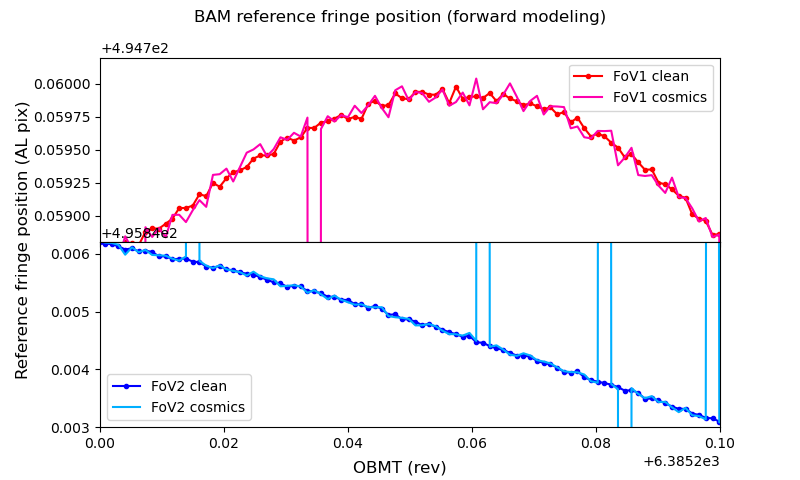}
\end{center}
\caption{Cosmics and fringe fitting. The reference fringe position is shown for a 36~min time interval of BAM data. It has been fitted using forward modeling with and without cosmic rays cleaning. The top and bottom plots provide results for FoV1 and FoV2, respectively. The filtered data provide higher precision and remove outliers.
\label{fig:bamCosmicsFringeShift}}
\end{figure}

Previous experience with First Look shows the center derivative tends to provide a pessimistic CRLB estimate while the left and right derivatives tend to overestimate precision. Table.~\ref{tab:precisionEstimates} provides average CRLB estimates for all derivatives and both fields of view for the reference 12~hr interval. Estimates on the real dispersion of centroid data have also been added. They are computed as the standard deviation of the subtraction residuals between the measured fringe position and a low order polynomial fit. The time interval spans 36~min. Several things are apparent. First, the precision for FoV1 is smaller than for FoV2, in agreement with the lower electron count. Second, the true astrometric errors lie in between of the left-right and center derivative CRLB estimates, as expected from a maximum-likelihood solution. Third, forward modeling provides slightly better precision. Fourth, cosmic rays severely degrade centroiding precision and introduce many outliers, see Fig.\ref{fig:bamCosmicsFringeShift}.

The typical total Basic Angle precision estimate for a 5~min interval can be estimated as $\sim$0.62~$\mu$as. It is computed by multiplying the quadratic sum of the FoV1 and FoV2 cross-correlation uncertainties by the AL nominal plate scale of 58.9~$\mu$as/pix and dividing by the square root of 5~min over the duty cycle of 23.5~s. This figure is worse than the original precision requirement of 0.5~$\mu$as in \citet{LL:GAIA-EST-RD-00553}. The time needed to provide that average measurement was later relaxed to 15~min, in agreement with the measured performance. Note that detailed modeling of the BAM signal is needed to take advantage of this exquisite precision. For example, a simple analysis of the FoV1 periodic fringe shifts reveals slopes of about 10~$\mu$as per frame, comparable with the CRLB astrometric information per image quoted in Table~\ref{tab:precisionEstimates}.

\begin{table}
\caption{Fringe fitting precision estimates. Theoretical estimates based on the 
CRLB using three prescriptions for computing finite difference derivatives are given together with actual fits based on polynomial fit residuals (to remove the periodic variations). Both algorithms provide values within the theoretical limits when using cosmic-ray-filtered data. Forward modeling provides slightly better precision.
\label{tab:precisionEstimates}
}
\begin{center}
\begin{tabular}{lcc}
\hline
Precision estimate & FoV1 ($\mu$as) & FoV2 ($\mu$as) \\
\hline
CRLB left    & 1.72 & 1.13  \\
CRLB center  & 2.25 & 1.50  \\
CRLB right   & 1.72 & 1.13  \\
Forward modeling   & 1.59 & 1.18  \\
Cross-correlation  & 1.69 & 1.41  \\
CC with cosmics    & 6.40 & 4.24  \\
\hline
\end{tabular}
\end{center}
\end{table}

\section{The Basic Angle derived from the astrometric observations}\label{sect:BA:ODAS}
Apart from continuous monitoring of the Basic Angle (BA) by the dedicated BAM instrument, the BA can also be derived from the scientific observations themselves. This is due to the measurement principle of {\it Gaia}, i.e. the light from both FoV being projected on the same detectors in the  focal plane array (FPA) astrometric field (AF). This allows changes in the BA to be derived from the residual offsets between the sources from one FoV to those on the other FoV. However, since other parameters, such as the astrometric calibration, are also at play, this needs to be calibrated. During the operations of the satellite, this was done on a quasi-daily basis, by the One-Day Astrometric Solution (ODAS), see \citet{ODAS}. One output parameter of the ODAS is a result for the BA. 

This approach has both advantages and disadvantages. It can thus be viewed as complementary to the measurements with the BAM. Given that the ODAS-derived BA is directly yielded from the astrometric observations, it is much less prone to systematic issues, as it covers the actual path of the light in {\it Gaia}'s instrumental assembly, and does not add additional light paths inside the BAM instrument, which can also be subject to gradual changes. Thus, in the long term, the ODAS BA is much more reliable than that obtained via the BAM. On the other hand, an ODAS solution is typically only made once a day, which means that this is its temporal resolution. The BAM delivers values every 23.5~seconds. This means that it is by far more sensitive to short-term changes in the BA. In Sect.~\ref{sect:Results:BA-longterm}, we discuss the differences between the two BA determinations.   

\section{The BA during {\it Gaia} operations}\label{sect:Results}
In this section, we describe the main findings related to the BA during the mission, both short-term and long-term. This includes
effects inherent to the spacecraft or the measuring device itself, as well as outer disruptive and gradual ambient influences. In \citet{FL_Paper}
some of these phenomena are described in a broader context, i.e. not focussing on the BA alone. It is to be understood that the BA is not something isolated but is affected by all or most forces acting on the spacecraft. 
\subsection{Seasonal variations}\label{sect:Results:seasonal}

\begin{figure}
    \centering
    \includegraphics[width=\linewidth]{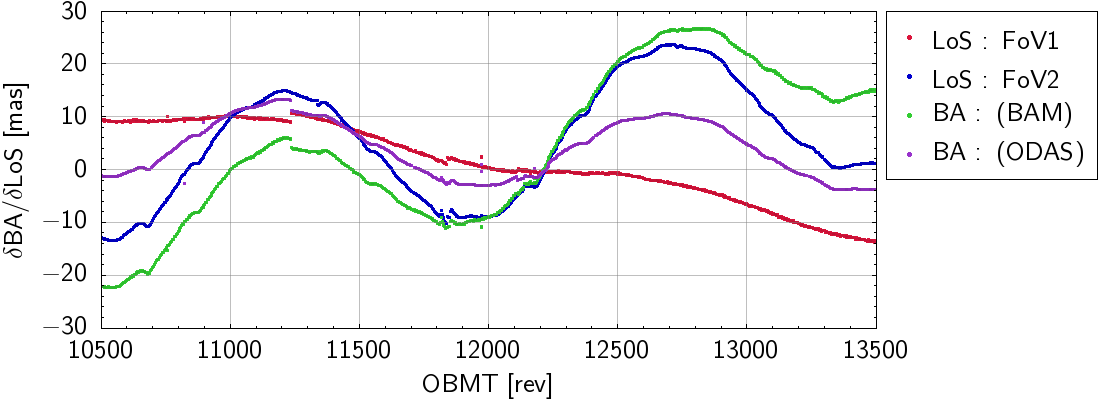}
    \caption{Seasonal variations of the Basic Angle. The fringe phase (LoS) variations are depicted in red (FoV1) and blue (FoV2) respectively, while the resulting BA is in green. For comparison the ODAS-derived BA is shown in purple. All curves have been shifted to be zero at OBMT=12200~rev for reasons of comparability. We note that the BAM derived data is shown with a temporal resolution of one FL-day, i.e. the same as for the ODAS. }
    \label{fig:BA_season.fig}
\end{figure}
Like the whole {\it Gaia} satellite, the BA is subject to variations of the solar influx. The distance between {\it Gaia} and the Sun varies annually due to the ellipticity of Earth's orbit, with the variations due to {\it Gaia}'s Lissajous orbit around the Sun-Earth L2 points added. The influx of solar light varies correspondingly, being highest in early January and lowest in early July of each year. 

Figure~\ref{fig:BA_season.fig} shows a time interval that spans about two years. The seasonal pattern can be clearly seen. However, the stark difference in the amplitudes of the seasonal variations between the two fringe phases\footnote{We note that the fringe phase and its variations is directly linked to changes in the two lines of sight, and the two terms are often used interchangedly. Here we mostly use the term fringe phase, as it is closer to the direct measurements. } is striking. FoV1 is comparatively little affected, while FoV2 shows the bulk of the seasonal variations. The amplitude of the ODAS-derived value is also pronounced but significantly lower than that of the BA measured with the BAM.
The likely explanation for this finding lies in the additional light-path inside the BAM instrument, i.e. instrumental artefacts.

\subsection{Short-term thermal effects}\label{sect:Results:T_shortterm}
Like other {\it Gaia} parameters, the BA had shown itself to be rather sensitive to sudden temperature changes. These can occur due to a change in the electronic configuration or an outer effect, such as a solar eclipse (by the Moon), or in some cases a micro-meteoroid (MM) impact. The recovery to a new stable situation is generally much more subtle and slow. An example of an eclipse, followed by a MM impact, both of which did have a thermal impact, is presented in \citet{FL_Paper}. The temporary shutdown of the detector control units (proximity electronic modules, which control a given detector, or the VPUs, controlling a whole row of detectors) are also known to leave a profound imprint on the temperatures and thus on the BA.
Like in the case of the seasonal variations, described in Sect.~\ref{sect:Results:seasonal}, the FoV2 branch is much more susceptible to such abrupt temperature changes than the other branch. 

On rare occasions, for example for tests during the commissioning phase, safe mode events (see \citet{FL_Paper}) and during the EOO phase in 2025, after the end of {\it Gaia}'s scientific observations, the 45$^\circ$ orientation with respect to the Sun got changed. The effects on the payload by the resulting differential changes in the temperature distribution are analysed in detail in Sect.~\ref{sect:Results:EOO}.
\subsection{Source density}\label{sect:Results:N}
\begin{figure}
    \centering
    \includegraphics[width=\linewidth]{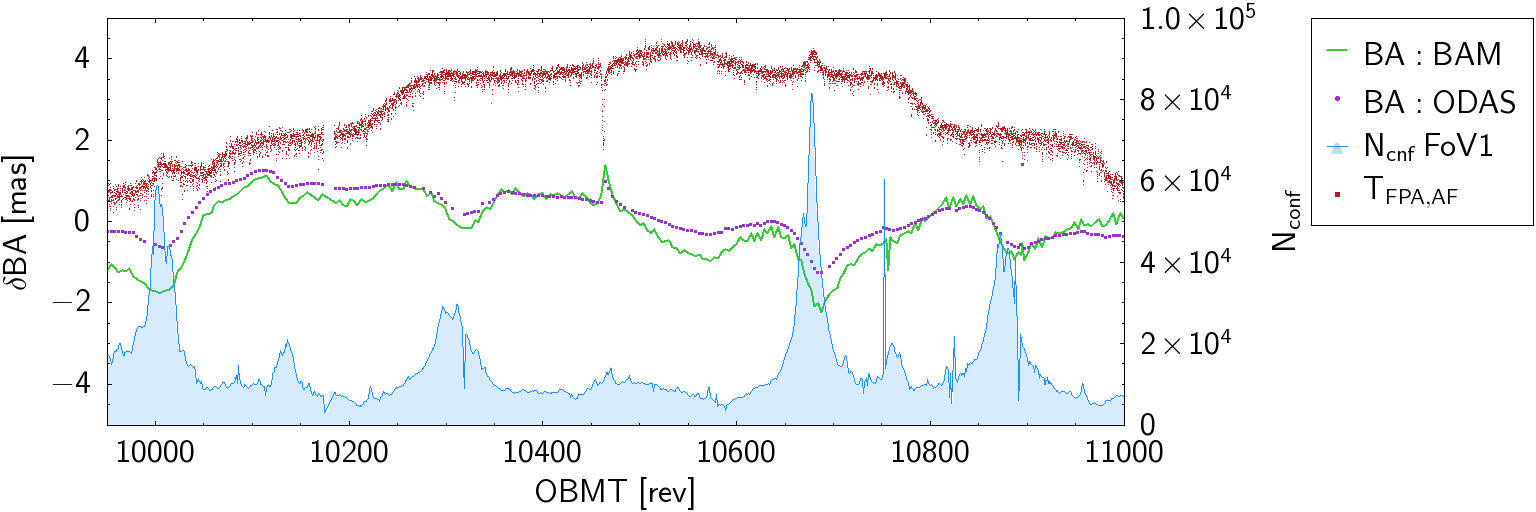}
    \caption{Influence of the average daily source density onto the BA. Shown are the de-trended BAs (seasonal and long-term variations removed) obtained from the BAM (green) and ODAS (purple) for the time interval of OBMT=9950 and 11000~rev, as well as the daily average source density (confirmed sources, FoV1, blue). The FPA temperature (AF sensor) is shown in brown.}
    \label{fig:BA_N.fig}
\end{figure}
It has been a well-known fact for some time that the average source density has an influence on parameters like the CRLB (see \citet{FL_Paper}), or the astrometric calibration, 
both parameters changing noticeably during Galactic plane scan (GPS) spikes. The main reasons for these changes are that in situations of high object detection densities, the background is higher due to more very faint sources below the detection threshold, source profiles being more contaminated by faint background objects, and that many more object windows were processed, resulting in more heat generated by the on-board electronics. The same effect is seen with  the BA, as shown in Fig.~\ref{fig:BA_N.fig}. This figure shows both versions of the BA, with their long-term and seasonal trends removed\footnote{We note that there will be some residual shorter-term trends, other than those caused by the source density, still present in the BA curves. The fit itself is less reliable near the edges of the time interval shown in Fig.~\ref{fig:BA_N.fig}.} While the general correlations between the BA and the spikes in the source density generally agree, looking closer, there are some striking observations to be made.
The peaks of source density, FPA temperature and BA do not exactly coincide. Especially, the BA curve trails the other two by a considerable margin. This contrasts to the fact that BA is very reactive to temperature changes; in some cases, such as the micro-meteoroid-impact (MM) described in \citet{FL_Paper}, a jump in BA can even be instantaneous.
Therefore a possible reason for this delay is that the gradual build-up of the average source density during a GPS peak led to an equally gradual increase in the heat generated by the data processing electronics. As this excess heat required a finite time to dissipate from the electronics into other parts of the payload, such as the OMA, the resulting changes in the BA lag somewhat behind.

\subsection{The long-term evolution of the BA}\label{sect:Results:BA-longterm}
\begin{figure}
    \centering
    \includegraphics[width=\linewidth]{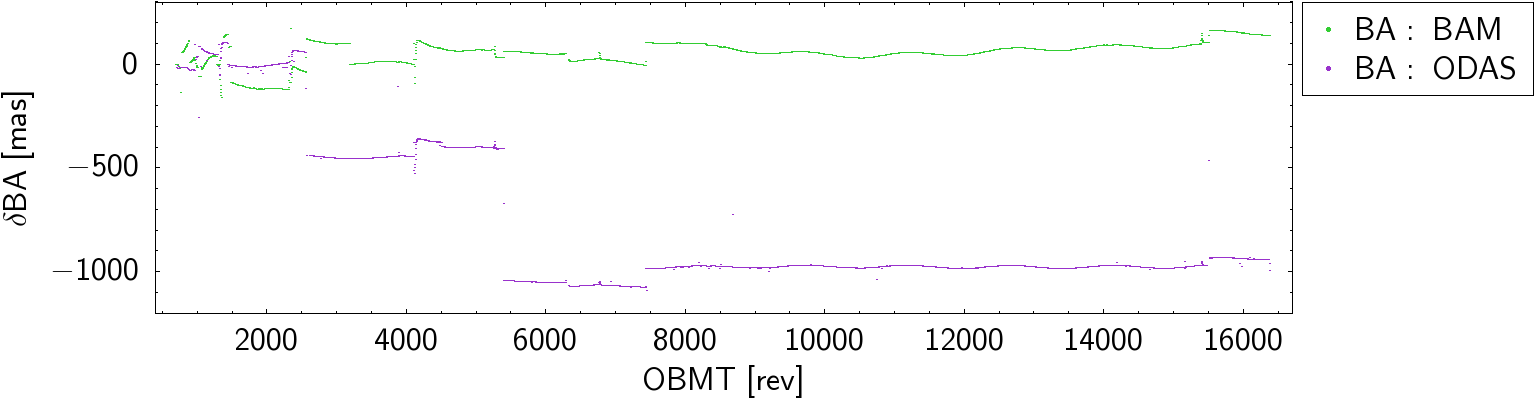}
    \includegraphics[width=\linewidth]{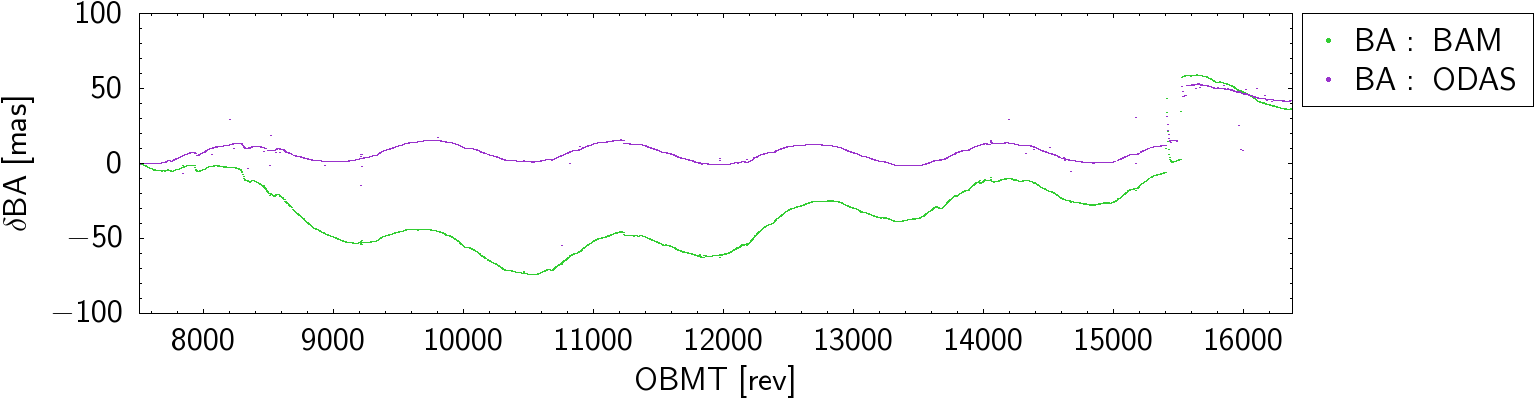}
    \caption{Long-term evolution of the BA as measured by the BAM and derived by ODAS. The BAM values are shown in green, the ODAS BA in purple. The upper panel covers the whole operational phase of the mission, while the lower one is a zoom-in covering only the part between OBMT=7500~rev and the EOO in early 2025, which was not affected by major interventions. In order to compare the data shown more readily the values shown in the lower panel have been shifted vertically to match at the left edge of the plot.}
    \label{fig:BA_longterm}
\end{figure}

Even in the supposedly stable surrounding of the Lagrange-L2 region, where {\it Gaia} conducted its observations, a spacecraft is subject to a harsh space environment, featuring for example temperature variations, radiation, and impacts from small objects.
All of these effects leave some kind of imprint on the payload, and thus also on the data it produces. A spacecraft itself has many components, which can influence its stability, such as the on-board electronics, or the propellant liquids. For a mission so sensitive to even minute structural changes, as {\it Gaia}, all influences need to be monitored in a precise way, so that the stability can be guaranteed, and all trends and glitches detected and quantified. This includes the BA, which is a critical part of the measurement principle of {\it Gaia}.

The Basic Angle did not only have to be known and monitored over the short-term, but the  long-term stability was also essential. As described in Sect.~\ref{sect:BA:ODAS}, the
BAM had been conceived as a short-term monitoring system. Therefore, for longer time-spans, the BA derived from the astrometric observations, for example from ODAS, should be a more reliable diagnostic tool. Figure~\ref{fig:BA_longterm} shows the comparison of the two BA determinations, i.e. via BAM and ODAS covering the entire operations of the satellite. The figure shows many similarities between the two, but also significant differences.

The large jumps in the BA at the times of major interventions into the payload, especially refocusings, are present in both outputs. However, the ODAS-derived BA has much larger amplitudes than the BAM results. The likely reasons for these differences lie in the principles of each method. ODAS, which directly measures the optical system, i.e. the orientation of the optical components, the focal length, the BA and the optical calibration, will record the true changes after such a manipulation. A refocus is a major intervention into any optical system, such as {\it Gaia}, and it results in wanted effects, i.e. the better focus, and unwanted consequences, such as small shifts in the alignment of the beam in respect of the detectors, etc. The BAM dynamic range, on the other hand, is limited by the interferogram being a harmonic function (period $\sim$5.5~pix, $\sim$320~mas). AL shifts similar or larger than half a period can fail to measure the total extent of the discontinuity or even produce aliased results, where the apparent reference fringe position moves backwards. 

To investigate the smaller details, such as individual events impacting the BA, and seasonal variations, we look at the second half of {\it Gaia} operations, which were much calmer in terms of the need of interaction with the payload, which means that the output is much less affected by disruptions. In fact, between 2019 and 2024, no significant interventions were carried out, apart from station keeping manoeuvres. This time interval is shown in the  lower panel of Fig.~\ref{fig:BA_longterm}. Here, the most striking difference seen is the 5-year-long sagging curve seen in the BAM BA, which is not present in that derived via ODAS. The seasonal annual variations are present in both, however the amplitudes of these oscillations are larger in the BAM measured values than in the ODAS values. For the latter the peak-to-valley amplitude is about 14~mas, while for the BAM they are $\sim24$~mas, thus almost twice as large. A possible explanation for this is the BAM has additional components through which the light travels, which are also subject to thermal expansion, which drives these seasonal variations. 

Smaller, shorter-scale phenomena, such as jumps (see Sect.~\ref{sect:Results:BA-jumps}), are remarkably similar. However, since the temporal resolution of ODAS is overwhelmingly worse than that of the BAM (see Sect.~\ref{sect:BA:ODAS}), the BAM trumps ODAS when looking for low amplitude jumps and other minor deviations. This especially applies to the majority of the occurrences described in Sect.~\ref{sect:Results:BA-jumps}. The vast majority of 0.2~mas amplitude jumps would be drowned out by the longer-term variations in the ODAS data. This shows how the BAM and direct astrometric measurements, such as those from ODAS, complement each other. The BAM shows phenomena on very short time-scales, i.e. up to less than 1 minute, for which a one-day solution, such as ODAS is in many cases almost blind, but is less reliable in the longer term, and for absolute values. 
\subsection{Jumps in the Basic Angle}\label{sect:Results:BA-jumps}
\begin{figure}
    \centering
    \includegraphics[width=\linewidth]{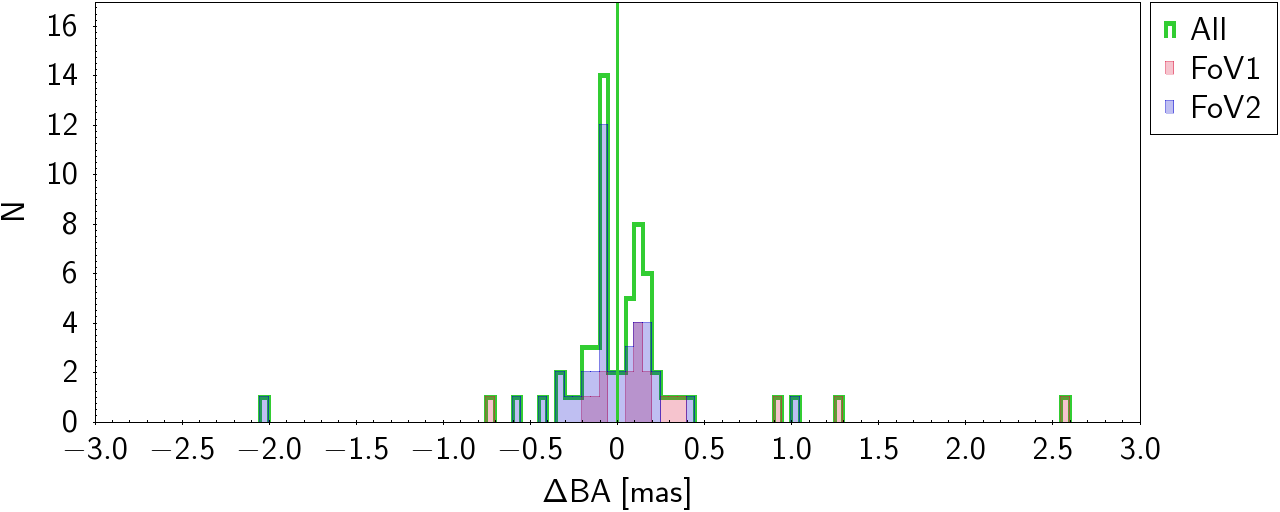}
    \includegraphics[width=\linewidth]{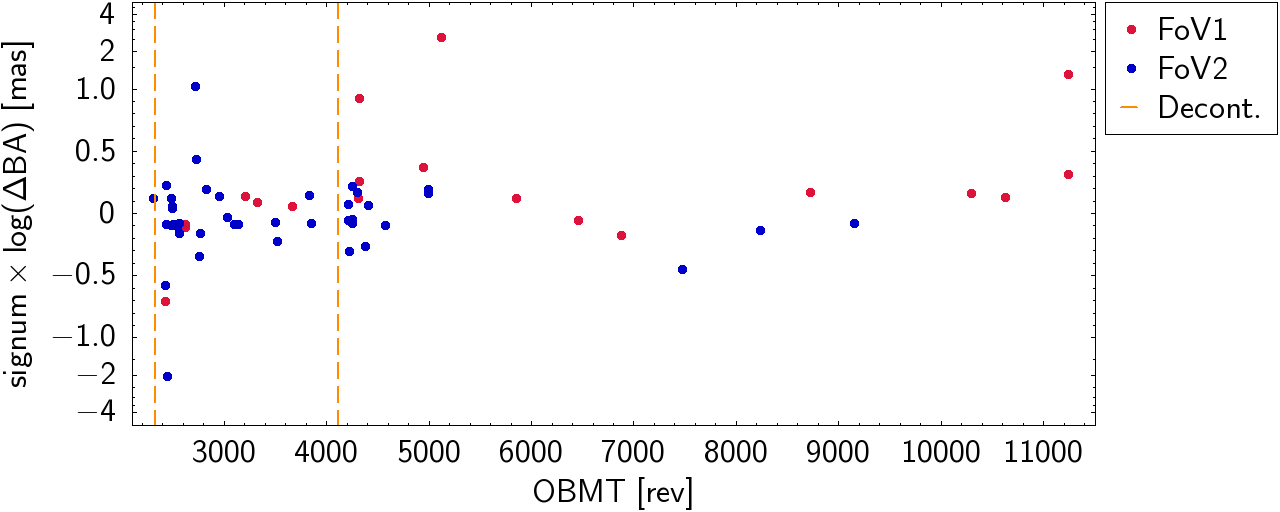}
    \caption{Statistics of the unilateral BA-jumps with amplitudes larger than $\sim$0.025~mas.  The upper panel shows the histogram of the amplitudes of each event between OBMT=2300 and 11300~rev, while the lower panel shows the jumps over mission time. The $y$-axis of the lower plot is presented in a hybrid linear/logarithmic form, with the part between $-1$ and $+1$ mas being linear and outside of this range logarithmic. This way the distribution of the points along this axis is clearer and better represented. 
    Red symbols refer to FoV1, and blue symbols to FoV2, while the green histogram refers to the total number of jumps. The vertical orange lines denote the times of decontaminations.}
    \label{fig:ba_jumps_stat}
\end{figure}
\begin{figure}
    \centering
    \includegraphics[width=\linewidth]{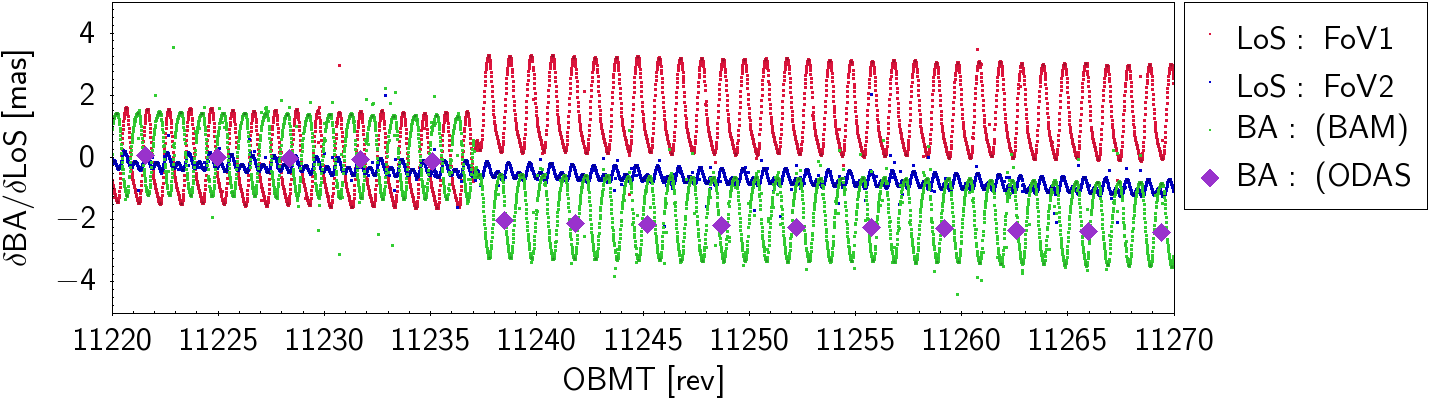}
    \includegraphics[width=\linewidth]{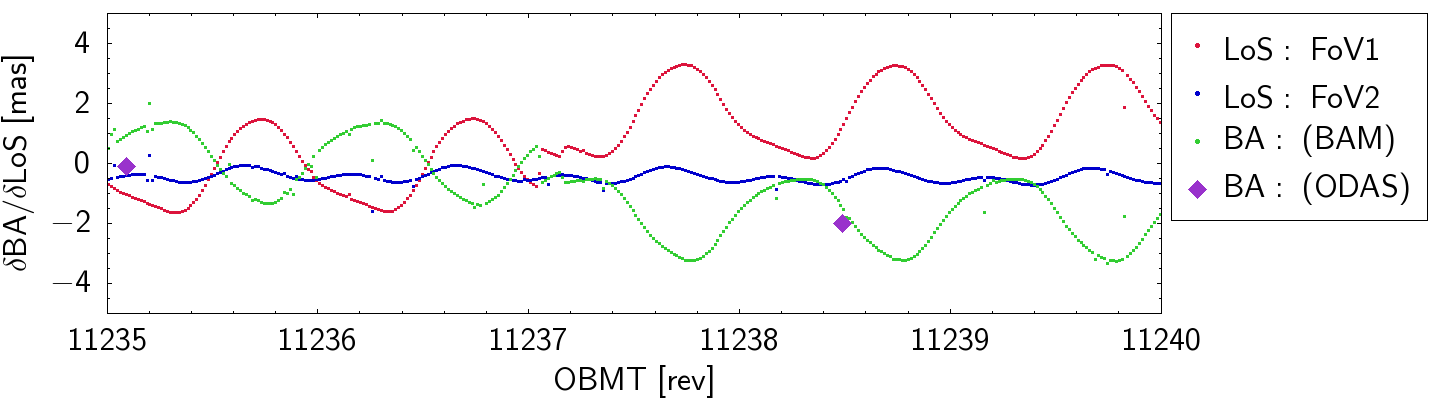}
    \caption{One of the largest BA-jumps during the entire {\it Gaia} operations. (July 8, 2021). The FoV1 fringe phase (LoS) is depicted by red symbols, the FoV2 fringe phase in blue, and the BA derived from the BAM is shown with green symbols. The ODAS-derived BA is represented by purple lozenges. The lower panel is a zoom-in of the upper panel, and shows the details of the event. The data has been shifted vertically in order to be near zero at the start of the upper plot (OBMT=11220~rev).}
    \label{fig:1BA_JUMP}
\end{figure}

Like many parameters in {\it Gaia}, the BA was affected by effects acting onto the spacecraft, both from inside and outside. In some cases, these manifested themselves as jumps in the BA. In general, the observed jumps in the BA are rather small, typically below 0.2~mas in amplitude (see Fig.~\ref{fig:ba_jumps_stat}), and they appear more frequently after a significant intervention onto the payload, especially decontaminations, which encompass a significant disturbance of the thermal environment. As this figure shows, jumps with an amplitude larger than 0.5~mas are very rare events outside of the immediate aftermaths of significant interventions onto the payload. The strong peak for FoV2 just below zero (see Fig.~\ref{fig:ba_jumps_stat}, upper panel) is due to a series after one of the decontaminations, and the dip in the bins closest to zero is due to the limits in detection.  During the first years of the mission, in which there were more manipulations onto {\it Gaia}, their number was much higher than during later times, especially after about 2019, when major actions, such as refocusing and decontamination measures, were not conducted for several years.  

As outlined in \citet{FL_Paper}, these jumps come in two categories, depending on whether one or both FoVs were affected. The event shown in Fig.~\ref{fig:1BA_JUMP} represents the unilateral case, i.e. a large-amplitude jump in only FoV1 in the BAM data. 
As the second FoV was stable during this event, the full amplitude of the jump is also seen in the BA itself. 
In the bilateral scenario, both fringe phase showed jumps, which in most cases compensated each other, so that the resulting BA has no or only a small imprint of such an event. This could be interpreted as an internal shift in the BAM optical bench \#2 working as a retroreflector \citep{2014SPIE.9143E..0XM}. However, in some cases, such as the micro-meteoroid (MM) impact of June 12, 2023 (see \citet{FL_Paper}), the jumps in both FoVs added up, resulting in a total BA jump of twice the magnitude of those in each FoV. Figure~\ref{fig:ba_jumps_stat} only shows unilateral BA-jumps, i.e. those which have a net jump in the BA.

The largest jumps were consequences of spacecraft interventions, especially refocusings. The reason why these interactions have had such a dramatic impact on the BA is the change of the optical system during the refocus. The ODAS-derived BA is affected much more than the one from the BAM.

A common cause of BA jumps -- especially the larger ones -- were MM impacts. Several examples have been discussed in \citet{FL_Paper}, and generally the cause can be identified by findings in other diagnostic parameters, albeit not necessarily in all of them. Some MM impacts do not even reveal themselves by attitude disturbances, usually a tell-tale sign for such an event.

The event, shown in Fig.~\ref{fig:1BA_JUMP}, which was one of the largest during the entire operational phase of the mission, was not related to an MM impact. Apart from the BA, it only showed up in the astrometric calibration. Only upon further investigations could a small micro-clank be identified in the scan-rate data, and here only in FoV1, while FoV2 was unaffected. The interpretation of this finding was that on this occasion the micro-clank occurred within the optics, more precisely one of the mirrors, i.e. those mirrors which are separate for the two FoVs (Mirrors 1--4). For some unknown reason, the element in question has shifted slightly, affecting the optical beam path in FoV1, thus also leading to the jump shown in Fig.~\ref{fig:1BA_JUMP}. The vast majority of clanks originate elsewhere, mostly in the deployable sunshield array (DSA), which is a much less rigid structure and thus much more prone to flexing.

We also looked at the impact of solar radiation peaks on the BA. During these outbursts an increased number of particles hit the detectors, see Fig.~\ref{fig:bamCosmicAffectedSamples}, and possibly interfered with the on-board electronics. This thwarted the overall quality of the BAM output while ongoing, as evidenced by an increased scatter in the BAM results. However, even the strongest solar outbursts did not have any effect on the BA itself. Like with all other detectors forming the {\it Gaia} FPA, the influx of radiation slowly degraded the BAM detectors. However, their overall performance was not noticeably compromised in any way, even towards the end of the operations. This is expected for the high photon flux produced by the BAM laser. It also highlights the efficient cosmic ray removal, see Sect.~\ref{sect:analysis:cosmics}.
\subsection{Stability of the BAM laser intensity}
\label{sect:FLS194_LBI}\label{sect:FLS194_LBI_Var}

\begin{figure}[ht]
    \centering
    \includegraphics[width=\columnwidth]{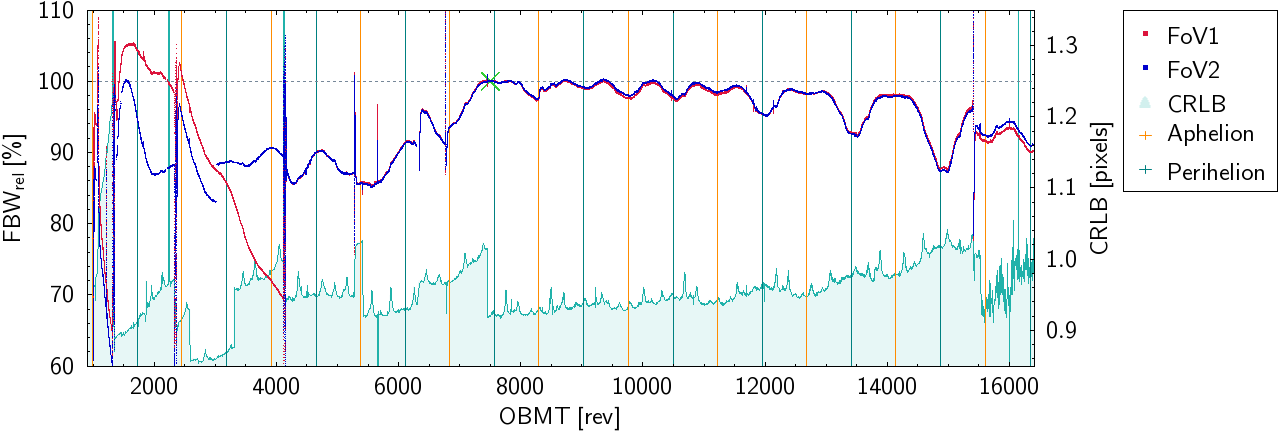}
    \caption{\footnotesize %
    Total flux received by the BAM elementary windows over the full mission duration. The plotted values are weighted medians, each covering $\sim0.012$~rev, derived from the automated First Look products. Red denotes FoV1 and blue denotes FoV2. The fluxes have been scaled and shifted to coincide at OBMT=7500~rev at a relative flux of 100\%, i.e. the beginning of the quiescent phase of the mission (marked by a green cross in the plot). Additionally, the times of Earth's Aphelia and Perihelia have been marked as vertical yellow and green lines. For reasons of comparison the FoV1 CRLB is shown in green shading.}
    \label{fig:FLS194_FBW}
\end{figure}

The BAM uses two laser interferometers powered by one common laser diode to monitor variations of {\it Gaia}'s Basic Angle with $\mu$as precision, see Sect.~\ref{sect:Intro}. Since the quality of the interferometric signal depends on both the stability of the optical system and the available laser flux, long-term monitoring of the BAM laser intensity provides a useful diagnostic of the instrument behaviour throughout the mission.

The temporal evolution of the total Flux measured in the BAM elementary Windows (FBW) is shown in Fig.~\ref{fig:FLS194_FBW}. The data cover the full operational lifetime of {\it Gaia} and show that the BAM laser intensity was not constant during the mission.

Several characteristic features can be identified. First, the FBW exhibits abrupt transitions at specific mission epochs. These are caused by outside interventions, such as refocusings, decontaminations and BAM window recentring (see e.g. FoV2 jump near OBMT=3000~rev).
 We note that in the second half of the mission operations (after about OBMT=7500~rev), where such interventions were kept at a minimum. This means that such jumps are mostly absent, and the data from this time range is better suited to assess the more subtle long-term trends. Second, these discontinuities are superimposed on slower long-term variations. Third, a slight downward trend is visible toward the end of the mission, possibly indicating a gradual degradation of the laser source in the late operational phase. However, other factors, such as deteriorations in the detector response, overall throughput, and the focus could also be at play. The overall behaviour is similar in both fields of view, suggesting that the dominant effects are common to the BAM optical system rather than being specific to the two branches of the optical system. 
\label{sect:FLS194_LBI_CR}

To investigate to what extent the observed FBW variations are related to changes in the quality of the BAM interferometric signal, the flux trends were compared with the relative CRLB of the stellar observations. The CRLB is used here as a diagnostic of the telescope focus quality. Changes in focus modify the distribution of the BAM signal within the elementary windows and can therefore affect the measured flux.
We note that the BAM collimator was found to be heavily defocussed throughout {\it Gaia} operations.

Figure~\ref{fig:FLS194_FBW} also depicts the CRLB in relation to time. While there is an overall similarity between the FBW and the CRLB, there are also significant differences. This is due to both parameters being influenced by more than one factor alone. Clearly major changes affecting the payload, such as focus adjustments or the de-contaminations, necessary in the beginning of the mission, leave an imprint on both, as well as gradual degradations, due to worsening focus or build-up of contamination over time. However, it is equally evident that the response of both parameters are far from equal. This is due to the fact that both are diagnostics of a very complicated system, in which it is simply not possible to separate all influences. Therefore, only general assumptions can be made about the root causes of the evolution of the FBW.

Thus, the correlation between FBW and CRLB suggests that the long-term flux variations are not caused by changes in laser output power alone. Changes in the optical quality of the BAM system, such as focus or alignment variations, can affect 
the fraction of the laser light recorded in the elementary windows. In this sense, FBW and CRLB are complementary diagnostics: FBW traces the amount of recorded light, while the CRLB criterion captures the corresponding impact on the quality of the interferometric measurement.

The dependence of FBW on various spacecraft temperatures was also investigated. While several temperature signals show correlations with the measured flux, these correlations are difficult to interpret because the spacecraft temperatures are themselves strongly coupled through the global thermal environment. No unique thermal driver of the BAM flux evolution could be identified from the available data. The most robust result of this analysis is therefore the close correspondence between FBW and the CRLB criterion, which indicates that the long-term BAM flux variations are primarily associated with changes in the optical quality and throughput of the BAM interferometric system, with an additional gradual contribution from laser-source degradation toward the end of the mission.

The observed FBW variations thus primarily reflect a mix of changes in optical throughput, laser intensity, detector response, and image quality of the BAM system rather than a loss of functionality.
Despite these long-term trends, the BAM continued to provide stable and scientifically useful measurements throughout the operational phase. 

While the question about the degree to which the power of the laser diode has deteriorated over time cannot be answered exactly, we can however say that the decline in the observed flux was rather small. During the quiescent phase of the operational phase, i.e. the period between OBMT=7500 and 15200~rev, during which no major interventions have been performed, the total decline in FBW flux was only about 4\%, see Fig.~\ref{fig:FLS194_FBW} (if one disregards the seasonal dips). As this probably includes the focus deterioration and other effects, this can be safely regarded as the ceiling for the decrease of the laser performance during this time interval. Taking the time range before into consideration, for which the evidence is far more complicated, and much less accessible, see Fig.~\ref{fig:FLS194_FBW}, the decline of the laser diode's output should be less than 10\%. This means that it has had enough power output to sustain the BAM throughout the operational phase of the {\it Gaia} mission, which is the main result of this investigation.

\subsection{The 6-hour periodic oscillation of the Basic Angle}\label{sect:Results:BA6}\label{sect:FLS194_BAMLIR}\label{sect:Results:EOO}
\begin{figure}
    \centering
    \includegraphics[width=\linewidth]{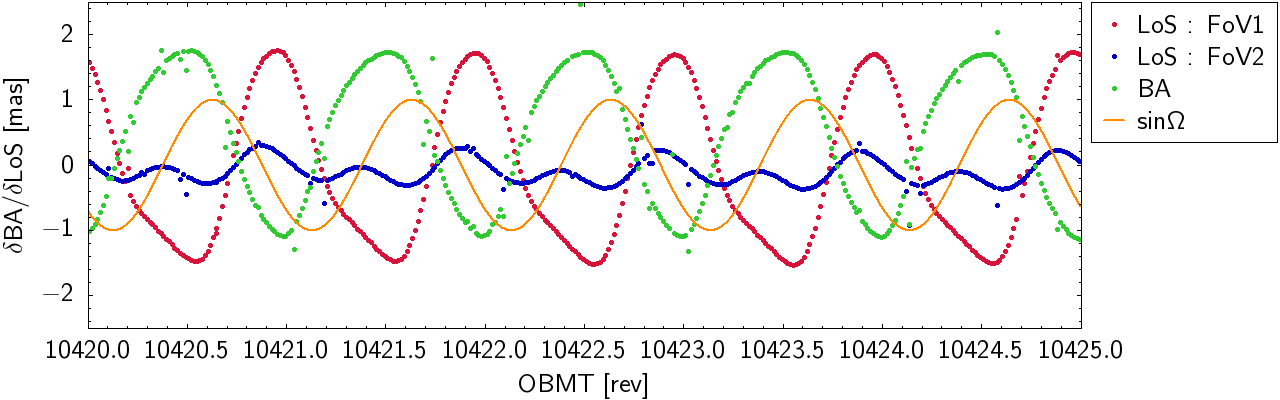}
    \caption{Basic Angle and the two lines of sight (fringe phases) over five {\it Gaia} revolutions. The FoV1 fringe phase (LoS) is shown in red, the FoV2 fringe phase in blue, and the combined Basic Angle in green symbols. All three values have been shifted in the $y$-coordinate to match up. The orange curve indicates the heliotropic spin phase $\Omega$.}
    \label{fig:BA_example.fig}
\end{figure}

In order for {\it Gaia} to deliver data products with the specified accuracy and precision, the BA had to be stable to great accuracy and precision. The overall peak-to-valley fluctuations were required to be smaller than 4$\mu$as (see \citet{LL:GAIA-EST-RD-00553}). Soon after launch, when the satellite was being prepared for operations, it became drastically clear that this was by far not the case. A very evident 6-hour oscillation pattern with a peak-to-valley amplitude of $\sim$3~mas was discovered, which is shown in Fig.~\ref{fig:BA_example.fig}. Both apertures were affected, but FoV1 far more. Early analysis revealed that the period of these oscillations was not exactly the 6~hours of a {\it Gaia} revolution, but differed slightly, following the heliotrophic spin phase $\Omega$. This already hinted at the Sun being the cause of this oscillation. Later investigations, especially after the end of operations in early 2025 confirmed this assumption, and also pointed at a possible culprit component within the {\it Gaia} assembly. 

This meant that the real stability of the BA was with 3~mas about 150 to 250$\times$ worse than anticipated\footnote{We note that the peak-to-valley amplitude of this oscillation increased from 2~mas to 3~mas in the course of the mission operations}. Fortunately, the structure of this oscillation pattern is very stable and can be accounted for by modelling. Since the ODAS does not have the temporal resolution to identify and characterise a 6 hour periodic feature\footnote{The additional spread in the BA-values introduced by the 6-hour oscillation does show up in the residuals of the ODAS.}, the discovery of this
oscillation was entirely due to the BAM. This again shows that it was prudent to rely on complementary methods when monitoring a crucial aspect of {\it Gaia}, such as the BA.

As this oscillation pattern was completely unexpected, it became important to understand the underlying cause, also in light of future astrometric space missions. While a relation to the influx angle of sunlight was quickly determined, more light could only be shed on the exact origin of this effect during the {\it Gaia} EOO campaign\footnote{Such test campaigns are conducted on most satellites immediately after the termination of their scientific observations and before the final passivation of the spacecraft. These are experiments which serve to solve open issues, gain insight for future missions, at the same time being too risky or too disruptive to be done during nominal operations. In the following, this is referred to as the EOO time interval.} conducted after the end of scientific observations in early 2025.

Previously, during the {\it Gaia} commissioning, changes of the Solar Aspect Angles (SAA) from the nominal $45^\circ$ to $42^\circ$ and $0^\circ$ showed notable correlations between temperatures measured at the Launcher-Interface Ring (LIR) and variations of the Basic Angle. This suggested that thermal deformation of the LIR, driven by changes in solar illumination and the spacecraft thermal environment, can propagate mechanically through the spacecraft structure and affect the astrometric line of sight. Such propagation should, in principle, be strongly attenuated by the 
triple bipod support structure, which mechanically isolates the optical-bench torus from the LIR. The observed correlations therefore indicate that this isolation is not fully effective in suppressing the transmission of thermally induced deformation from the LIR to the optical system.

To investigate this relation under controlled illumination conditions, a dedicated test was executed during the EOO campaign between February 10 and March 4, 2025. During this interval {\it Gaia} was sequentially oriented at six fixed SAA values, namely $0^\circ$, $5^\circ$, $15^\circ$, $28^\circ$, $43^\circ$, and $45^\circ$. At each SAA the spacecraft was kept in a stable orientation for roughly 48 hours, allowing the thermal state to settle and the associated line-of-sight (fringe phase) response to be measured. This interval therefore provides a rare controlled experiment in which the illumination geometry was deliberately changed while the Basic Angle Monitor (BAM) continued to measure the fringe phase variations.

We used First Look BAM fringe phase variations for FoV1 and FoV2, together with three LIR thermistor signals, \texttt{NEI00054}, \texttt{NEI00230}, and \texttt{NEI00321}. The aim was not to construct a physical thermo-elastic model of the spacecraft, but to test empirically how much of the observed fringe phase variability can be recovered from the thermal state of the LIR alone. In particular, we considered two related questions. First, can regression models predict the BAM fringe phase variations from the LIR temperatures? Second, do the temperature correlations and regression results point to a simple common heating/cooling mode, or to a more structured differential thermal state across the ring? 

\begin{figure*}[ht]
	\centering

    \includegraphics[width=1.\columnwidth]{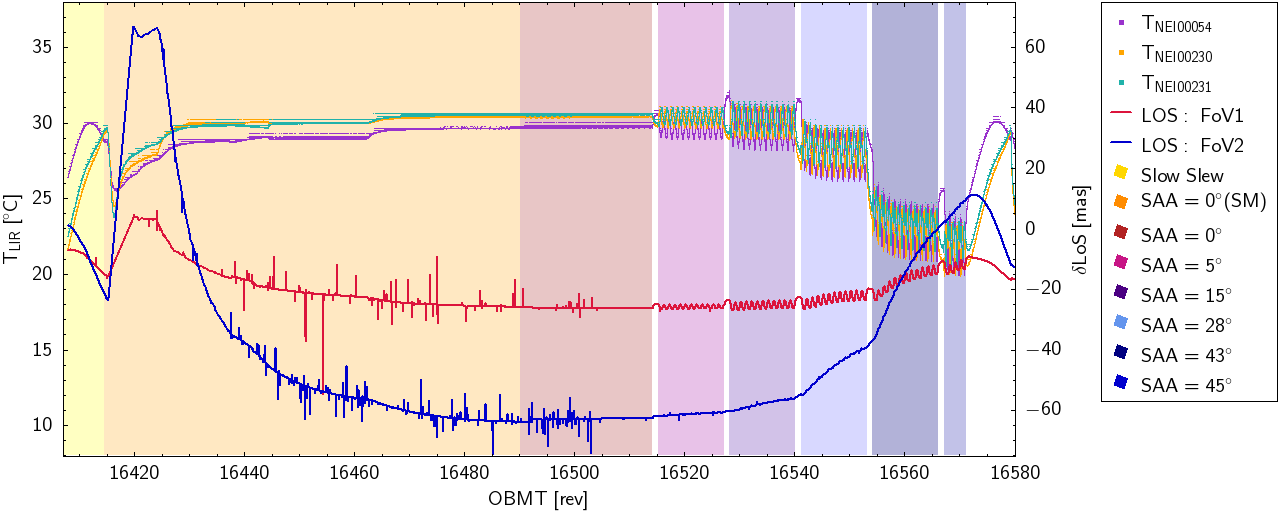}
    \includegraphics[width=1.\columnwidth]{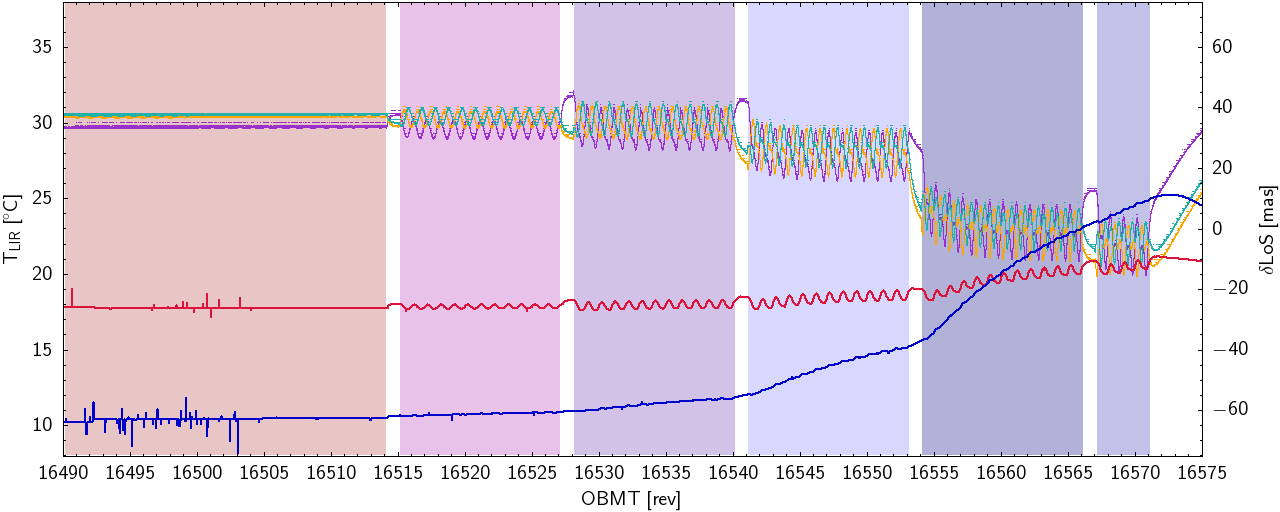}
    \caption{Fringe phases (LoS) of  both FoV and temperatures of the LIR measured by the three adapter ring thermistors. 
    The temporal time intervals of the different stages of the EOO SAA variation test are indicated by the coloured background.
    Both datasets are divided into sections according to the EOO test segments. The left panel shows the entire dataset, from the slow slew to SAA=0$^\circ$ and the safe mode at SAA = 0$^{\circ}$ to show the 
    long-term trends, while the right panel zooms into the time range of the actual EOO-test to make the small-scale variations more visible.}
	
	\label{fig:FLS194_LOSVar_ringTemp_FoV1}
\end{figure*}

Figure~\ref{fig:FLS194_LOSVar_ringTemp_FoV1} shows the fringe phase variation for FoV1 along with the temperatures registered on one of the LIR thermistors, \texttt{NEI00054}. For the fringe phase data we also indicate the trend line. Both dataset are divided into sections according to the different segments of the EOO test. The curves show very similar characteristics so one can assume a correlation between the fringe phase variation and the ring temperature variations. 

\subsubsection{Temperature feature construction.}
\begin{figure}[ht]
	\centering
	\includegraphics[scale=0.3]{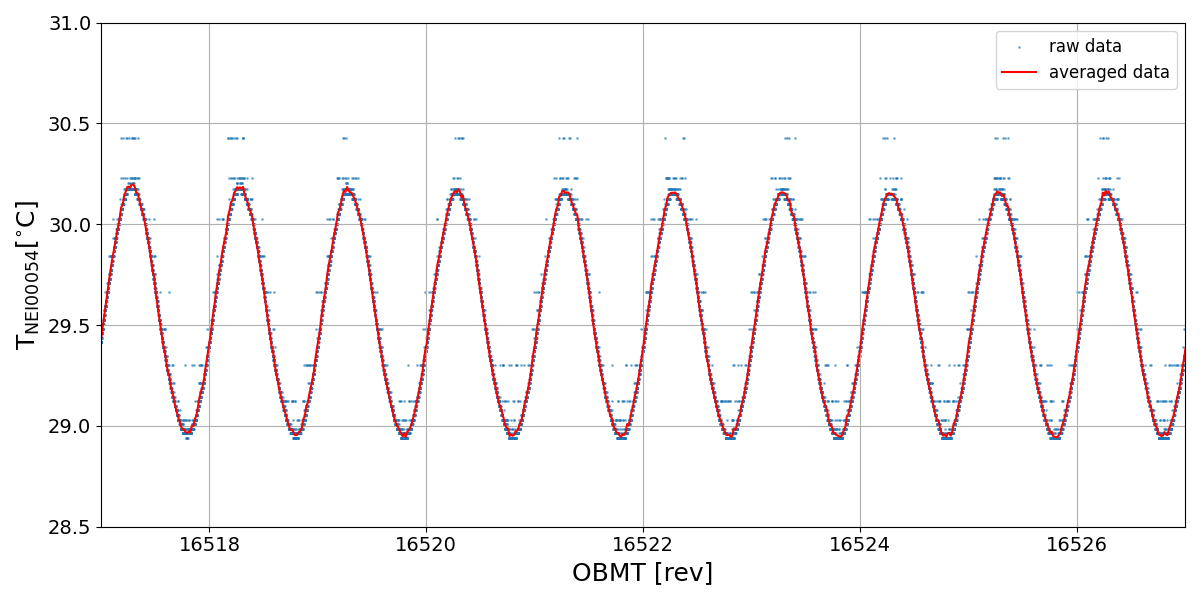}
	\caption{\footnotesize A zoom-in on a section of the \texttt{NEI00054} temperature curve to demonstrate the averaging. } 
	\label{fig:FLS194_ringtemp}
\end{figure}

Thermistor telemetry and BAM fringe phase measurements are sampled at different cadences, with the temperature telemetry available at much finer time resolution. To construct input features at the BAM sampling times, we averaged the thermistor values around each fringe phase timestamp. For a fringe phase sample at time $t_i$, a symmetric averaging window of width $d_i$ was used, where $d_i$ is the spacing to the following fringe phase sample; for the final sample, the spacing to the previous fringe phase measurement was used instead. This produces the three averaged temperature features \texttt{NEI00054\_avg}, \texttt{NEI00230\_avg}, and \texttt{NEI00321\_avg}. The averaging suppresses small-scale telemetry noise and provides a temperature representation directly associated with each BAM fringe phase measurement (see Fig.~\ref{fig:FLS194_ringtemp} for \texttt{NEI00054}). One key feature is the temperature readings in each thermistor are quite similar if dephases are introduced to account for the different locations around the LIR.

In a complementary experiment, the dominant long-term thermal evolution of each thermistor was removed before regression. For this detrending, a hybrid rolling filter was used. A rolling median was applied to the earlier part of the sequence, where the temperature signals show stronger isolated excursions and are therefore more sensitive to outliers. The same median filter was not used for the entire mission because, in the later part, the thermistor variations are more regular and quasi-periodic. In this regime a rolling mean provides a smoother estimate of the local baseline, whereas a rolling median can introduce small step-like changes and can distort the shape of a smoothly varying periodic signal. The transition between the two regimes was placed at OBMT 16515.5 rev. The characteristic post-transition period was estimated as 1.007821 rev, corresponding to a rolling window of 73 samples. The detrended features therefore represent residual thermistor variations rather than the slowly varying absolute temperature of the LIR. This distinction is important: the averaged-temperature experiment tests whether the global thermal state predicts the fringe phase variations, whereas the detrended experiment tests whether a residual thermal component remains after removal of the dominant long-term evolution.

\subsubsection{Fourier analysis}
\begin{figure}
    \centering
    \includegraphics[width=\linewidth]{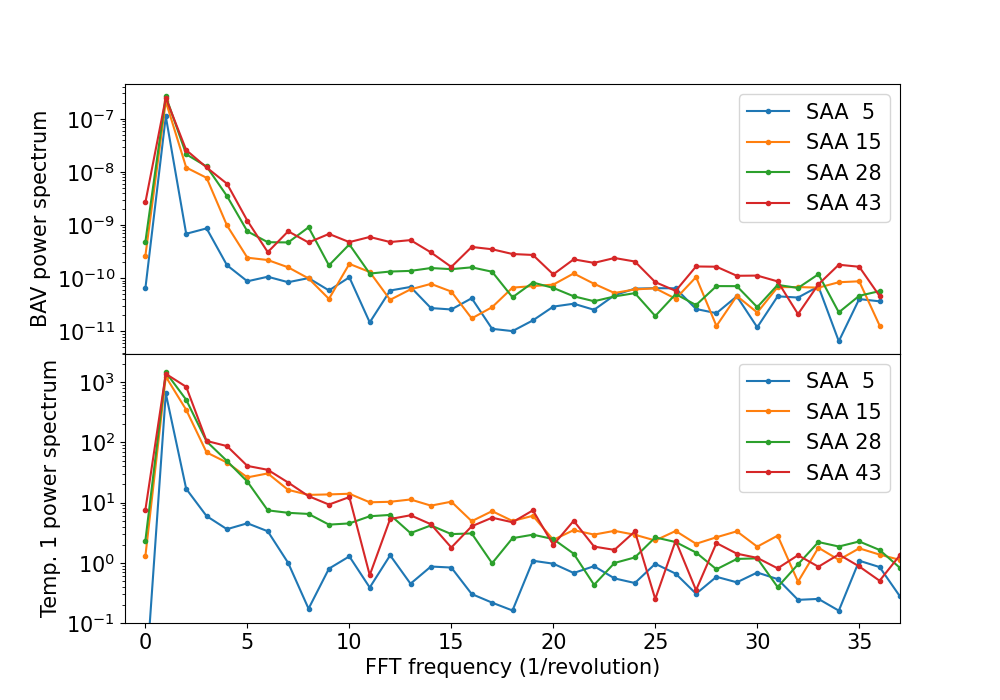}
    \caption{Fourier transform power spectrum of the BA variations (top) and first thermistor temperatures (bottom) for SAA up to 43$^\circ$. Most of the power lies in the fundamental heliotropic period and its lower order harmonics.}
    \label{fig:bav_temp1_fft}
\end{figure}

\citet{2016A&A...595A...4L} did a Fourier analysis of the BA variations and showed most of its power is in the fundamental heliotropic period and the lowest order harmonics. Figure~\ref{fig:bav_temp1_fft} shows a similar analysis for the BA changes and first thermistor temperatures at SAA 5$^\circ$, 15$^\circ$, 28$^\circ$ and 43$^\circ$. The data have been de-trended to remove the transients. Several things are apparent. First, the power spectrum for both BA variations and temperatures increases with SAA. Second, the thermistor readings also have most of their strength in the fundamental heliotropic period and its smaller harmonics. Third, SAA 5$^\circ$ is fundamentally different from the others, because the overtone coefficients are much weaker. This could be interpreted in terms of the LIR and other illuminated components projecting smaller shadows. Fourth, the thermistors have more power in the overtone harmonics than the BA changes. This points to the service module experiencing a more complex thermoelastic environment than that propagated to the optical payload.

Two simple least squares fits (BA variations vs temperature) were carried out restricted to the first four components [1/P, 2/P, 3/P and 4/P]. The coefficients for the first fit are real, while those for the second are complex. That is, the first fit is a simple linear combination of the temperatures, while the second also allows for a dephase between BA changes and temperatures. Real coefficients provide a bad fit, with residuals around 50\% of the power spectrum. However, introducing dephases reduces the residuals down to $\sim$5\%. This means the BA variations can be interpreted as thermoelastic deformations mostly driven by temperature gradients produced by the LIR. However, the thermal environment in the service module is more complex than the perturbations finally transmitted to the payload. The three thermistors provide valuable information, but cannot capture the full thermal state in the vicinity of the LIR. Dephasing the thermistor signals is a simple attempt to provide additional degrees of freedom inspired on the LIR real physical behaviour.

\subsubsection{Regression setup}
We compared ordinary least squares, ridge regression, random-forest regression, and a shallow multilayer perceptron (MLP), using a 70/30 random train/test split. Four experiment configurations were analysed: FoV1 over the full available interval, FoV2 over the full available interval, FoV1 over the restricted EOO interval, and FoV2 over the restricted EOO interval. In the averaged-temperature experiments, the random forest gave the best performance in all four configurations. The corresponding metrics are summarised in Table~\ref{tab:rfmetrics_bav_lir}.

\begin{table}[htbp]
	\centering
	\caption{Random-forest performance for the random-split experiments using averaged LIR temperature features.}
	\label{tab:rfmetrics_bav_lir}
	\small
	\begin{tabular}{lrrrrr}
		\toprule
		Experiment & MSE & RMSE & MAE  & $R^2$ & $N_{\rm test}$ \\
                   & [mas$^2$] & [mas] & [mas] & & \\
		\midrule
		FoV1 full & 1.156 & 1.075 & 0.333 & 0.967 & 3312 \\
		FoV2 full & 12.166 & 3.488 & 1.180 & 0.982 & 2208 \\
		FoV1 EOO & 0.097 & 0.312 & 0.153 & 0.995 & 1751 \\
		FoV2 EOO & 1.311 & 1.145 & 0.629 & 0.997 & 1167 \\
		\bottomrule
	\end{tabular}
    \tablefoot{full refers to the complete operational phase of the mission, EOO to the time interval of the EOO test, see text}
    
\end{table}

For FoV1, the full-interval random-forest model already gives a strong fit, with MSE$=1.156$ mas$^2$ and $R^2=0.967$. Restricting the fit to the EOO interval improves the result substantially, yielding MSE$=0.097$ mas$^2$ and $R^2=0.995$. The FoV2 results follow the same trend, with $R^2=0.982$ over the full interval and $R^2=0.997$ in the EOO interval. This improvement is physically plausible because the EOO interval isolates a more homogeneous thermal regime, with fewer long-term drifts and fewer transitions between qualitatively different spacecraft states.

\begin{figure}[htbp]
	\centering
	\begin{subfigure}[t]{0.48\columnwidth}
		\centering
		\includegraphics[width=\textwidth]{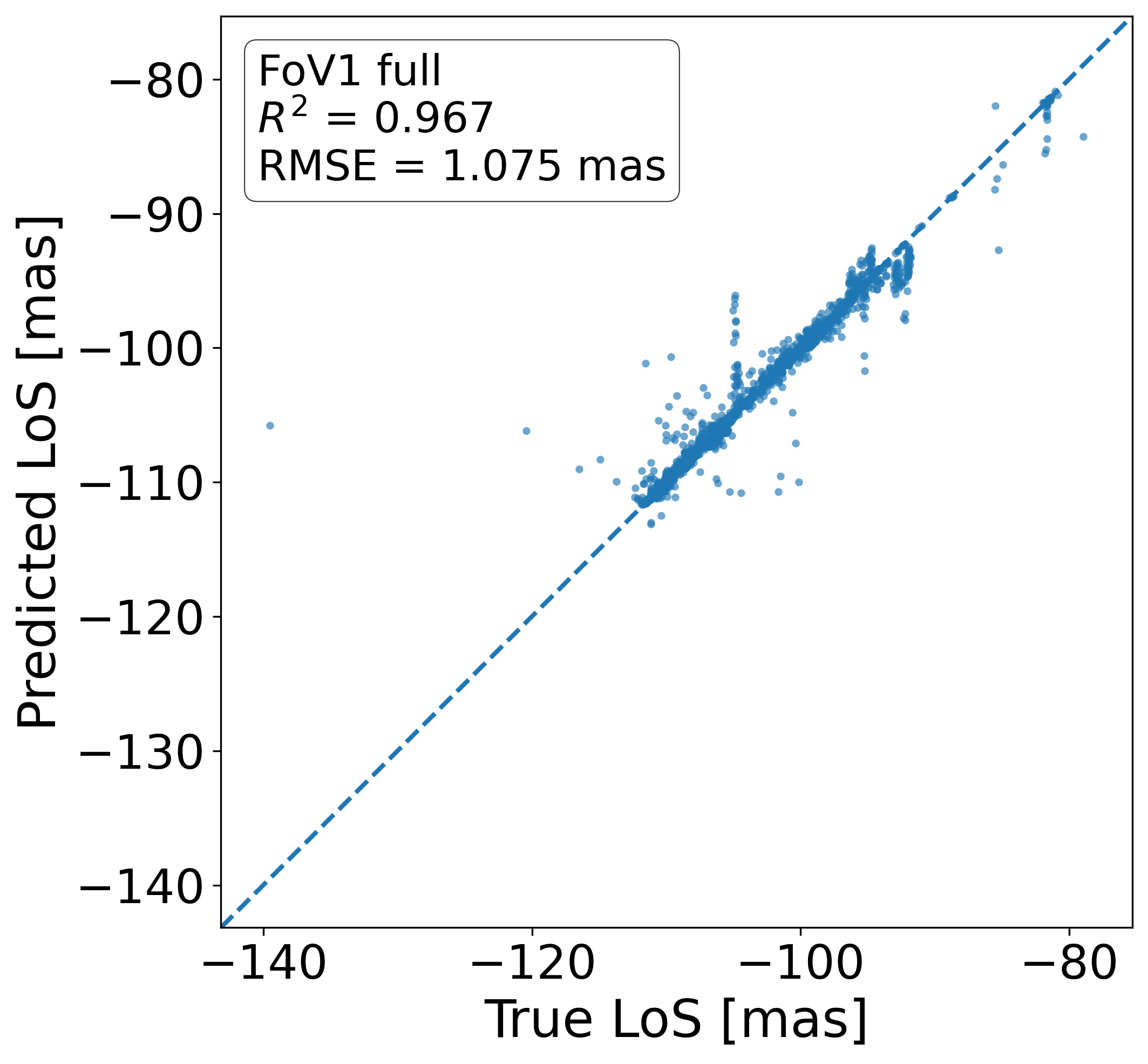}
		\caption{FoV1 full interval: predicted versus true fringe phase.}
	\end{subfigure}
	\hfill
	\begin{subfigure}[t]{0.48\columnwidth}
		\centering
		\includegraphics[width=\textwidth]{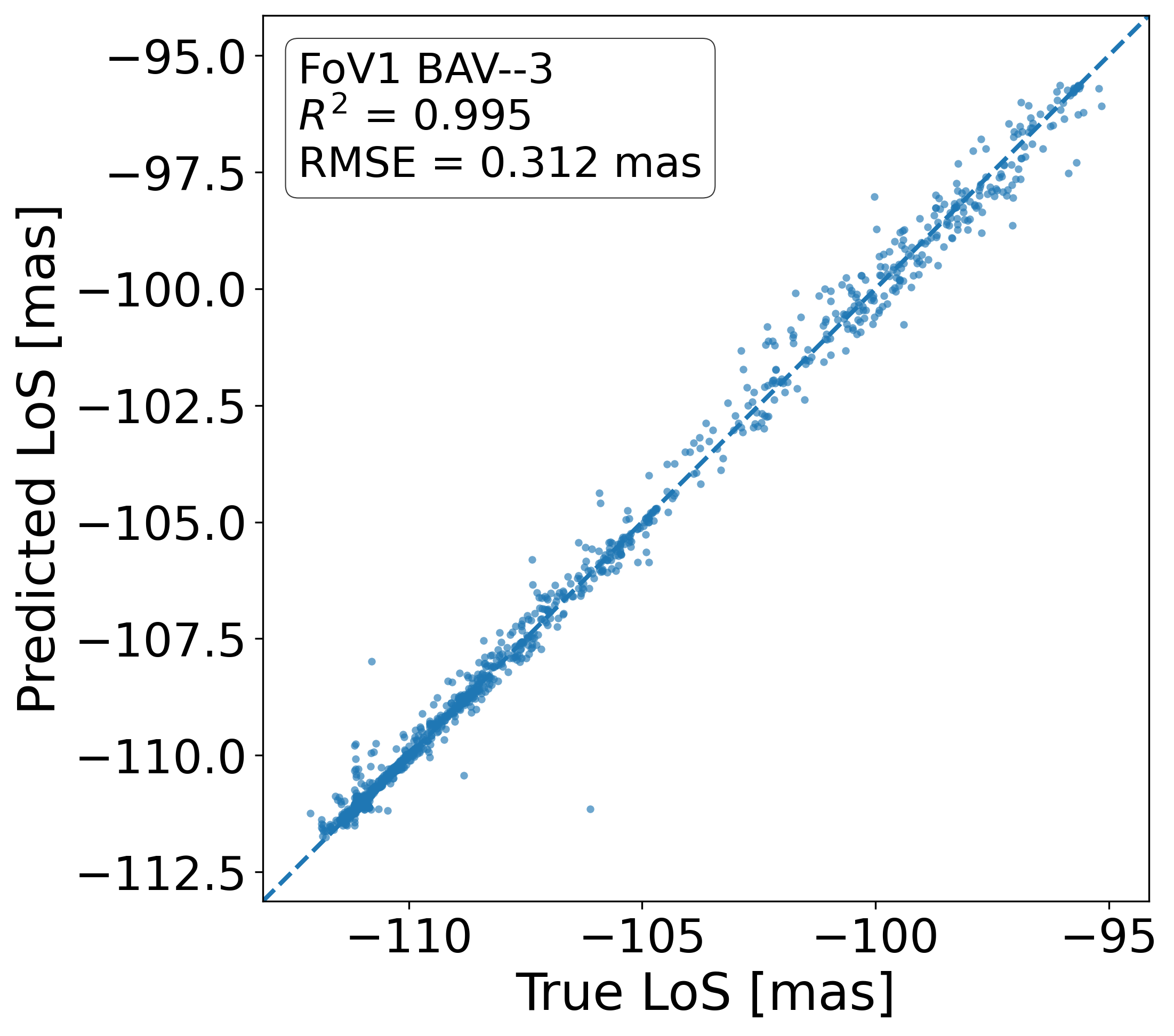}
		\caption{FoV1 EOO interval: predicted versus true fringe phase.}
	\end{subfigure}
	
	\vspace{0.7em}
	
	\begin{subfigure}[t]{0.48\columnwidth}
		\centering
		\includegraphics[width=\textwidth]{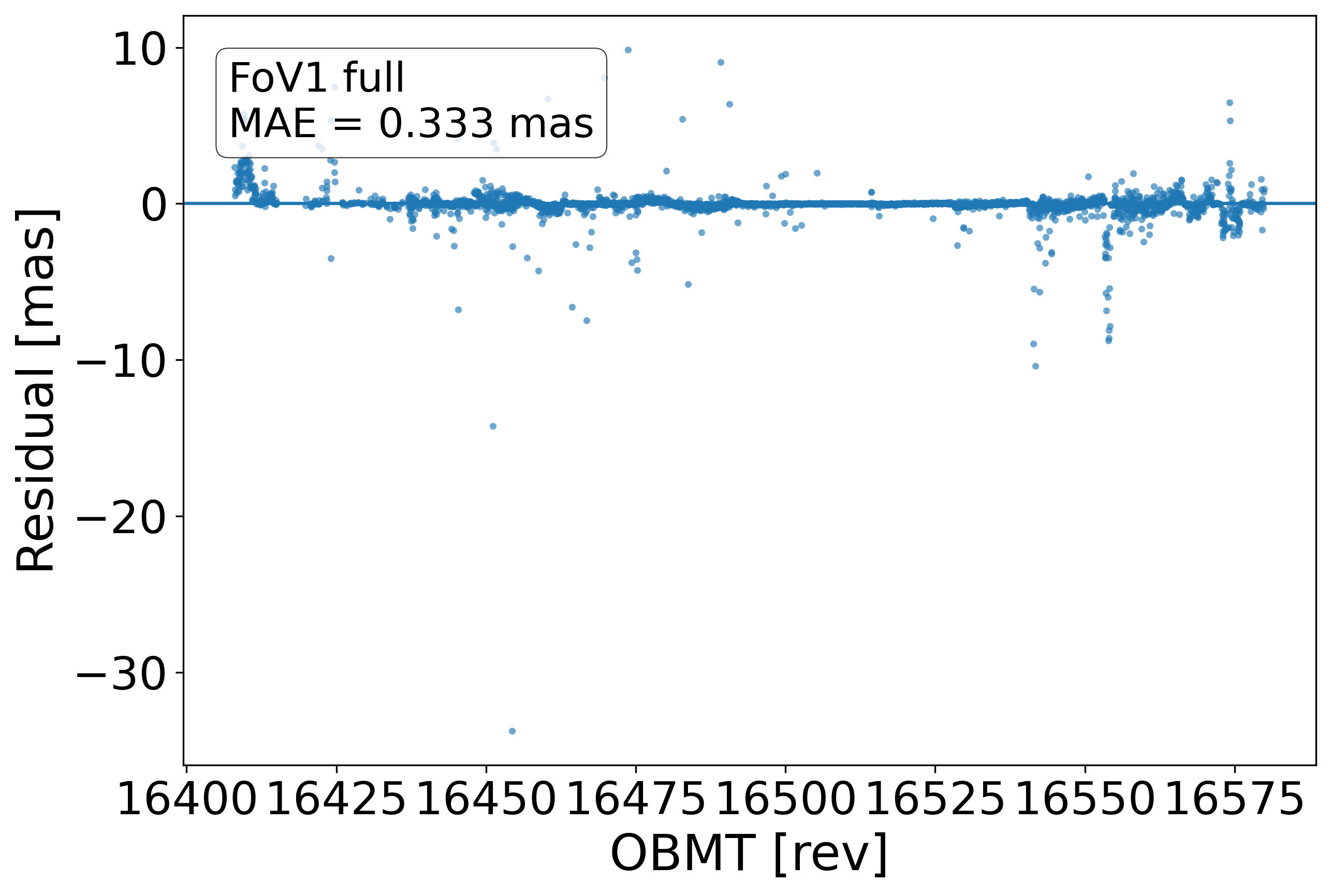}
		\caption{FoV1 full interval: residuals versus time.}
	\end{subfigure}
	\hfill
	\begin{subfigure}[t]{0.48\columnwidth}
		\centering
		\includegraphics[width=\textwidth]{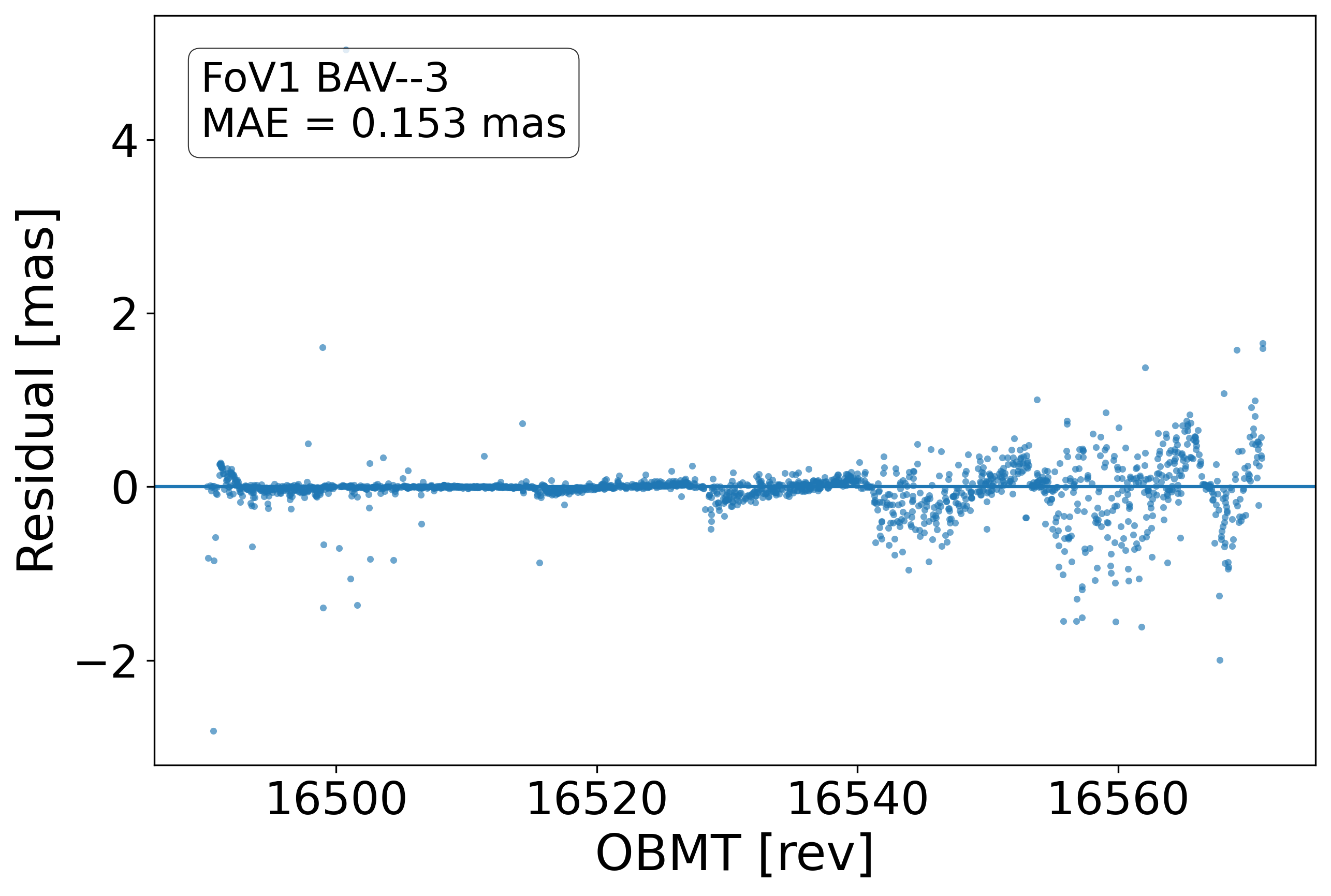}
		\caption{FoV1 EOO interval: residuals versus time.} 
	\end{subfigure}
	
	\caption{Random-forest diagnostics for FoV1 using averaged LIR temperature features. The restricted EOO interval shows a tighter prediction-versus-observed relation and smaller residual excursions than the full-interval experiment.}
	\label{fig:rfdiagnostics_fov1}
\end{figure}

Figure~\ref{fig:rfdiagnostics_fov1} shows the corresponding FoV1 random-forest diagnostics. The prediction-versus-observed diagrams show that the EOO model is more tightly concentrated around the one-to-one relation than the full-interval model. The residual-versus-time panels show the same behaviour in the time domain: the full-interval fit leaves larger residual structures, whereas the EOO residuals are smaller and more homogeneous. This supports the interpretation that the controlled EOO interval samples a better-defined thermal response regime.

\subsubsection{De-trended FoV1 experiment.}
The de-trended FoV1 experiment provides a stricter test because the slowly varying common thermal evolution is removed before modelling. The results are summarised in Table~\ref{tab:detrended_model_comparison}. Over the full interval, de-trended temperatures alone have only modest predictive power: all models remain below $R^2\simeq0.37$. The EOO interval behaves very differently. The linear model already reproduces a large fraction of the FoV1 fringe phase variance, with $R^2=0.831$, but the non-linear models perform substantially better. The random forest reaches RMSE$=0.210$ mas and $R^2=0.938$, while the MLP gives RMSE$=0.223$ mas and $R^2=0.930$. Relative to the linear model, the random forest reduces the RMSE (Root Mean Square Error) by 39.5\% and the mean absolute error by 63.2\%.

\begin{table}[htbp]
	\centering
	\caption{Model comparison for the FoV1 experiments using de-trended LIR temperature residuals.}
	\label{tab:detrended_model_comparison}
	\small
	\begin{tabular}{llccc}
		\toprule
		Interval & Model & RMSE [mas] & MAE [mas] & $R^2$ \\
		\midrule
		Full & Linear & 0.781 & 0.155 & 0.326 \\
		Full & Random forest & 0.781 & 0.122 & 0.325 \\
		Full & MLP & 0.757 & 0.106 & 0.367 \\
		\midrule
		EOO & Linear & 0.346 & 0.189 & 0.831 \\
		EOO & Random forest & 0.210 & 0.070 & 0.938 \\
		EOO & MLP & 0.223 & 0.103 & 0.930 \\
		\bottomrule
	\end{tabular}
\end{table}

\begin{figure}[htbp]
	\centering
	\includegraphics[width=0.9\columnwidth]{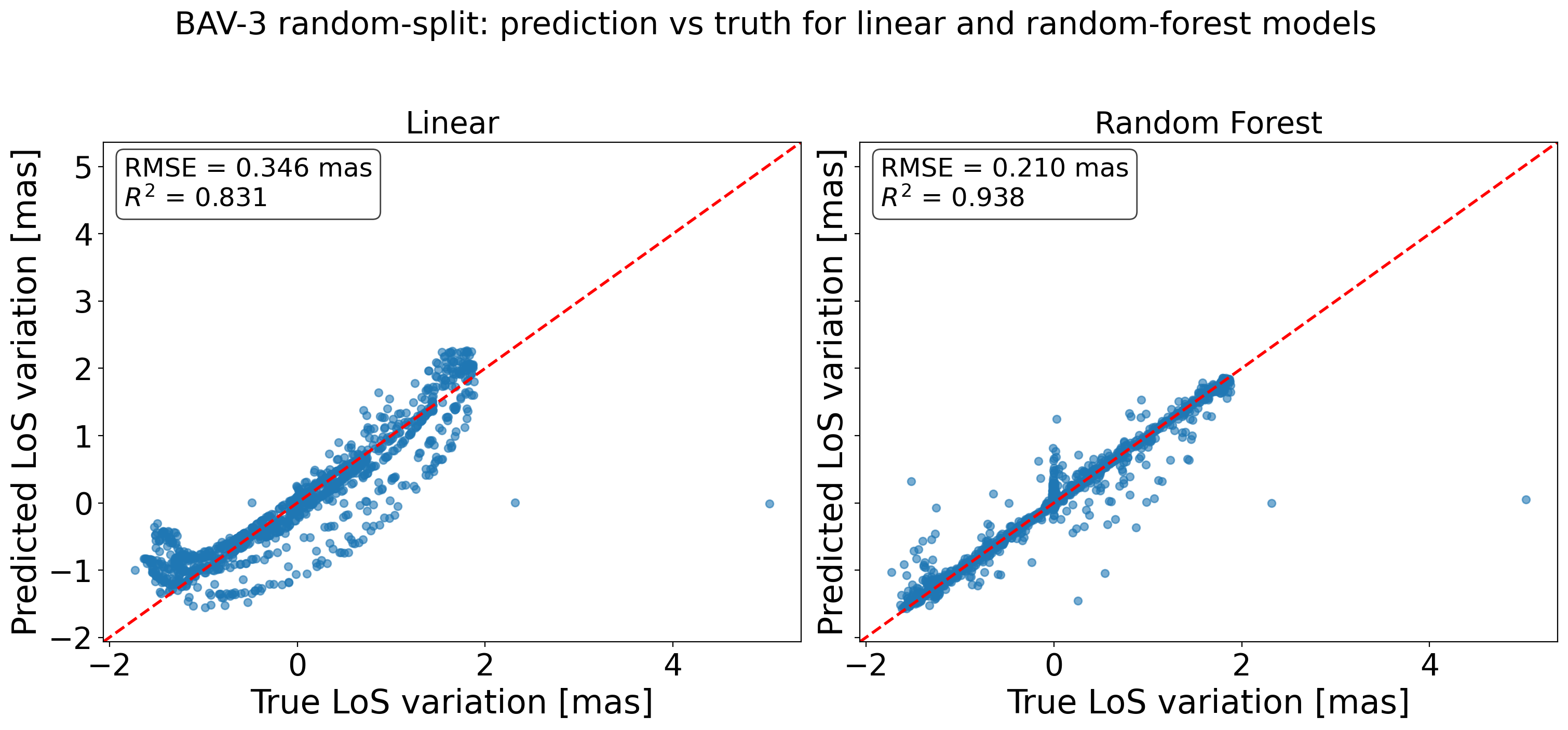}
        \caption{Prediction-versus-observation comparison for the EOO FoV1 experiment using de-trended LIR temperature residuals. The random-forest model reproduces the fringe phase variations more tightly than the linear model, especially at larger excursions. The arcs departing the linear relation correspond to portions of the data for largest SAA.\\
        }
	
	\label{fig:bav3_lin_rf_pred}
\end{figure}

The prediction-versus-truth comparison in Fig.~\ref{fig:bav3_lin_rf_pred} illustrates the difference between the linear and random-forest descriptions in the de-trended EOO experiment. The linear model captures the overall trend, but the relation is broader and shows systematic departures at larger positive and negative fringe phase excursions. The random forest follows the outer part of the dynamic range more tightly than the linear model, especially at larger excursions. This suggests that the residual thermal coupling during the EOO time interval is non-linear, or at most piecewise linear, rather than being fully described by a single global linear combination of the three thermistor residuals. The curved branches visible in the linear-model panel, in particular the lower arcs at negative fringe phase values, are associated with the larger-SAA parts of the EOO sequence. At these SAA values the amplitude of the periodic fringe phase variations is larger, and the residual temperature--fringe phase relation deviates more strongly from a purely linear mapping. The arcs therefore indicate that, after de-trending, the remaining thermal response still contains a non-linear or SAA-dependent component. The random forest captures this branch-dependent behaviour more effectively, especially at larger excursions. This also explains the reduced scatter around the one-to-one relation.
Prediction-versus-observation comparison for the EOO FoV1 experiment using detrended LIR temperature residuals. The random-forest model reproduces the fringe phase variations more tightly than the linear model, especially at larger excursions. 

\subsubsection{Correlation structure of the LIR temperature field.}
 
The regression results are easier to interpret when combined with the correlation structure of the three LIR thermistors. The raw temperature features are strongly correlated. In the full interval, the strongest pair is \texttt{NEI00230}--\texttt{NEI00321}, with $r=0.957$. In the EOO interval, the same pair remains dominant, with $r=0.939$. This is expected if most of the LIR temperature variance is produced by a common ring-wide heating or cooling mode.

\begin{figure}[htbp]
	\centering
	\begin{subfigure}[t]{0.48\columnwidth}
		\centering
		\includegraphics[width=\textwidth]{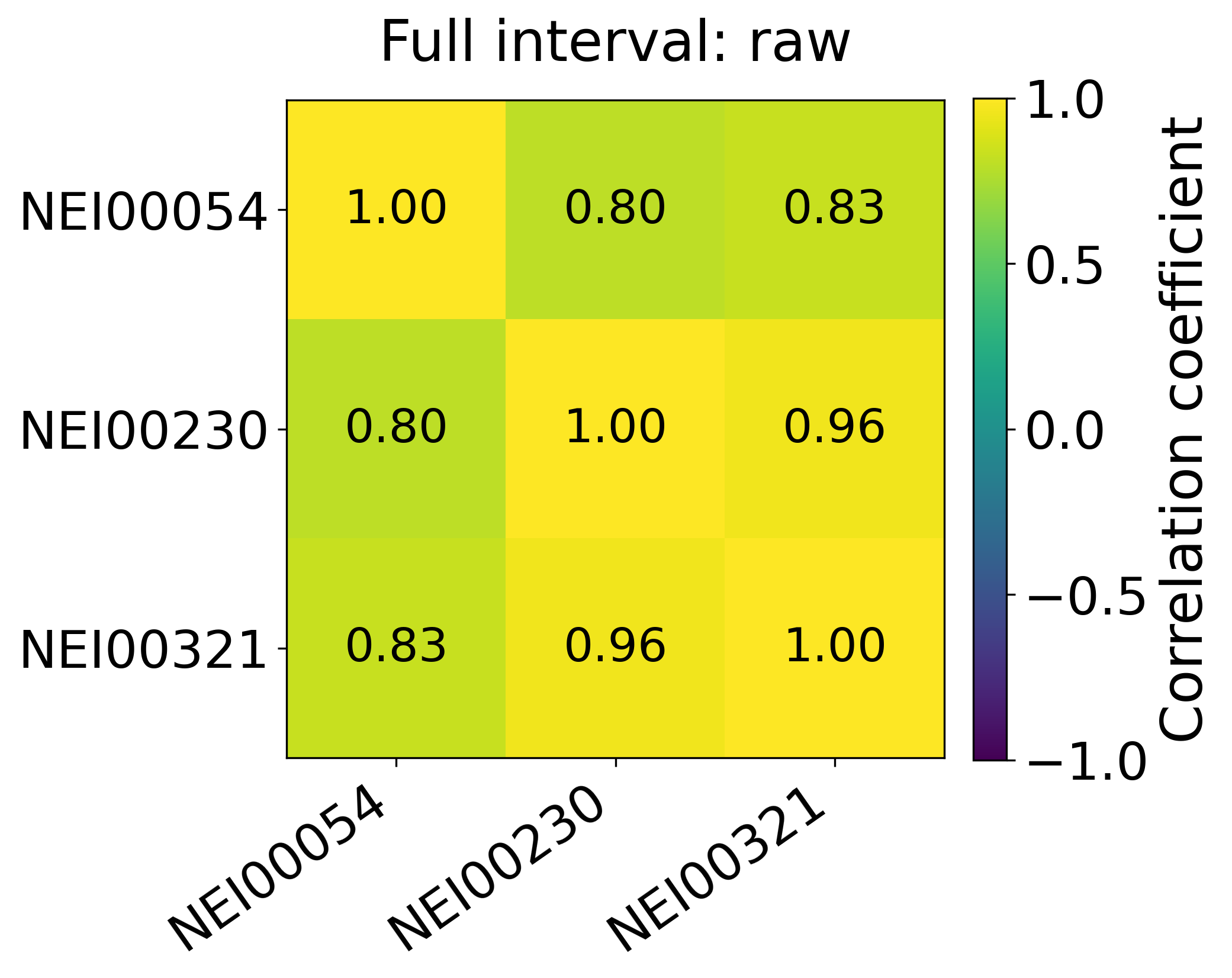}
		\caption{Raw correlations.}
	\end{subfigure}
	\hfill
	\begin{subfigure}[t]{0.48\columnwidth}
		\centering
		\includegraphics[width=\textwidth]{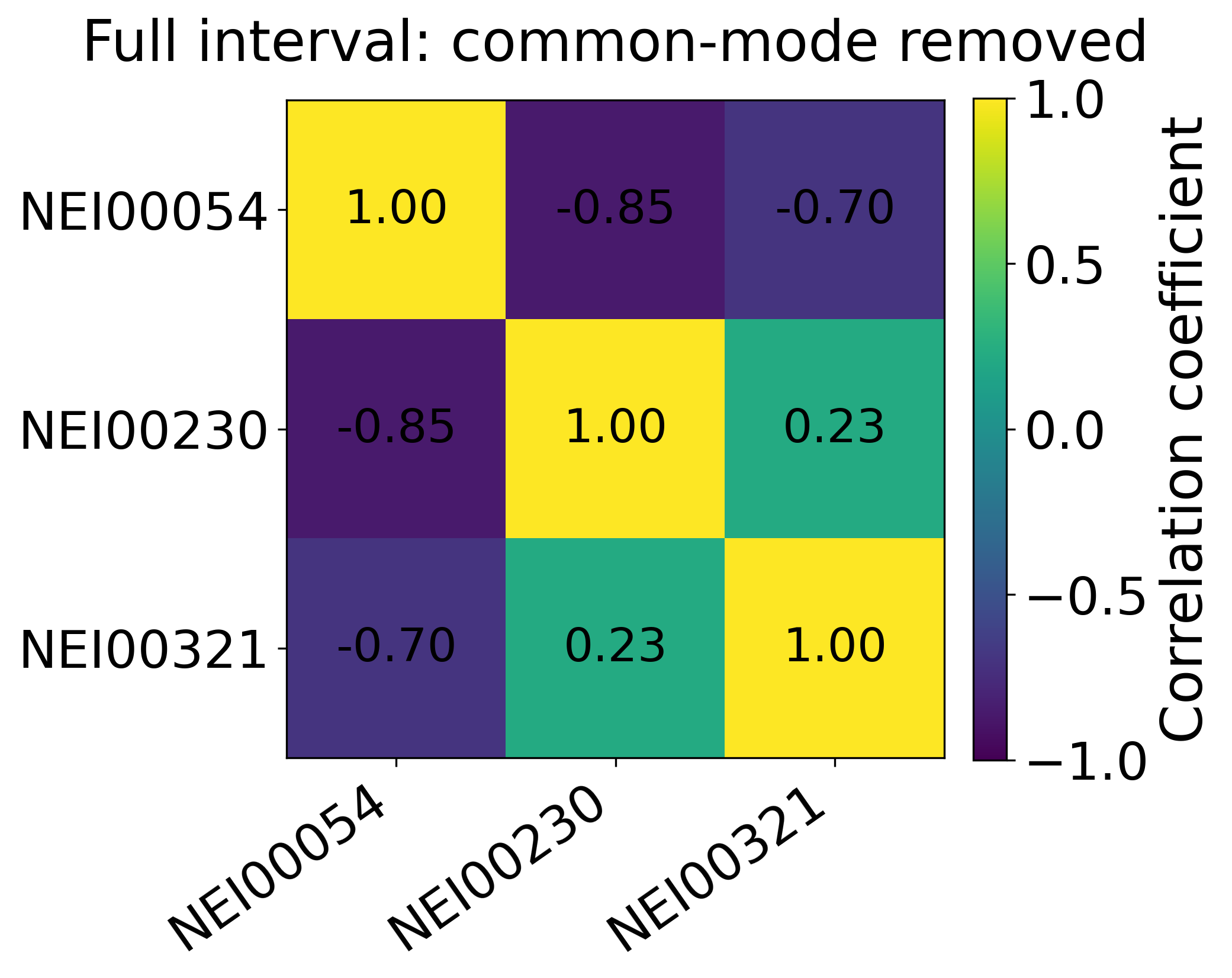}
		\caption{After common-mode removal.}
	\end{subfigure}
	\caption{Feature-correlation structure in the full interval. The raw matrix is dominated by strong positive correlations, while common-mode removal reveals the residual differential thermal pattern.}
	\label{fig:corr_full}
\end{figure}

\begin{figure}[htbp]
	\centering
	\begin{subfigure}[t]{0.48\columnwidth}
		\centering
		\includegraphics[width=\textwidth]{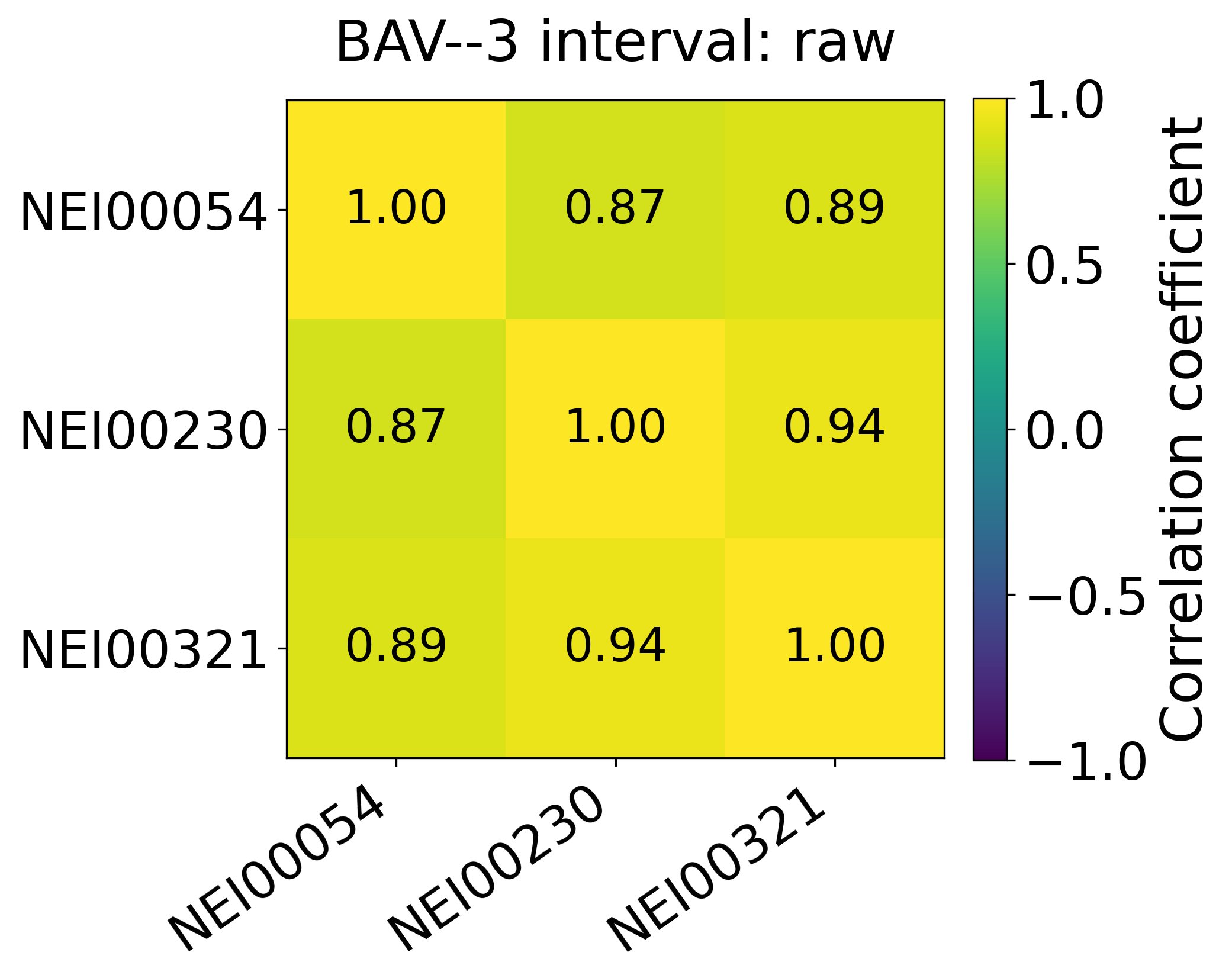}
		\caption{Raw correlations.}
	\end{subfigure}
	\hfill
	\begin{subfigure}[t]{0.48\columnwidth}
		\centering
		\includegraphics[width=\textwidth]{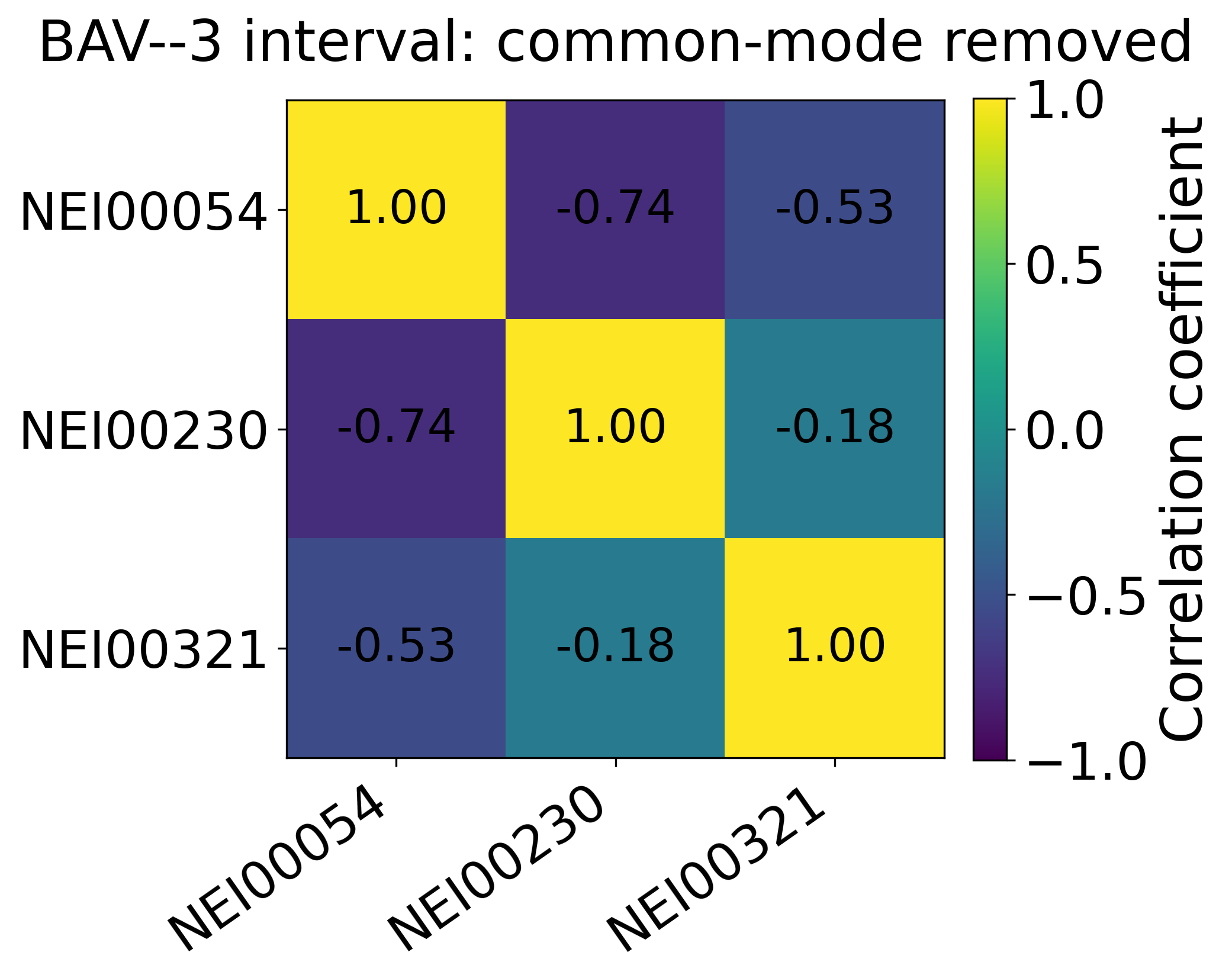}
		\caption{After common-mode removal.}
	\end{subfigure}
	\caption{Feature-correlation structure in the EOO interval. The same qualitative behaviour as in the full interval is present, with a strong common mode and a weaker residual differential component.}
	\label{fig:corr_bav3}
\end{figure}

To isolate the differential thermal structure, we subtracted the mean temperature of the three sensors from each timestamp. After this common-mode removal, the dominant residual relation becomes an anti-correlation between \texttt{NEI00054} and \texttt{NEI00230}, with $r=-0.852$ in the full interval and $r=-0.737$ in the EOO interval. Figures~\ref{fig:corr_full} and \ref{fig:corr_bav3} show the raw and common-mode-removed correlation matrices. The raw matrices are dominated by positive correlations, whereas the common-mode-removed matrices reveal a differential pattern across the ring. This indicates that the LIR thermal state is not purely one-dimensional: a weaker but organised gradient-like component is superposed on the dominant common mode.

The same physical picture appears in the de-trended FoV1 data. In the full interval, the direct correlations of the residual temperature signals with the FoV1 fringe phase are 0.625 for \texttt{NEI00054}, $-0.568$ for \texttt{NEI00230}, and close to zero for \texttt{NEI00321}. In the EOO interval, the pattern strengthens to 0.837, $-0.768$, and 0.014, respectively. The opposite signs of the two dominant thermistors indicate that the relevant thermal driver is not simply the mean LIR temperature. Instead, the fringe phase response is sensitive to a differential thermal pattern across the ring.

\subsubsection{Principal-Component Analysis interpretation.}

Principal-Component Analysis (PCA)  provides a compact way to describe the correlated temperature variations measured by the three LIR thermistors. In this analysis, the input variables are the three temperature channels \texttt{NEI00054}, \texttt{NEI00230}, and \texttt{NEI00321}. Since there are three input channels, PCA returns three principal components. These components should not be interpreted as individual sensors. Rather, each component is a linear combination of the three thermistor signals and describes one characteristic pattern of temperature variation across the LIR.

The first principal component, PC1, describes the direction of largest temperature variance. In both the full and EOO intervals, PC1 explains more than 90\% of the total variance: 90.8\% in the full interval and 93.3\% in the EOO interval. This means that most of the temperature variability measured by the three sensors can be described by a single dominant mode.

The interpretation of PC1 is given by its loadings, which are the weights of the three thermistor signals in the principal component. In the full interval, the PC1 loadings are $(0.555,0.585,0.592)$, and in the EOO interval they are $(0.569,0.579,0.584)$. The three values are all positive and have similar amplitudes. Therefore, PC1 corresponds to a common thermal mode in which all three LIR sensors become warmer or cooler together. This is consistent with the raw correlation analysis, where the strongest pairwise correlation is found between \texttt{NEI00230} and \texttt{NEI00321}. However, PC1 is not identical to this pair; it is a combined mode involving all three thermistors.

The second principal component, PC2, describes the strongest remaining temperature pattern after the common mode represented by PC1 has been removed. In contrast to PC1, PC2 is a differential mode. Its loadings have opposite signs for different sensors, with \texttt{NEI00054} varying against the other two thermistors. Physically, this indicates that the LIR thermal state is not purely one-dimensional. In addition to the dominant common heating and cooling of the ring, there is a weaker organised temperature contrast across the ring. With only three thermistors this should not be over-interpreted as a detailed spatial temperature map, but it provides evidence for a gradient-like thermal component superposed on the common mode.

\begin{figure}[htbp]
	\centering
	\begin{subfigure}[t]{0.48\columnwidth}
		\centering
		\includegraphics[width=\textwidth]{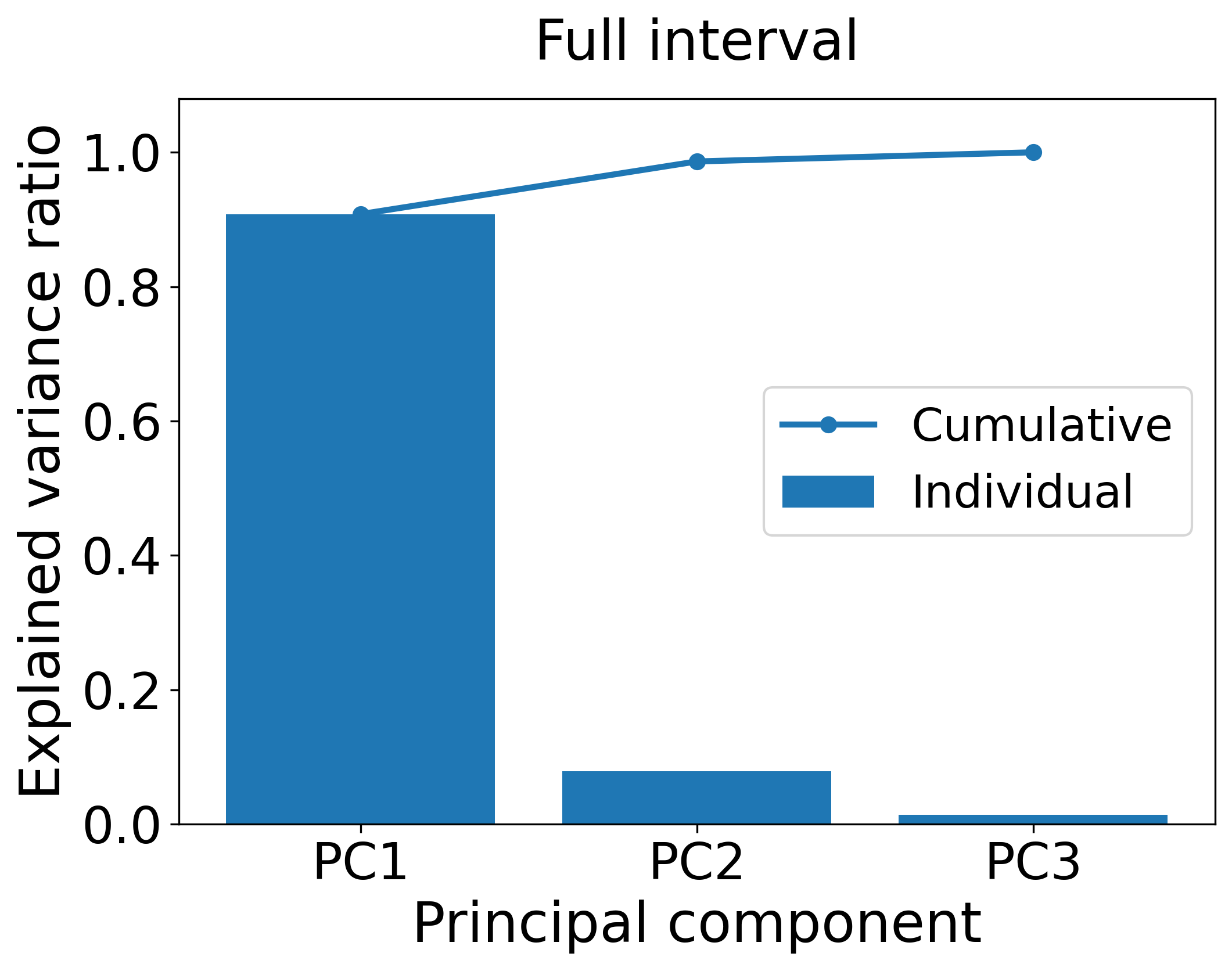}
		\caption{Full interval.}
	\end{subfigure}
	\hfill
	\begin{subfigure}[t]{0.48\columnwidth}
		\centering
		\includegraphics[width=\textwidth]{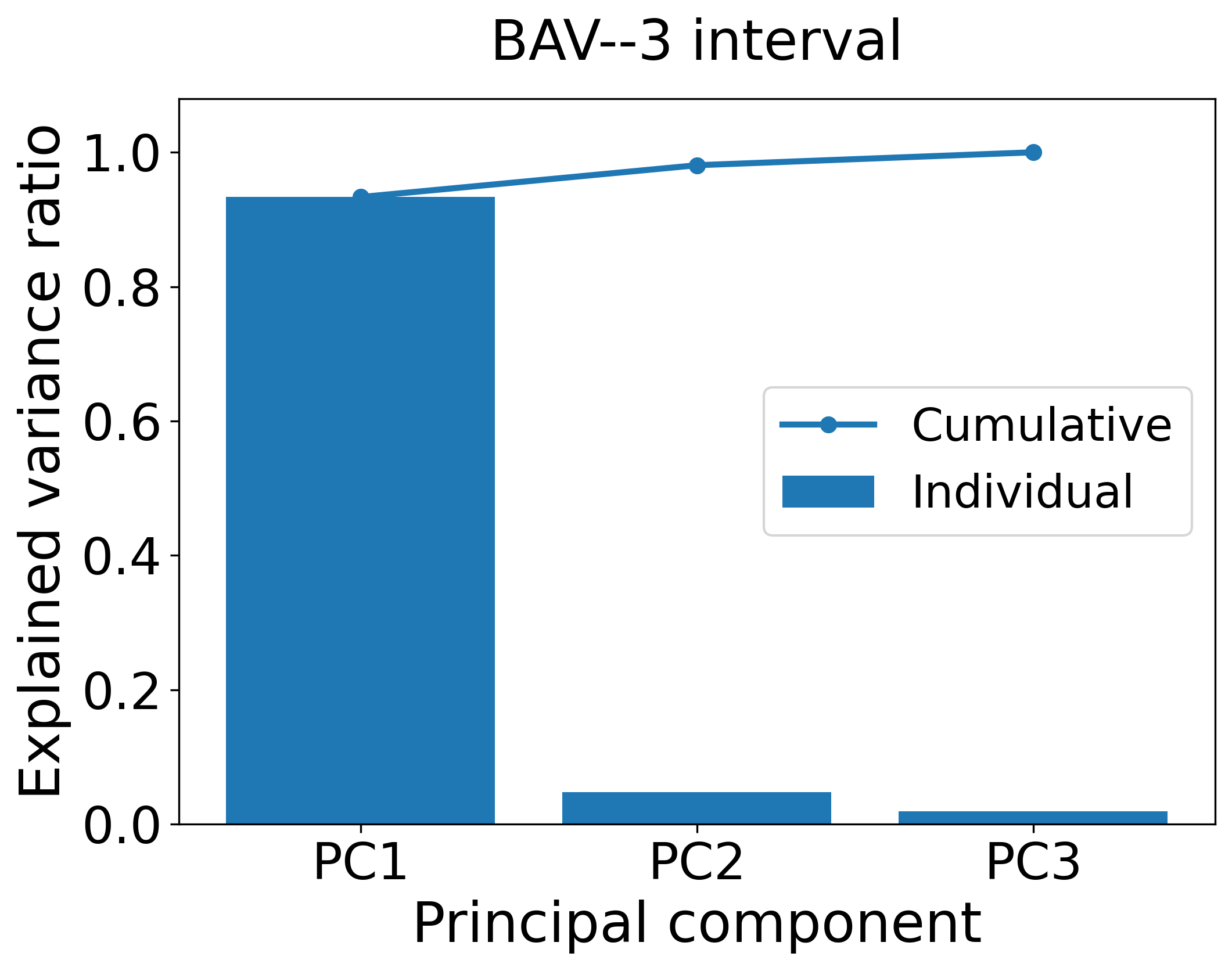}
		\caption{EOO interval.}
	\end{subfigure}
	\caption{PCA explained-variance curves for the three LIR temperature features. In both intervals the first principal component already accounts for more than 90\% of the total variance, consistent with a dominant common thermal mode.}
	\label{fig:pca_lir}
\end{figure}

Figure~\ref{fig:pca_lir} shows the explained-variance curves for the full and EOO intervals, and Table~\ref{tab:corr_pca_summary} summarises the main correlation and PCA diagnostics. In both intervals, a single component is sufficient to exceed the 90\% explained-variance threshold, confirming that the common LIR thermal mode dominates the temperature behaviour.

\begin{table}[htbp]
	\centering
	\caption{Summary of the temperature-feature correlation and PCA diagnostics for the strongest raw pair, {i.e.} \texttt{NEI00230}--\texttt{NEI00321}  .}
	\label{tab:corr_pca_summary}
	\small
	\begin{tabular}{lcccc}
		\toprule
		Interval &  $|r|$ & Max VIF & PC1 variance & PCs for 90\% \\
		\midrule
		Full &   0.957 & 13.9 & 0.908 & 1 \\
		EOO &  0.939 & 10.8 & 0.933 & 1 \\
		\bottomrule
	\end{tabular}
\end{table}

\subsubsection{Physical interpretation and limitations.}
Taken together, the regression, correlation, and PCA analyses support a coherent interpretation. The BAM fringe phase signal contains a measurable LIR-related thermal component. In the averaged-temperature experiments, a large fraction of the fringe phase variability can be recovered from only three LIR temperature channels, especially in the controlled EOO interval. In the de-trended FoV1 experiment, significant predictive power remains even after removal of the dominant long-term thermal trend, showing that the residual thermal structure of the LIR is also relevant.

The thermal state sampled by the three sensors is dominated by a common ring-wide mode, naturally associated with overall heating and cooling of the LIR. However, this is not the whole story. Common-mode subtraction, de-trended fringe phase correlations, and the second principal component all point to an organised differential pattern, approximately contrasting \texttt{NEI00054} against \texttt{NEI00230} and \texttt{NEI00321}. This suggests that the fringe phase response is not controlled solely by the mean temperature of the LIR, but also by internal thermal gradients across it.

From a structural point of view, this is significant. If the LIR were perfectly isolated from the torus and optical system, one would not expect such strong and repeatable predictive power of the fringe phase signal from LIR temperatures alone. The results therefore strengthen the hypothesis that thermal deformation of the LIR in the service module propagates through the spacecraft structure through the payload module despite the intended decoupling provided by the triple bipod support. The observed dependence on interval and feature representation further suggests that the coupling is not a single fixed scalar relation, but depends on the illumination geometry and on the balance between common and differential thermal modes.

These regressions should nevertheless be interpreted as empirical diagnostics rather than as a physical thermal model. The random train/test split tests interpolation within the observed response space can be too simplistic for temporally correlated data. In particular, neighbouring samples may share similar thermal and fringe phase states, so random splitting might not fully test extrapolations to unseen time intervals or new SAA configurations. A time-blocked validation would be needed to quantify the true predictive performance outside the observed EOO response space.

Summarizing, regression fits, correlations and PCA are compatible with the BAM fringe phase being a thermoelastic effect mostly driven by the LIR temperatures.

\section{Discussion and Conclusions}\label{sect:discussion}
Given that the Basic Angle is such a vital element in the measurement principle of {\it Gaia}, a dedicated monitoring device was implemented, the BAM. This study shows it has been essential for the success of the mission, especially since passive BA stability was not possible down to the mission requirements ($\mu$as in angle, pm in mechanical stability).

The BAM working principle has been reviewed and the DR4 released data have been presented. In particular, the data model has been discussed. The capabilities of the Python companion code to this paper have been shown, including data model abstraction, simple CCD reduction, cosmic ray filtering and fringe fitting. In addition to reducing fringe phase noise, cosmic ray analysis reveals itself as a great technique to characterize the radiation environment at L2. The BAM provides high-sensitivity sub-minute 2D data for the whole mission operational timeline.

Two algorithms fitting the interferogram fringes have been presented: forward modeling and cross-correlation. Both measure the main parameter (fringe phase) reaching the precision limit providing complementary views. While forward modeling gives insight on the laser interference physics and additional debugging nuisance parameters, cross-correlation achieves high accuracy model-free measurements. Interestingly enough, neither of them capture the full richness of the basic angle variations, which need additional corrections applied to AGIS in order to retrieve the most accurate results. One key limitation in the BAM, known since the very design, is it only estimates the basic angle variations in a corner of the focal plane, ignoring any local variations that can only be determined using stellar data \citep{DR4-DPACP-208}. BAM measurements can thus be considered high precision (essential) proxies rather than direct measurements. Limited complementary estimates were also routinely determined by ODAS \citep{ODAS} on a daily basis.

The BAM is a short-term monitoring device, which measured the BA using laser interferometry every $\sim$25~s (Sect.~\ref{sect:analysis}). Thus, it is highly sensitive to sudden, or short-term, effects, such as jumps. It was also the BAM, which detected the 6-hour oscillation (Sect.~\ref{sect:Results:BA6}), a major issue that required tuning the reduction strategy by adding BA modelling in AGIS. However, the BAM was less reliable in the long term as subtle changes in the instrument affected the measurements. Moreover, since the BAM has additional optics on top of the astronomical optical path, it was subject to additional influences, for example, temperature changes. 

Astrometry-derived BA values based on stars are absolute and have a straightforward interpretation. This means that during time intervals of more than one day, the values derived by ODAS were much more accurate than those obtained with the BAM. In particular, it is insensitive to the periodic 6~hours variations. The weak point of ODAS is the poor time resolution. Due to the way ODAS works, only one BA value per run (along with all other determined parameters) is derived, i.e. typically slightly less than 24 hours. This makes the temporal sensitivity much inferior to the BAM. While large jumps in the BA would also be detectable in the ODAS BA, smaller ones tend to be smeared out by the far worse time resolution. 

Clearly the two methods complemented each other very much, each mitigating the shortcomings of the other. This explains why both measurements were regularly and jointly analyzed during operations. They provided the most complete picture of the state of the BA in the absence of high accuracy AGIS estimates. While the BA and its monitoring are certainly specific to the {\it Gaia} mission, this shows how important it is to have a large degree of redundancy, when it comes to critical mission parameters. It also reveals the value of dedicated metrology instruments for space missions with extreme stability and calibration requirements, down to the Poisson noise (e.g.{\it Gaia}, Euclid or Roman).

Shortly after the BAM six hours periodic variations were discovered, the LIR was identified as the most probable origin. Sitting on the bottom of the spacecraft, it is rigidly attached to the service module structure and receives strong variable insolation. Dedicated EOO experiments were carried out in early 2025 to determine whether one is truly the result of the other. {\it Gaia} was operated during several days in non-nominal SAA, producing different insolation patterns. The BAM readings were compared to the data collected by the three closest thermal-control system thermistors. That is, BAM data regression fits with different degrees of sophistication were run. These results are a valuable input for the design of future missions with similar temperature-variation sensitive characteristics as {\it Gaia}.

The first analysis is a simple Fourier analysis on the stable periodic variations. It revealed a similar BAM-temperature power spectrum and achieved a good fit, provided dephases were applied to the Fourier components. A second more comprehensive battery of tests were applied to the whole EOO experiments, analyzed either in whole or in chunks and considering both the transient features and the periodic features in isolation. Four algorithms were applied: simple linear regression, ridge regression and non-linear machine learning techniques (multi-layer perceptron and random forest). Interestingly, the results are similar in spirit to those obtained by Fourier techniques: simple linear fits are bad while good results can be obtained if non-linearities are introduced.

These non-physical features demonstrate the correlation between the BAM and LIR temperatures is very high, although a causality relation cannot be fully demonstrated due to the scarcity of data. That is, the LIR thermistors fail to capture the full and rich thermoelastic behaviour of the spacecraft. PCA provides further insight on the high correlation between thermistors (common mode) and their small but important differences. The inability of the thermistors to fully explain the BAM readings is reasonable. They were designed and operated to ensure thermal operational margins and were never intended to provide insight on payload deformations. However, their usefulness has been demonstrated and future space missions could benefit from a careful and more detailed monitoring of temperatures.

\begin{acknowledgements}
This work was financially supported by the European Space Agency (ESA) in the framework of the {\it Gaia} project, and the Ministry of Economy and Technology of the Federal Republic of Germany through the German Space Agency DLR (Deutsches Zentrum f\"ur Luft- und Raumfahrt) via grants 50QG0501, 50QG1401, and 50QG2101.
The authors would like to thank TNO, Airbus Defence \& Space, the {\it Gaia} MOC as well as the {\it Gaia} IDT and Payload Experts groups for the long-term close collaboration. Their contribution was essential to the successful BA monitoring throughout {\it Gaia}’s lifetime.
\end{acknowledgements}

\bibliographystyle{aa}
\bibliography{BA_paper}

@article{FL_Paper,
   title={The First Look of Gaia : Daily data quality and instrument health assessment with automated early warnings},
   ISSN={1432-0746},
   url={http://dx.doi.org/10.1051/0004-6361/202659204},
   DOI={10.1051/0004-6361/202659204},
   journal={\aap},
   publisher={EDP Sciences},
   author={Altmann, M. and Balog, Z. and Löffler, W. and Bastian, U. and Biermann, M. and Sagrista Selles, A. and Davidson, M. and Rowell, N. and Serpell, E. and Abreu Aramburu, A. and Brüsemeister, T. and Crowley, C. and Hauser, M. and Jordan, S. and Martín-Fleitas, J. and Mora, A. and Fernandez del Peloso, E. and Stampa, U.},
   year={2026},
        month = jun,
       volume = {710},
          eid = {A206},
        pages = {A206},
   archivePrefix = {arXiv},
               eprint = {2605.03721},
               primaryClass = {astro-ph.IM},
   month=May }

@ARTICLE{2016A&A...595A...3F,
       author = {{Fabricius}, C. and {Bastian}, U. and {Portell}, J. and {Casta{\~n}eda}, J. and {Davidson}, M. and {Hambly}, N.~C. and {Clotet}, M. and {Biermann}, M. and {Mora}, A. and {Busonero}, D. and {Riva}, A. and {Brown}, A.~G.~A. and {Smart}, R. and {Lammers}, U. and {Torra}, J. and {Drimmel}, R. and {Gracia}, G. and {L{\"o}ffler}, W. and {Spagna}, A. and {Lindegren}, L. and {Klioner}, S. and {Andrei}, A. and {Bach}, N. and {Bramante}, L. and {Br{\"u}semeister}, T. and {Busso}, G. and {Carrasco}, J.~M. and {Gai}, M. and {Garralda}, N. and {Gonz{\'a}lez-Vidal}, J.~J. and {Guerra}, R. and {Hauser}, M. and {Jordan}, S. and {Jordi}, C. and {Lenhardt}, H. and {Mignard}, F. and {Messineo}, R. and {Mulone}, A. and {Serraller}, I. and {Stampa}, U. and {Tanga}, P. and {van Elteren}, A. and {van Reeven}, W. and {Voss}, H. and {Abbas}, U. and {Allasia}, W. and {Altmann}, M. and {Anton}, S. and {Barache}, C. and {Becciani}, U. and {Berthier}, J. and {Bianchi}, L. and {Bombrun}, A. and {Bouquillon}, S. and {Bourda}, G. and {Bucciarelli}, B. and {Butkevich}, A. and {Buzzi}, R. and {Cancelliere}, R. and {Carlucci}, T. and {Charlot}, P. and {Collins}, R. and {Comoretto}, G. and {Cross}, N. and {Crosta}, M. and {de Felice}, F. and {Fienga}, A. and {Figueras}, F. and {Fraile}, E. and {Geyer}, R. and {Hernandez}, J. and {Hobbs}, D. and {Hofmann}, W. and {Liao}, S. and {Licata}, E. and {Martino}, M. and {McMillan}, P.~J. and {Michalik}, D. and {Morbidelli}, R. and {Parsons}, P. and {Pecoraro}, M. and {Ramos-Lerate}, M. and {Sarasso}, M. and {Siddiqui}, H. and {Steele}, I. and {Steidelm{\"u}ller}, H. and {Taris}, F. and {Vecchiato}, A. and {Abreu}, A. and {Anglada}, E. and {Boudreault}, S. and {Cropper}, M. and {Holl}, B. and {Cheek}, N. and {Crowley}, C. and {Fleitas}, J.~M. and {Hutton}, A. and {Osinde}, J. and {Rowell}, N. and {Salguero}, E. and {Utrilla}, E. and {Blagorodnova}, N. and {Soffel}, M. and {Osorio}, J. and {Vicente}, D. and {Cambras}, J. and {Bernstein}, H.-H.},
               title = "{Gaia Data Release 1. Pre-processing and source list creation}",
               journal = {\aap},
               year = 2016,
               month = nov,
               volume = {595},
               eid = {A3},
               pages = {A3},
               doi = {10.1051/0004-6361/201628643},
               archivePrefix = {arXiv},
               eprint = {1609.04273},
               primaryClass = {astro-ph.IM},
               adsurl = {https://ui.adsabs.harvard.edu/abs/2016A&A...595A...3F}
}

@ARTICLE{ODAS,
author = {{L\"offler}, W. and {Bastian}, U. and {Biermann}, M. {Jordan}, S. and {Br\"usemeister}, T. and {Stampa}, U. and {Bernstein}, H.-H.},
       title = "{The one-day astrometric solution for the Gaia mission}",
       year = 2026,
       month = nov,
       volume = {---},
       eid = {---},
       pages = {---}       
}

@INPROCEEDINGS{2016SPIE.9904E..2DM,
       author = {{Mora}, A. and {Biermann}, M. and {Bombrun}, A. and {Boyadjian}, J. and {Chassat}, F. and {Corberand}, P. and {Davidson}, M. and {Doyle}, D. and {Escolar}, D. and {Gielesen}, W.~L.~M. and {Guilpain}, T. and {Hernandez}, J. and {Kirschner}, V. and {Klioner}, S.~A. and {Koeck}, C. and {Laine}, B. and {Lindegren}, L. and {Serpell}, E. and {Tatry}, P. and {Thoral}, P.},
        title = "{Gaia: focus, straylight and basic angle}",
    booktitle = {Space Telescopes and Instrumentation 2016: Optical, Infrared, and Millimeter Wave},
         year = 2016,
       editor = {{MacEwen}, Howard A. and {Fazio}, Giovanni G. and {Lystrup}, Makenzie and {Batalha}, Natalie and {Siegler}, Nicholas and {Tong}, Edward C.},
       series = {Society of Photo-Optical Instrumentation Engineers (SPIE) Conference Series},
       volume = {9904},
        month = jul,
          eid = {99042D},
        pages = {99042D},
          doi = {10.1117/12.2230763},
archivePrefix = {arXiv},
       eprint = {1608.00045},
 primaryClass = {astro-ph.IM},
       adsurl = {https://ui.adsabs.harvard.edu/abs/2016SPIE.9904E..2DM}
}

@INPROCEEDINGS{2014SPIE.9143E..0XM,
       author = {{Mora}, A. and {Biermann}, M. and {Brown}, A.~G.~A. and {Busonero}, D. and {Carminati}, L. and {Carrasco}, J.~M. and {Chassat}, F. and {Erdmann}, M. and {Gielesen}, W.~L.~M. and {Jordi}, C. and {Katz}, D. and {Kohley}, R. and {Lindegren}, L. and {Loeffler}, W. and {Marchal}, O. and {Panuzzo}, P. and {Seabroke}, G. and {Sahlmann}, J. and {Serpell}, E. and {Serraller}, I. and {van Leeuwen}, F. and {van Reeven}, W. and {van den Dool}, T.~C. and {Vosteen}, L.~L.~A.},
        title = "{Gaia on-board metrology: basic angle and best focus}",
    booktitle = {Space Telescopes and Instrumentation 2014: Optical, Infrared, and Millimeter Wave},
         year = 2014,
       editor = {{Oschmann}, Jacobus M., Jr. and {Clampin}, Mark and {Fazio}, Giovanni G. and {MacEwen}, Howard A.},
       series = {Society of Photo-Optical Instrumentation Engineers (SPIE) Conference Series},
       volume = {9143},
        month = aug,
          eid = {91430X},
        pages = {91430X},
          doi = {10.1117/12.2054602},
archivePrefix = {arXiv},
       eprint = {1407.3729},
 primaryClass = {astro-ph.IM},
       adsurl = {https://ui.adsabs.harvard.edu/abs/2014SPIE.9143E..0XM}
}

@inproceedings{10.1117/12.2309016,
author = {W. Gielesen and D. de Bruijn and T. van den Dool and F. Kamphues and E. Meijer and B. C. Braam},
title = {{GAIA basic angle monitoring system}},
volume = {10564},
booktitle = {International Conference on Space Optics, ICSO 2012},
editor = {Bruno Cugny and Errico Armandillo and Nikos Karafolas},
organization = {International Society for Optics and Photonics},
publisher = {SPIE},
pages = {105641Z},
year = {2017},
doi = {10.1117/12.2309016},
URL = {https://doi.org/10.1117/12.2309016}
}

@ARTICLE{2016A&A...595A...1G,
       author = {{Gaia Collaboration} and {Prusti}, T. and {de Bruijne}, J.~H.~J. and {Brown}, A.~G.~A. and {Vallenari}, A. and {Babusiaux}, C. and {Bailer-Jones}, C.~A.~L. and {Bastian}, U. and {Biermann}, M. and {Evans}, D.~W. and {Eyer}, L. and {Jansen}, F. and {Jordi}, C. and {Klioner}, S.~A. and {Lammers}, U. and {Lindegren}, L. and {Luri}, X. and {Mignard}, F. and {Milligan}, D.~J. and {Panem}, C. and {Poinsignon}, V. and {Pourbaix}, D. and {Randich}, S. and {Sarri}, G. and {Sartoretti}, P. and {Siddiqui}, H.~I. and {Soubiran}, C. and {Valette}, V. and {van Leeuwen}, F. and {Walton}, N.~A. and {Aerts}, C. and {Arenou}, F. and {Cropper}, M. and {Drimmel}, R. and {H{\o}g}, E. and {Katz}, D. and {Lattanzi}, M.~G. and {O'Mullane}, W. and {Grebel}, E.~K. and {Holland}, A.~D. and {Huc}, C. and {Passot}, X. and {Bramante}, L. and {Cacciari}, C. and {Casta{\~n}eda}, J. and {Chaoul}, L. and {Cheek}, N. and {De Angeli}, F. and {Fabricius}, C. and {Guerra}, R. and {Hern{\'a}ndez}, J. and {Jean-Antoine-Piccolo}, A. and {Masana}, E. and {Messineo}, R. and {Mowlavi}, N. and {Nienartowicz}, K. and {Ord{\'o}{\~n}ez-Blanco}, D. and {Panuzzo}, P. and {Portell}, J. and {Richards}, P.~J. and {Riello}, M. and {Seabroke}, G.~M. and {Tanga}, P. and {Th{\'e}venin}, F. and {Torra}, J. and {Els}, S.~G. and {Gracia-Abril}, G. and {Comoretto}, G. and {Garcia-Reinaldos}, M. and {Lock}, T. and {Mercier}, E. and {Altmann}, M. and {Andrae}, R. and {Astraatmadja}, T.~L. and {Bellas-Velidis}, I. and {Benson}, K. and {Berthier}, J. and {Blomme}, R. and {Busso}, G. and {Carry}, B. and {Cellino}, A. and {Clementini}, G. and {Cowell}, S. and {Creevey}, O. and {Cuypers}, J. and {Davidson}, M. and {De Ridder}, J. and {de Torres}, A. and {Delchambre}, L. and {Dell'Oro}, A. and {Ducourant}, C. and {Fr{\'e}mat}, Y. and {Garc{\'\i}a-Torres}, M. and {Gosset}, E. and {Halbwachs}, J. -L. and {Hambly}, N.~C. and {Harrison}, D.~L. and {Hauser}, M. and {Hestroffer}, D. and {Hodgkin}, S.~T. and {Huckle}, H.~E. and {Hutton}, A. and {Jasniewicz}, G. and {Jordan}, S. and {Kontizas}, M. and {Korn}, A.~J. and {Lanzafame}, A.~C. and {Manteiga}, M. and {Moitinho}, A. and {Muinonen}, K. and {Osinde}, J. and {Pancino}, E. and {Pauwels}, T. and {Petit}, J. -M. and {Recio-Blanco}, A. and {Robin}, A.~C. and {Sarro}, L.~M. and {Siopis}, C. and {Smith}, M. and {Smith}, K.~W. and {Sozzetti}, A. and {Thuillot}, W. and {van Reeven}, W. and {Viala}, Y. and {Abbas}, U. and {Abreu Aramburu}, A. and {Accart}, S. and {Aguado}, J.~J. and {Allan}, P.~M. and {Allasia}, W. and {Altavilla}, G. and {{\'A}lvarez}, M.~A. and {Alves}, J. and {Anderson}, R.~I. and {Andrei}, A.~H. and {Anglada Varela}, E. and {Antiche}, E. and {Antoja}, T. and {Ant{\'o}n}, S. and {Arcay}, B. and {Atzei}, A. and {Ayache}, L. and {Bach}, N. and {Baker}, S.~G. and {Balaguer-N{\'u}{\~n}ez}, L. and {Barache}, C. and {Barata}, C. and {Barbier}, A. and {Barblan}, F. and {Baroni}, M. and {Barrado y Navascu{\'e}s}, D. and {Barros}, M. and {Barstow}, M.~A. and {Becciani}, U. and {Bellazzini}, M. and {Bellei}, G. and {Bello Garc{\'\i}a}, A. and {Belokurov}, V. and {Bendjoya}, P. and {Berihuete}, A. and {Bianchi}, L. and {Bienaym{\'e}}, O. and {Billebaud}, F. and {Blagorodnova}, N. and {Blanco-Cuaresma}, S. and {Boch}, T. and {Bombrun}, A. and {Borrachero}, R. and {Bouquillon}, S. and {Bourda}, G. and {Bouy}, H. and {Bragaglia}, A. and {Breddels}, M.~A. and {Brouillet}, N. and {Br{\"u}semeister}, T. and {Bucciarelli}, B. and {Budnik}, F. and {Burgess}, P. and {Burgon}, R. and {Burlacu}, A. and {Busonero}, D. and {Buzzi}, R. and {Caffau}, E. and {Cambras}, J. and {Campbell}, H. and {Cancelliere}, R. and {Cantat-Gaudin}, T. and {Carlucci}, T. and {Carrasco}, J.~M. and {Castellani}, M. and {Charlot}, P. and {Charnas}, J. and {Charvet}, P. and {Chassat}, F. and {Chiavassa}, A. and {Clotet}, M. and {Cocozza}, G. and {Collins}, R.~S. and {Collins}, P. and {Costigan}, G.},
        title = "{The Gaia mission}",
      journal = {\aap},
         year = 2016,
        month = nov,
       volume = {595},
          eid = {A1},
        pages = {A1},
          doi = {10.1051/0004-6361/201629272},
archivePrefix = {arXiv},
       eprint = {1609.04153},
 primaryClass = {astro-ph.IM},
       adsurl = {https://ui.adsabs.harvard.edu/abs/2016A&A...595A...1G}
}

@ARTICLE{2021A&A...649A...2L,
       author = {{Lindegren}, L. and {Klioner}, S.~A. and {Hern{\'a}ndez}, J. and {Bombrun}, A. and {Ramos-Lerate}, M. and {Steidelm{\"u}ller}, H. and {Bastian}, U. and {Biermann}, M. and {de Torres}, A. and {Gerlach}, E. and {Geyer}, R. and {Hilger}, T. and {Hobbs}, D. and {Lammers}, U. and {McMillan}, P.~J. and {Stephenson}, C.~A. and {Casta{\~n}eda}, J. and {Davidson}, M. and {Fabricius}, C. and {Gracia-Abril}, G. and {Portell}, J. and {Rowell}, N. and {Teyssier}, D. and {Torra}, F. and {Bartolom{\'e}}, S. and {Clotet}, M. and {Garralda}, N. and {Gonz{\'a}lez-Vidal}, J.~J. and {Torra}, J. and {Abbas}, U. and {Altmann}, M. and {Anglada Varela}, E. and {Balaguer-N{\'u}{\~n}ez}, L. and {Balog}, Z. and {Barache}, C. and {Becciani}, U. and {Bernet}, M. and {Bertone}, S. and {Bianchi}, L. and {Bouquillon}, S. and {Brown}, A.~G.~A. and {Bucciarelli}, B. and {Busonero}, D. and {Butkevich}, A.~G. and {Buzzi}, R. and {Cancelliere}, R. and {Carlucci}, T. and {Charlot}, P. and {Cioni}, M. -R.~L. and {Crosta}, M. and {Crowley}, C. and {del Peloso}, E.~F. and {del Pozo}, E. and {Drimmel}, R. and {Esquej}, P. and {Fienga}, A. and {Fraile}, E. and {Gai}, M. and {Garcia-Reinaldos}, M. and {Guerra}, R. and {Hambly}, N.~C. and {Hauser}, M. and {Jan{\ss}en}, K. and {Jordan}, S. and {Kostrzewa-Rutkowska}, Z. and {Lattanzi}, M.~G. and {Liao}, S. and {Licata}, E. and {Lister}, T.~A. and {L{\"o}ffler}, W. and {Marchant}, J.~M. and {Masip}, A. and {Mignard}, F. and {Mints}, A. and {Molina}, D. and {Mora}, A. and {Morbidelli}, R. and {Murphy}, C.~P. and {Pagani}, C. and {Panuzzo}, P. and {Pe{\~n}alosa Esteller}, X. and {Poggio}, E. and {Re Fiorentin}, P. and {Riva}, A. and {Sagrist{\`a} Sell{\'e}s}, A. and {Sanchez Gimenez}, V. and {Sarasso}, M. and {Sciacca}, E. and {Siddiqui}, H.~I. and {Smart}, R.~L. and {Souami}, D. and {Spagna}, A. and {Steele}, I.~A. and {Taris}, F. and {Utrilla}, E. and {van Reeven}, W. and {Vecchiato}, A.},
        title = "{Gaia Early Data Release 3. The astrometric solution}",
      journal = {\aap},
         year = 2021,
        month = may,
       volume = {649},
          eid = {A2},
        pages = {A2},
          doi = {10.1051/0004-6361/202039709},
archivePrefix = {arXiv},
       eprint = {2012.03380},
 primaryClass = {astro-ph.IM},
       adsurl = {https://ui.adsabs.harvard.edu/abs/2021A&A...649A...2L}
}

@INPROCEEDINGS{2012SPIE.8442E..1RG,
       author = {{Gielesen}, W. and {de Bruijn}, D. and {van den Dool}, T. and {Kamphues}, F. and {Meijer}, E. and {Calvel}, B. and {Laborie}, A. and {Monteiro}, D. and {Coatantiec}, C. and {Touzeau}, S. and {Erdmann}, M. and {Gare}, P.},
        title = "{Gaia basic angle monitoring system}",
    booktitle = {Space Telescopes and Instrumentation 2012: Optical, Infrared, and Millimeter Wave},
         year = 2012,
       editor = {{Clampin}, Mark C. and {Fazio}, Giovanni G. and {MacEwen}, Howard A. and {Oschmann}, Jr., Jacobus M.},
       series = {Society of Photo-Optical Instrumentation Engineers (SPIE) Conference Series},
       volume = {8442},
        month = sep,
          eid = {84421R},
        pages = {84421R},
          doi = {10.1117/12.926322},
       adsurl = {https://ui.adsabs.harvard.edu/abs/2012SPIE.8442E..1RG}
}

@INPROCEEDINGS{2013SPIE.8863E..0GG,
       author = {{Gielesen}, W. and {de Bruijn}, D. and {van den Dool}, T. and {Kamphues}, F. and {Mekking}, J. and {Calvel}, B. and {Laborie}, A. and {Coatantiec}, C. and {Touzeau}, S. and {Erdmann}, M. and {Gare}, P. and {Monteiro}, D.},
        title = "{Gaia basic angle monitoring system}",
    booktitle = {Cryogenic Optical Systems and Instruments 2013},
         year = 2013,
       editor = {{Heaney}, James B. and {Kvamme}, E.~T.},
       series = {Society of Photo-Optical Instrumentation Engineers (SPIE) Conference Series},
       volume = {8863},
        month = sep,
          eid = {88630G},
        pages = {88630G},
          doi = {10.1117/12.2026928},
       adsurl = {https://ui.adsabs.harvard.edu/abs/2013SPIE.8863E..0GG}
}

@ARTICLE{1994A&A...287..338N,
       author = {{Nordstroem}, B. and {Latham}, David W. and {Morse}, Jon A. and {Milone}, A.~A.~E. and {Kurucz}, R.~L. and {Andersen}, J. and {Stefanik}, R.~P.},
        title = "{Cross-correlation radial-velocity techniques for rotating F stars.}",
      journal = {\aap},
         year = 1994,
        month = jul,
       volume = {287},
        pages = {338-347},
       adsurl = {https://ui.adsabs.harvard.edu/abs/1994A&A...287..338N}
}

@ARTICLE{1996A&A...305..146G,
       author = {{Gunn}, A.~G. and {Hall}, J.~C. and {Lockwood}, G.~W. and {Doyle}, J.~G.},
        title = "{Cross-correlation radial velocity measurements of chromospherically active binaries.}",
      journal = {\aap},
         year = 1996,
        month = jan,
       volume = {305},
        pages = {146},
       adsurl = {https://ui.adsabs.harvard.edu/abs/1996A&A...305..146G}
}

@ARTICLE{2007AJ....134.1843A,
       author = {{Allende Prieto}, Carlos},
        title = "{Velocities from Cross-Correlation: A Guide for Self-Improvement}",
      journal = {\aj},
         year = 2007,
        month = nov,
       volume = {134},
       number = {5},
        pages = {1843-1848},
          doi = {10.1086/522051},
archivePrefix = {arXiv},
       eprint = {0707.2764},
 primaryClass = {astro-ph},
       adsurl = {https://ui.adsabs.harvard.edu/abs/2007AJ....134.1843A}
}

@UNPUBLISHED{LL:2004BASNOCODE,
author = {U.~Bastian},
title={{T}he maximum reachable astrometric precision - {T}he {C}ramer-{R}ao {L}imit},
institution={},
year={2004},
month={April},
url={http://www.rssd.esa.int/doc_fetch.php?id=2939027},
note={Gaia DPAC public document 2004BASNOCODE},
type={Technical note}
}

@INPROCEEDINGS{1978moas.coll..197L,
   author = {{Lindegren}, L.},
    title = "{Photoelectric astrometry - A comparison of methods for precise image location}",
booktitle = {IAU Colloq. 48: Modern Astrometry},
     year = 1978,
   editor = {{Prochazka}, F.~V. and {Tucker}, R.~H.},
    pages = {197-217},
   adsurl = {http://adsabs.harvard.edu/abs/1978moas.coll..197L}
}

@ARTICLE{2018A&A...616A...2L,
       author = {{Lindegren}, L. and {Hern{\'a}ndez}, J. and {Bombrun}, A. and {Klioner}, S. and {Bastian}, U. and {Ramos-Lerate}, M. and {de Torres}, A. and {Steidelm{\"u}ller}, H. and {Stephenson}, C. and {Hobbs}, D. and {Lammers}, U. and {Biermann}, M. and {Geyer}, R. and {Hilger}, T. and {Michalik}, D. and {Stampa}, U. and {McMillan}, P.~J. and {Casta{\~n}eda}, J. and {Clotet}, M. and {Comoretto}, G. and {Davidson}, M. and {Fabricius}, C. and {Gracia}, G. and {Hambly}, N.~C. and {Hutton}, A. and {Mora}, A. and {Portell}, J. and {van Leeuwen}, F. and {Abbas}, U. and {Abreu}, A. and {Altmann}, M. and {Andrei}, A. and {Anglada}, E. and {Balaguer-N{\'u}{\~n}ez}, L. and {Barache}, C. and {Becciani}, U. and {Bertone}, S. and {Bianchi}, L. and {Bouquillon}, S. and {Bourda}, G. and {Br{\"u}semeister}, T. and {Bucciarelli}, B. and {Busonero}, D. and {Buzzi}, R. and {Cancelliere}, R. and {Carlucci}, T. and {Charlot}, P. and {Cheek}, N. and {Crosta}, M. and {Crowley}, C. and {de Bruijne}, J. and {de Felice}, F. and {Drimmel}, R. and {Esquej}, P. and {Fienga}, A. and {Fraile}, E. and {Gai}, M. and {Garralda}, N. and {Gonz{\'a}lez-Vidal}, J.~J. and {Guerra}, R. and {Hauser}, M. and {Hofmann}, W. and {Holl}, B. and {Jordan}, S. and {Lattanzi}, M.~G. and {Lenhardt}, H. and {Liao}, S. and {Licata}, E. and {Lister}, T. and {L{\"o}ffler}, W. and {Marchant}, J. and {Martin-Fleitas}, J.-M. and {Messineo}, R. and {Mignard}, F. and {Morbidelli}, R. and {Poggio}, E. and {Riva}, A. and {Rowell}, N. and {Salguero}, E. and {Sarasso}, M. and {Sciacca}, E. and {Siddiqui}, H. and {Smart}, R.~L. and {Spagna}, A. and {Steele}, I. and {Taris}, F. and {Torra}, J. and {van Elteren}, A. and {van Reeven}, W. and {Vecchiato}, A.},
        title = "{Gaia Data Release 2. The astrometric solution}",
      journal = {\aap},
         year = 2018,
        month = aug,
       volume = {616},
          eid = {A2},
        pages = {A2},
          doi = {10.1051/0004-6361/201832727},
archivePrefix = {arXiv},
       eprint = {1804.09366},
 primaryClass = {astro-ph.IM},
       adsurl = {https://ui.adsabs.harvard.edu/abs/2018A&A...616A...2L}
}

@mastersthesis{kirsch2018,
  author  = "Kirsch, C.~T.",
  title   = "The Cosmic Ray Background at L2 as Seen in Gaia Observations",
  school  = "Dr. Karl Remeis-Sternwarte Bamberg. Friedrich-Alexander-Universit{\"a}t Erlangen-N{\"u}rnberg",
  year    = "2018",
  url    = "https://www.sternwarte.uni-erlangen.de/docs/theses/2018-10_Kirsch.pdf",
}

@ARTICLE{2016A&A...595A...4L,
       author = {{Lindegren}, L. and {Lammers}, U. and {Bastian}, U. and {Hern{\'a}ndez}, J. and {Klioner}, S. and {Hobbs}, D. and {Bombrun}, A. and {Michalik}, D. and {Ramos-Lerate}, M. and {Butkevich}, A. and {Comoretto}, G. and {Joliet}, E. and {Holl}, B. and {Hutton}, A. and {Parsons}, P. and {Steidelm{\"u}ller}, H. and {Abbas}, U. and {Altmann}, M. and {Andrei}, A. and {Anton}, S. and {Bach}, N. and {Barache}, C. and {Becciani}, U. and {Berthier}, J. and {Bianchi}, L. and {Biermann}, M. and {Bouquillon}, S. and {Bourda}, G. and {Br{\"u}semeister}, T. and {Bucciarelli}, B. and {Busonero}, D. and {Carlucci}, T. and {Casta{\~n}eda}, J. and {Charlot}, P. and {Clotet}, M. and {Crosta}, M. and {Davidson}, M. and {de Felice}, F. and {Drimmel}, R. and {Fabricius}, C. and {Fienga}, A. and {Figueras}, F. and {Fraile}, E. and {Gai}, M. and {Garralda}, N. and {Geyer}, R. and {Gonz{\'a}lez-Vidal}, J.~J. and {Guerra}, R. and {Hambly}, N.~C. and {Hauser}, M. and {Jordan}, S. and {Lattanzi}, M.~G. and {Lenhardt}, H. and {Liao}, S. and {L{\"o}ffler}, W. and {McMillan}, P.~J. and {Mignard}, F. and {Mora}, A. and {Morbidelli}, R. and {Portell}, J. and {Riva}, A. and {Sarasso}, M. and {Serraller}, I. and {Siddiqui}, H. and {Smart}, R. and {Spagna}, A. and {Stampa}, U. and {Steele}, I. and {Taris}, F. and {Torra}, J. and {van Reeven}, W. and {Vecchiato}, A. and {Zschocke}, S. and {de Bruijne}, J. and {Gracia}, G. and {Raison}, F. and {Lister}, T. and {Marchant}, J. and {Messineo}, R. and {Soffel}, M. and {Osorio}, J. and {de Torres}, A. and {O'Mullane}, W.},
        title = "{Gaia Data Release 1. Astrometry: one billion positions, two million proper motions and parallaxes}",
      journal = {\aap},
         year = 2016,
        month = nov,
       volume = {595},
          eid = {A4},
        pages = {A4},
          doi = {10.1051/0004-6361/201628714},
archivePrefix = {arXiv},
       eprint = {1609.04303},
 primaryClass = {astro-ph.GA},
       adsurl = {https://ui.adsabs.harvard.edu/abs/2016A&A...595A...4L}
}

@book{rabiner1975theory,
  title={Theory and Application of Digital Signal Processing},
  author={Rabiner, L.R. and Gold, B.},
  isbn={9780139141010},
  lccn={74022332},
  series={Prentice-Hall signal processing series},
  url={https://books.google.es/books?id=iAxTAAAAMAAJ},
  year={1975},
  publisher={Prentice-Hall}
}

@techreport{LL:GAIA-EST-RD-00553,
   author = {{ESA~Gaia~Project}},
   title={{G}aia {M}ission {R}equirement {D}ocument},
   institution={},
   year={2013},
   month={May},
   url={https://dms.cosmos.esa.int/cs/livelink/Open/},
   note={},
   llnote={Status: valid document; BibTeX entry created: 2026-07-01},
   livelinknumber={GAIA-EST-RD-00553},
   livelinkshortnumber={{GAIA-EST-RD-00553}}
}

@techreport{LL:LL-105,
   author = {L.~Lindegren},
   title={{A}nalysis of {B}{A}{M} data},
   institution={Lund Observatory},
   year={2014},
   month={June},
   url={https://dms.cosmos.esa.int/cs/livelink/Open/3262580},
   note={},
   llnote={Status: valid document; BibTeX entry created: 2014-06-17},
   livelinknumber={GAIA-C3-TN-LU-LL-105},
   livelinkshortnumber={{LL-105}}
}

@techreport{LL:LL-111,
   author = {L.~Lindegren},
   title={{A}nalysis of {B}{A}{M} data {I}{I}},
   institution={Lund Observatory},
   year={2015},
   month={August},
   url={https://dms.cosmos.esa.int/cs/livelink/Open/3365568},
   note={},
   llnote={Status: valid document; BibTeX entry created: 2015-08-19},
   livelinknumber={GAIA-C3-TN-LU-LL-111},
   livelinkshortnumber={{LL-111}}
}

@techreport{LL:LL-114,
   author = {L.~Lindegren},
   title={{A}nalysis of {B}{A}{M} data {I}{I}{I}},
   institution={Lund Observatory},
   year={2015},
   month={October},
   url={https://dms.cosmos.esa.int/cs/livelink/Open/3369650},
   note={},
   llnote={Status: valid document; BibTeX entry created: 2015-10-06},
   livelinknumber={GAIA-C3-TN-LU-LL-114},
   livelinkshortnumber={{LL-114}}
}

@techreport{LL:LL-118,
   author = {L.~Lindegren and D.~Michalik},
   title={{A}nalysis of {B}{A}{M} data {I}{V}},
   institution={Lund Observatory},
   year={2016},
   month={November},
   url={https://dms.cosmos.esa.int/cs/livelink/Open/3456777},
   note={},
   llnote={Status: valid document; BibTeX entry created: 2016-11-14},
   livelinknumber={GAIA-C3-TN-LU-LL-118},
   livelinkshortnumber={{LL-118}}
}

@techreport{LL:LL-130,
   author = {L.~Lindegren},
   title={{A}nalysis of {B}{A}{M} data {V}},
   institution={Lund Observatory},
   year={2022},
   month={November},
   url={https://dms.cosmos.esa.int/cs/livelink/Open/1609848},
   note={},
   llnote={Status: valid document; BibTeX entry created: 2022-11-07},
   livelinknumber={GAIA-C3-TN-LU-LL-130},
   livelinkshortnumber={{LL-130}}
}

@article{DR4-DPACP-208,
	author = {{Hernandez}, J. and {et al.}},
	title = "{Gaia Data Release 4: The astrometric solution}",
	year = 2026,
	journal = {in prep.}
}

@article{crowley_2026,
	author = {{Crowley}, C. and {et al.}},
	title = "{The L2 radiation environment and its impact on the Gaia detectors: a full-mission summary}",
	year = 2026,
	journal = {in prep.}
}

\begin{appendix}
\onecolumn
\nolinenumbers

\section{Forward model mathematical formulation \label{appendix:forwardModelMaths}}

\subsection{Function values}

The model function is a simplification of that shown in \citet{2014SPIE.9143E..0XM}. First, the TDI read-out background $B(i, j)$ has been estimated using real measurements acquired in a special operational mode as $B(i, j) = B(j)$, a sole function of the AC index $j$, instead of an integration of the TDI irradiance model. Second, the same value was used for both beam waists to avoid unphysical solutions with very dissimilar values (one wide and one narrow component). Third, internal natural units instead of SI have been used.

\begin{figure}[h!]
  \begin{center}
  \includegraphics[width=0.6\hsize]{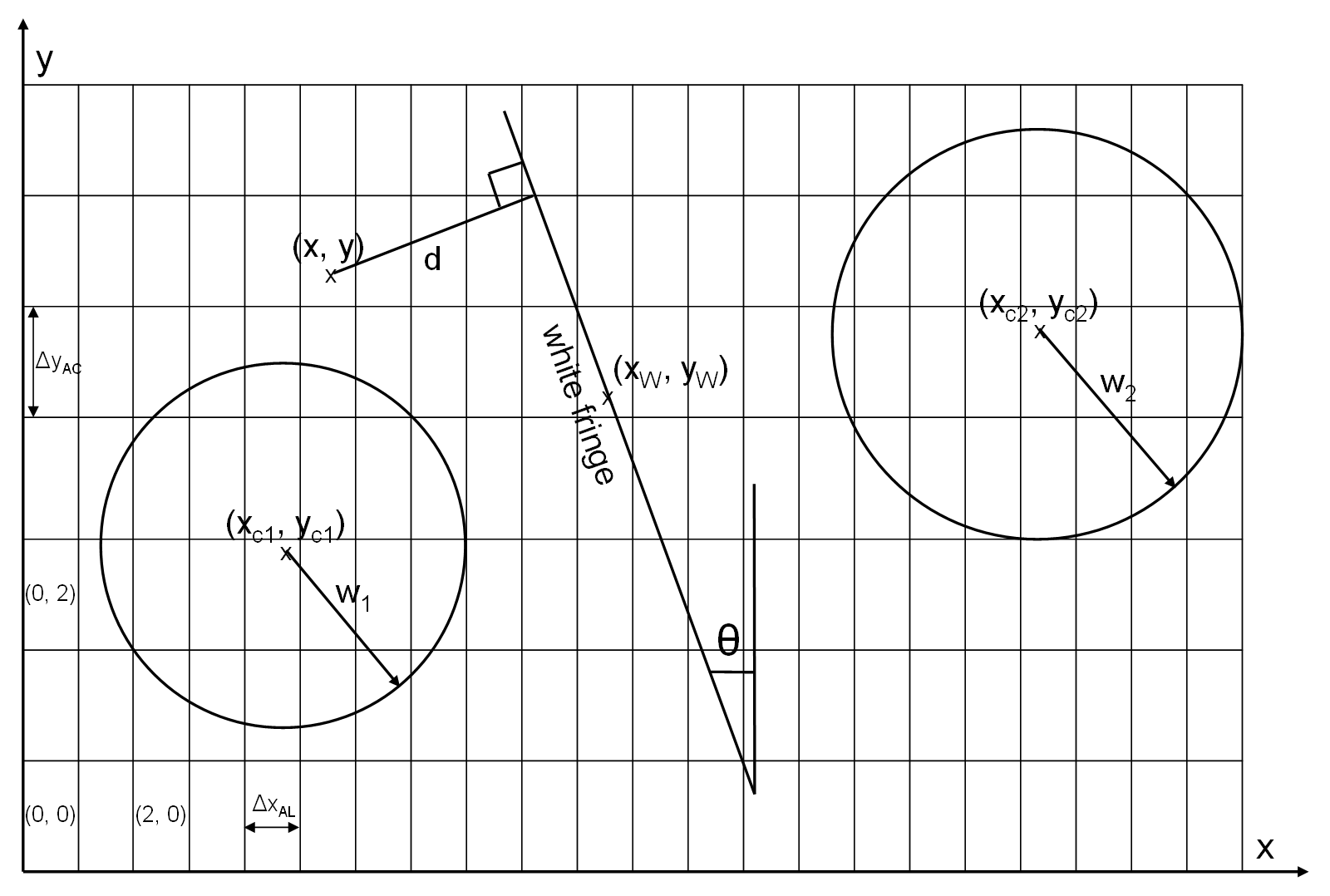}
  \end{center}
\caption{Generation of BAM images: pixelisation. The irradiance produced by two interfering Gaussian beams is integrated to obtain the number $N (i, j)$ of electrons collected per pixel $(i, j)$. Note the real beam waists are much broader and mostly overlap with each other. They are depicted narrower for clarity.
\label{fig:pixels}}
\end{figure}

The number of electrons $N$ collected by each sample $(i, j)$ during stare mode can be obtained integrating in $x$ and $y$. Figure~\ref{fig:pixels} shows the model layout for sample integration. 

\begin{equation}
  N(i,j) = \int_{ i \Delta x_{\rm AL} }^{ (i + 1) \Delta x_{\rm AL} }
                \frac{dx}{\Delta x_{\rm AL}}
           \int_{ j \Delta y_{\rm AC} }^{ (j + 1) \Delta y_{\rm AC} }
                \frac{dy}{\Delta y_{\rm AC}}
           \left({ I_{G1} + I_{G2} + 2 \sqrt{I_{G1} I_{G2}} \cos \delta }\right)
           + {\rm Sky}
\label{eq:pixel_integration}
\end{equation}
where
\begin{equation}
  I_G(x,y) = I_0 \exp \left({-2 \frac{ (x - x_c)^2 \Delta x_{\rm AL}^2 + (y - y_c)^2 \Delta y_{\rm AC} }{w^2}}\right)
\end{equation}

\begin{equation}
  \delta (x, y) = \frac{2 \pi}{P} \left({
  \cos \theta (x - x_{\rm ref })
  + \sin \theta \frac{\Delta y_{\rm AC}}{\Delta x_{\rm AL}} (y - y_{\rm ref })
  }\right) 
\end{equation}
with $I_{0, 1/2}$ being the Gaussian peak intensity for beams 1 and 2 in electrons, $w$ the common Gaussian beam waist in meters compared to the nominal room temperature pixel sizes $\Delta x_{\rm AL}$ and $\Delta y_{\rm AC}$, $x_{c1/2}$ and $y_{c1/2}$ are the central peak location for the Gaussian beams 1 and 2 in AL and AC samples, $x_{\rm ref}$ and $y_{\rm ref}$ the position of the reference fringe in $x_{\rm AL}$  and $y_{\rm AC}$ samples, $\theta$ the fringes angle with respect to the AC direction in degrees, $P$ the fringe period in AL samples and Sky an additional constant offset in electrons (which might sometimes be negative). 

Integrations are optional. Function and derivative evaluation can be done either as a single value per sample or using a 3 point Gaussian quadrature both in AL and AC. That integration should provide exact results for smoothly varying functions up to order 5, which seems more than enough to account for variations within each BAM sample. However, it needs a nine-fold increase in time execution. Gaussian quadrature was used during operations and in the First Look analysis but it seems an overkill a posteriori. Some comparisons of the fringe position obtained with and without integration shows standard deviations below 0.1~$\mu$as. The companion Python code offers both evaluation modes.

Note with this formulation the phase $\delta$ can be negative to make the derivatives simpler. This is not a problem because it is introduced into a cosine, which is an even function. The derivatives with respect to the different variables are provided below.

\subsection{Derivative: Gaussian peak intensity}

\begin{equation}
  \frac {\partial N(i,j)} {\partial I_{0, 1/2}} = 
           \int_{ i \Delta x_{\rm AL} }^{ (i + 1) \Delta x_{\rm AL} }
                \frac{dx}{\Delta x_{\rm AL}}
           \int_{ j \Delta y_{\rm AC} }^{ (j + 1) \Delta y_{\rm AC} }
                \frac{dy}{\Delta y_{\rm AC}}
           \left({ \frac{ I_{G1/2} + \sqrt{I_{G1} I_{G2}} \cos \delta }{I_{0, 1/2}} }\right)
\end{equation}

\subsubsection{Derivative: Gaussian beam waist}

\begin{equation}
  \begin{array}{ll}
    \displaystyle \frac {\partial N(i,j)} {\partial w} = 
      & \displaystyle \int_{ i \Delta x_{\rm AL} }^{ (i + 1) \Delta x_{\rm AL} }
                \frac{dx}{\Delta x_{\rm AL}}
        \int_{ j \Delta y_{\rm AC} }^{ (j + 1) \Delta y_{\rm AC} }
                \frac{dy}{\Delta y_{\rm AC}}
       \left\{{\displaystyle \left({ I_{G1} + \sqrt{I_{G1} I_{G2}} \cos \delta }\right)
        \left({ 4 \frac {(x - x_{c1})^2 \Delta x_{\rm AL}^2 + (y - y_{c1})^2 \Delta y_{\rm AC}^2}{ w^3 } }\right)} \right. \\
      & + \left.{\displaystyle \left({ I_{G2} + \sqrt{I_{G1} I_{G2}} \cos \delta }\right)
        \left({ 4 \frac {(x - x_{c2})^2 \Delta x_{\rm AL}^2 + (y - y_{c2})^2 \Delta y_{\rm AC}^2}{ w^3 } }\right)} \right\} 
  \end{array}
\end{equation}

\subsection{Derivatives: $xy$ location of Gaussian peaks}

\begin{equation}
    \displaystyle \frac {\partial N(i,j)} {\partial x_{c1/2}} = 
       \int_{ i \Delta x_{\rm AL} }^{ (i + 1) \Delta x_{\rm AL} }
                \frac{dx}{\Delta x_{\rm AL}}
        \int_{ j \Delta y_{\rm AC} }^{ (j + 1) \Delta y_{\rm AC} }
                \frac{dy}{\Delta y_{\rm AC}}
       \displaystyle \left({ I_{G1/2} + \sqrt{I_{G1} I_{G2}} \cos \delta }\right)
        \left({ \frac { 4 (x - x_{c1/2}) \Delta x_{\rm AL}^2 }{ w^2 } }\right)
\end{equation}

\begin{equation}
    \displaystyle \frac {\partial N(i,j)} {\partial y_{c1/2}} = 
    \int_{ i \Delta x_{\rm AL} }^{ (i + 1) \Delta x_{\rm AL} }
                \frac{dx}{\Delta x_{\rm AL}}
        \int_{ j \Delta y_{\rm AC} }^{ (j + 1) \Delta y_{\rm AC} }
                \frac{dy}{\Delta y_{\rm AC}}
    \displaystyle \left({ I_{G1/2} + \sqrt{I_{G1} I_{G2}} \cos \delta }\right)
        \left({ \frac { 4 (y - y_{c1/2}) \Delta y_{\rm AC}^2 }{ w^2 } }\right)
\end{equation}

\subsection{Derivative: $x$ location of reference central fringe}

\begin{equation}
  \frac {\partial N(i,j)} {\partial x_{\rm ref} } = 
           \int_{ i \Delta x_{\rm AL} }^{ (i + 1) \Delta x_{\rm AL} }
                \frac{dx}{\Delta x_{\rm AL}}
           \int_{ j \Delta y_{\rm AC} }^{ (j + 1) \Delta y_{\rm AC} }
                \frac{dy}{\Delta y_{\rm AC}}
           \left({
             \sqrt{I_{G1} I_{G2}} \sin \delta \frac { 4 \pi }{ P } \cos \theta
                 }\right)
\end{equation}

The reference central fringe $y$-AC axis location is not considered an independent variable but fixed to the mid point.

\subsection{Derivative: reference central fringe angle with respect to $y$-AC axis}

\begin{equation}
    \displaystyle \frac {\partial N(i,j)} {\partial \theta } = 
      \int_{ i \Delta x_{\rm AL} }^{ (i + 1) \Delta x_{\rm AL} }
                \frac{dx}{\Delta x_{\rm AL}}
        \int_{ j \Delta y_{\rm AC} }^{ (j + 1) \Delta y_{\rm AC} }
                \frac{dy}{\Delta y_{\rm AC}}
      \displaystyle \sqrt{I_{G1} I_{G2}} \sin \delta
        \frac { \pi^2 }{ 45^\circ P }
        [ \sin \theta (x - x_{\rm ref}) - \cos \theta \frac{\Delta y_{\rm AC}}{\Delta x_{\rm AL}} (y - y_{\rm ref}) ]
\end{equation}

\subsection{Derivative: period}

\begin{equation}
  \frac {\partial N(i,j)} {\partial P} = 
            \int_{ i \Delta x_{\rm AL} }^{ (i + 1) \Delta x_{\rm AL} }
                \frac{dx}{\Delta x_{\rm AL}}
            \int_{ j \Delta y_{\rm AC} }^{ (j + 1) \Delta y_{\rm AC} }
                \frac{dy}{\Delta y_{\rm AC}}
             \sqrt{I_{G1} I_{G2}} \frac { 2 \delta  \sin \delta }{ P }
\end{equation}

\subsection{Derivative: Sky brightness}

\begin{equation}
  \frac {\partial N(i,j)} {\partial {\rm Sky}} = 1
\end{equation}

\section{Short description of the regression models used}
\label{app:models}

In this work we compare four regression methods of increasing complexity: ordinary least-squares linear regression, ridge regression, random forest regression, and a multilayer perceptron. All four methods aim to predict a continuous target variable---here the measured fringe phase variation---from a set of input features, in this case the averaged temperatures of the three selected LIR thermistors. Their main differences lie in how they represent the relation between input and output, and in how much nonlinearity they are able to capture.

\subsection{Ordinary least-squares linear regression}

Ordinary least-squares (OLS) linear regression is the simplest model considered in this study. It assumes that the target quantity can be written as a linear combination of the input features,
\[
y = \beta_0 + \sum_i \beta_i x_i + \epsilon,
\]
where $y$ is the predicted fringe phase variation, $x_i$ are the input features, $\beta_i$ are fitted coefficients, $\beta_0$ is a constant offset, and $\epsilon$ represents the residual error. The fitted coefficients are chosen such that the sum of squared residuals between the predictions and the measured target values is minimised.

The main advantage of OLS regression is its simplicity and direct interpretability. However, it can only represent linear relations between features and target, and its fitted coefficients can become unstable when the input features are strongly correlated.

\subsection{Ridge regression}

Ridge regression is a modified form of linear regression that includes an additional penalty on large coefficient values. The fitted model still has the same linear form as OLS, but the optimisation problem is changed so that large coefficients are discouraged. In practice, this is achieved by minimising the sum of squared residuals together with an additional term proportional to the sum of the squared coefficients.

The purpose of ridge regression is to stabilise the solution in the presence of multicollinearity, that is, when several input features are strongly correlated with one another. This is relevant for the present analysis because the three temperature features have a strong common mode. Ridge regression usually sacrifices a small amount of flexibility in exchange for a more stable and robust fit.

\subsection{Random forest regression}

Random forest regression is an ensemble learning method based on a collection of decision trees. A decision tree predicts the target quantity by recursively splitting the feature space into regions within which the target values are similar. A random forest combines many such trees, each trained on a slightly different subset of the data and using random subsets of the available features when constructing the splits. The final prediction is obtained by averaging the predictions of the individual trees.

The main strength of random forest regression is that it can capture non-linear relations and interactions between features without requiring an explicit functional form. It is also relatively robust to noise and outliers. In addition, it provides a native estimate of feature importance, although such importance measures must be interpreted with caution when the features are strongly correlated.

\subsection{Multilayer perceptron}

A multilayer perceptron (MLP) is a feed-forward artificial neural network. It consists of an input layer, one or more hidden layers, and an output layer. Each layer applies a linear combination followed by a non-linear activation function, allowing the network to learn complex non-linear mappings between the input features and the target quantity.

In the present work, the MLP is used as a general non-linear regression model for tabular data. Compared to linear models, it is able to represent more complicated feature--target relations. Compared to random forests, it tends to provide a smoother functional approximation. However, neural-network models usually require more careful tuning, are less directly interpretable, and can be more sensitive to the size and scaling of the training data.

\subsection{Summary}

The four models therefore span a useful range of complexity. OLS and ridge regression test whether the observed behaviour can be described adequately by a linear relation between the LIR temperatures and the fringe phase variation. Random forest regression and the multilayer perceptron allow for non-linear effects. A comparison between these models provides a practical way to assess whether the thermal response seen in the data is predominantly linear or whether a more complex non-linear description is required.

\section{Validation of the FoV1 LIR-temperature regression}
\label{app:bav_lir_validation}

\subsection{SAA-resolved EOO regressions}
\label{app:saa_resolved}

The EOO interval was divided in individual SAA plateaus. The OBMT ranges used were 16492.20--16514.16 rev for SAA $0^\circ$, 16515.15--16527.14 rev for SAA $5^\circ$, 16528.19--16540.15 rev for SAA $15^\circ$, 16541.17--16553.16 rev for SAA $28^\circ$, 16554.17--16566.17 rev for SAA $43^\circ$, and 16567.18--16571.17 rev for SAA $45^\circ$. The same de-trending method was used, and the regressions were repeated independently in each interval.

Table~\ref{tab:saa_randomsplit_appendix} lists the random-split performance for the linear, random-forest, and MLP models. The SAA $0^\circ$ interval is a special case: the fringe phase amplitude is small and comparatively noisy, and all models give negative $R^2$. From SAA $5^\circ$ onward, however, the residual thermistor variations reproduce the FoV1 fringe phase signal well. At SAA $5^\circ$, the linear and non-linear models are almost indistinguishable. From SAA $15^\circ$ onward, the non-linear models separate clearly from the linear model. The random forest reaches $R^2=0.998$ at SAA $15^\circ$, while the MLP is marginally best at SAA $28^\circ$ with $R^2=0.992$. At SAA $43^\circ$ and $45^\circ$, the random forest again performs best. This shows that the nonlinearity inferred from the EOO-wide fit is not merely caused by mixing different SAA states; it can be already estimated within several fixed-SAA intervals.

\begin{table*}
	\centering
	\caption{Random-split model metrics for the individual SAA intervals}
	\label{tab:saa_randomsplit_appendix}
	\begin{tabular}{llcccc}
		\hline\hline
		SAA & Model & RMSE [mas] & MAE [mas] & $R^2$ & $N_{\rm test}$ \\
		\hline
		$0^\circ$ & Linear & 0.054 & 0.017 & -0.037 & 474 \\
		$0^\circ$ & Random forest & 0.189 & 0.050 & -11.811 & 474 \\
		$0^\circ$ & MLP & 0.053 & 0.017 & -0.014 & 474 \\
		\hline
		$5^\circ$ & Linear & 0.082 & 0.024 & 0.975 & 259 \\
		$5^\circ$ & Random forest & 0.079 & 0.016 & 0.977 & 259 \\
		$5^\circ$ & MLP & 0.080 & 0.025 & 0.977 & 259 \\
		\hline
		$15^\circ$ & Linear & 0.161 & 0.119 & 0.973 & 259 \\
		$15^\circ$ & Random forest & 0.042 & 0.019 & 0.998 & 259 \\
		$15^\circ$ & MLP & 0.049 & 0.027 & 0.997 & 259 \\
		\hline
		$28^\circ$ & Linear & 0.387 & 0.305 & 0.900 & 260 \\
		$28^\circ$ & Random forest & 0.116 & 0.044 & 0.991 & 260 \\
		$28^\circ$ & MLP & 0.107 & 0.066 & 0.992 & 260 \\
		\hline
		$43^\circ$& Linear & 0.596 & 0.469 & 0.727 & 260 \\
		$43^\circ$& Random forest & 0.166 & 0.095 & 0.979 & 260 \\
		$43^\circ$& MLP & 0.267 & 0.193 & 0.945 & 260 \\
		\hline
		$45^\circ$ & Linear & 0.613 & 0.478 & 0.702 & 87 \\
		$45^\circ$ & Random forest & 0.278 & 0.147 & 0.939 & 87 \\
		$45^\circ$ & MLP & 0.344 & 0.221 & 0.906 & 87 \\
		\hline
	\end{tabular}
    \tablefoot{Ridge regression is omitted because it is numerically almost identical to the linear model for these three input features.}
\end{table*}

\begin{figure}
	\centering

    \includegraphics[width=0.45\linewidth]{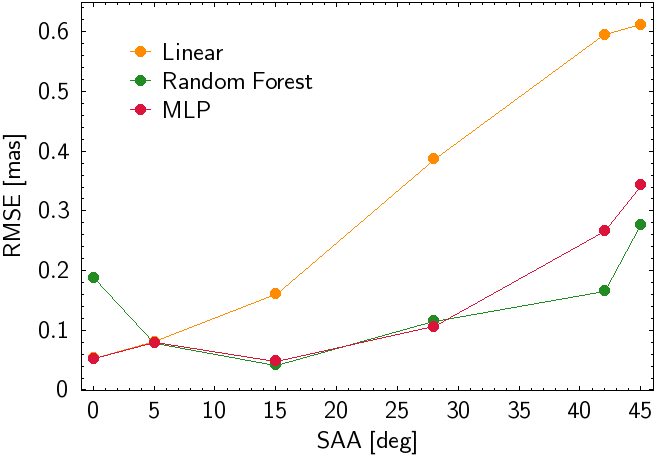}
    \includegraphics[width=0.45\linewidth]{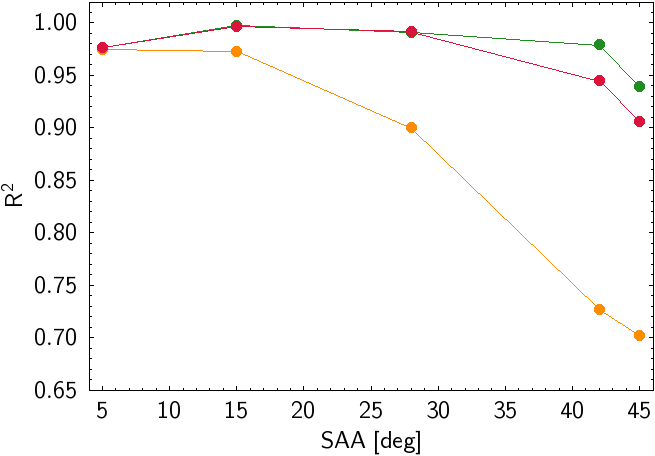}
	\caption{Random-split model performance as a function of SAA. The $R^2$ panel excludes SAA$=0^\circ$, where the small-amplitude fringe phase signal leads to negative $R^2$ values for all models. As with Table~\ref{tab:saa_randomsplit_appendix}, the Ridge regression is omitted due to it being almost identical to the linear model.} 
	\label{fig:saa_randomsplit_appendix}
\end{figure}

\subsection{Thermistor importance and temporal validation}
\label{app:importance_timeblocked}

The significance of random-forest feature variations with SAA, showing that the dominant thermal degree of freedom changes during the EOO sequence. \texttt{NEI00054} dominates at SAA $5^\circ$, $15^\circ$, $43^\circ$, and $45^\circ$, while \texttt{NEI00230} dominates at SAA $28^\circ$ (Table~\ref{tab:saa_importance_appendix}). This supports the interpretation that the fringe phase response is sensitive to a changing differential thermal state rather than to a single fixed thermistor or a uniform ring temperature.

\begin{table}
	\centering
	\caption{Random-forest native feature importances for the individual SAA intervals.}
	\label{tab:saa_importance_appendix}
	\begin{tabular}{lccc}
		\hline\hline
		SAA & NEI00054 & NEI00230 & NEI00321 \\
		\hline
		$0^\circ$ & 0.427 & 0.222 & 0.351 \\
		$5^\circ$ & 0.865 & 0.117 & 0.018 \\
		$15^\circ$ & 0.799 & 0.188 & 0.012 \\
		$28^\circ$ & 0.100 & 0.882 & 0.019 \\
		$43^\circ$ & 0.810 & 0.119 & 0.071 \\
		$45^\circ$ & 0.790 & 0.153 & 0.058 \\
		\hline
	\end{tabular}
\end{table}
\clearpage
\section{Acronyms}
\begin{table}[h!]
\caption{\small \label{tab:acronymns} List of the acronymns used throughout the text of this article}
\begin{center}
\begin{tabular}{lp{0.37\textwidth}}
\hline
\text{Acronym} & \text{Description}  \\
\hline
AC   & Across Scan \\\hline
ADQL & Astronomical Data Query Language \\\hline
AF   & Astrometric Field (in Astro) \\\hline
AGIS & Astrometric Global Iterative Solution \\\hline
AL   & Along Scan \\\hline
BA   & Basic Angle \\\hline
BAM  & Basic-Angle Monitor \\\hline
BAV  & Basic-Angle Variation \\\hline
CC   & Cross-Correlation\\\hline
CCD  & Charge-Coupled Device \\\hline
CRLB & Cram\'er-Rao Lower Bound \\\hline
DLR  & Deutsches Zentrum f\"ur Luft und Raumfahrt \\\hline
DPAC & Data Processing and Analysis Consortium \\\hline
DR4  & {\it Gaia} Data Release 4 \\\hline
DSA  & Deployable Sunshield Assembly \\\hline
EOO  & End Of Operations \\\hline
ESA  & European Space Agency \\\hline
FBW  & (total) Flux in BAM Window \\\hline
FL   & First Look \\\hline
FPA  & Focal Plane Array \\\hline
FoV  & Field of View (also denoted FOV) \\\hline
GPS  & Galactic Plane Scan \\\hline
IDT  & Initial Data Treatment \\\hline
LIR  & Launcher-Interface Ring \\\hline
LoS  & Line of Sight \\\hline
MAE  & Mean Absolute Error \\\hline
MM   & Micro-Meteoroid \\\hline
MOC  & Mission Operations Centre \\\hline
MSE  & Mean Standard Error \\\hline
OBMT & On-Board Mission Timeline \\\hline
ODAS & One-Day Astrometric Solution \\\hline
OSE  & Optical Sources and Electronics \\\hline
OMA  & Opto-Mechanical Assembly\\\hline
PCA  & Principal Component Analysis \\\hline
RMSE & Root Mean Square Error \\\hline
RVS  & Radial Velocity Spectrometer \\\hline
SAA  & Solar Aspect Angle \\\hline
SI   & Syst\`eme international d’unit\'es (International System of units, defined by ISO)\\\hline
TAP  & Table Access Protocol \\\hline
TDI  & Time-Delayed Integration (CCD) \\\hline
TNO  & (Nederlandse Organisatie voor) Toegepast-Natuurwetenschappelijk Onderzoek \\\hline
UTC  & Coordinated Universal Time \\\hline
VPU  & Video Processing Unit \\\hline

\hline
\end{tabular}
\end{center}
\end{table}

\end{appendix}
\end{document}